\documentclass[aps,prx,reprint,twocolumn,groupaddress,floatfix]{revtex4-2}
\usepackage{braket}
\usepackage{amsmath, amsthm}
\theoremstyle{definition}
\newtheorem{definition}{Definition}
\newtheorem{theorem}{Theorem}

\newtheorem{proposition}{Proposition}
\newtheorem{remark}{Remark}
\newtheorem{lemma}{Lemma}
\newtheorem{corollary}{Corollary}
\usepackage{physics}
\usepackage{appendix}
\usepackage{graphicx}
\usepackage{enumerate}
\usepackage{mathtools}
\usepackage{multirow} 
\usepackage{booktabs} 
\usepackage[charter,cal=cmcal,sfscaled=false]{mathdesign}
\usepackage[dvipsnames,svgnames,cmyk]{xcolor}
\definecolor{oeawblue}{cmyk}{0.9,0.68,0,0}
\definecolor{iqoqiblue}{cmyk}{0.76,0.11,0,0}
\definecolor{thpurple}{cmyk}{0.65,1,0,0.2}
\definecolor{iffsred}{cmyk}{0,0.9,0.8,0.4}
\definecolor{uestcblue}{cmyk}{1,0.8,0,0}
\usepackage{subcaption}
\usepackage{url}
\usepackage[colorlinks=true,linkcolor=oeawblue,citecolor=oeawblue,urlcolor=oeawblue,breaklinks=true]{hyperref}
\providecommand{\Pa}{\operatorname{Pa}}
\providecommand{\Ch}{\operatorname{Ch}}
\providecommand{\Tr}{\operatorname{Tr}}
\providecommand{\supp}{\operatorname{supp}}
\providecommand{\id}{\mathrm{id}}
\providecommand{\Rop}{\mathcal R}

\providecommand{\dichi}{\vec\chi}
\providecommand{\ind}[1]{\mathbf1[#1]}

\begin{document}
\title{Local Resolution of Cyclic Causality Across Classical Processes and Quantum Causal Models}

\author{Peidong Wang}
\author{Yiying Chen}
\author{Zizhu Wang}\email{zizhu@uestc.edu.cn}
\affiliation{Institute of Fundamental and Frontier Sciences, University of Electronic Science and Technology of China, 611731, Chengdu, China}
\affiliation{Ministry of Education Key Laboratory of Quantum Physics and Photonic Quantum Information (University of Electronic Science and Technology of China), 611731, Chengdu, China}

\begin{abstract}
Cyclic causality can arise without paradoxes in both classical and quantum theory, but global consistency checks do not show how individual loops avoid contradictions or when the causal structure restricts quantum control. Here we analyze directed cycles locally in deterministic classical processes and commuting-mechanism quantum causal models. We prove a cycle-breaking rule forbidding full activation of any chordless cycle. Combining cycle breaking with input freezing on chorded cycles gives a sufficient cycle-resolution criterion (CRC) for classical processes, which constructively proves the siblings-on-cycles (SOC) conjecture and shows that causal structures alone cannot certify quantumness at graph-dependent finite dimensions. At the same time, cyclic causal structure can force classicality: cycle breaking recovers SOC necessity and yields dichromatic-number lower bounds on control dimension for source-controlled feedback graphs, whose saturation leaves the process invariant under dephasing of the quantum controller. On the complete tripartite graph, qubit outputs force classical control, while qutrit outputs allow coherent qubit transmission alongside maximal causal-inequality violation and yield an operational output dimension witness. Finally, for binary processes we show that the CRC characterizes product-term processes and classify all four-partite deterministic processes, distinguishing dynamical from indefinite causal order.
\end{abstract}

\maketitle

\section{Introduction}

Standard causal models~\cite{pearlCausalityModelsReasoning2009} and quantum circuits assume a fixed acyclic causal order, whereas combining quantum theory with general relativity suggests that causal order can be dynamical or indefinite~\cite{hardyQuantumGravityFramework2007a,zychBellsTheoremTemporal2019}. Dropping a fixed global order and requiring only logical consistency under arbitrary local operations leads to the process-matrix and process-function frameworks~\cite{oreshkov_quantum_2012,chiribellaQuantumComputationsDefinite2013a,baumelerMaximalIncompatibilityLocally2014,baumelerSpaceLogicallyConsistent2016}. Unlike nonlinear closed timelike curves, these processes remain computationally tame~\cite{araujoQuantumComputationIndefinite2017,baumelerComputationalTamenessClassical2018}, while still allowing paradox-free causal loops in quantum theory~\cite{oreshkov_quantum_2012,chiribellaQuantumComputationsDefinite2013a,branciardSimplestCausalInequalities2016} and, for three or more parties, in deterministic classical physics~\cite{baumelerMaximalIncompatibilityLocally2014,baumelerSpaceLogicallyConsistent2016}. Processes with indefinite causal order (ICO) offer advantages in computation, communication, and metrology~\cite{AraujoComputationalAdvantageQuantumControlled2014b,GuerinExponentialCommunicationComplexity2016,ZhaoQuantumMetrologyIndefinite2020a}, have been tested in photonic experiments~\cite{rozemaExperimentalAspectsIndefinite2024}, and can be certified by causal witnesses and device-independent tests~\cite{AraujoWitnessingcausalnonseparability2015,vanderlugtDeviceindependentCertificationIndefinite2023,chenDeviceIndependentCertification2026,baumelerGraphicalTestsCausality2025}. Their physical realizability has been studied through purification and time-delocalized subsystems~\cite{araujoPurificationPostulateQuantum2017,oreshkovTimedelocalizedQuantumSubsystems2019,wechsExistenceProcessesViolating2023,wechsSubsystemDecompositionsQuantum2024}, spacetime embeddings~\cite{purvesQuantumTheoryCannot2021,vilasiniEmbeddingCyclicInformationtheoretic2024}, and circuit classes separating classical from quantum causal control (QC-CC and QC-QC)~\cite{wechsQuantumCircuitsClassical2021,motheCorrelationsQuantumCircuits2026,wechsAllCausallySeparable2026}.

Quantum causal models (QCMs) and related circuit frameworks represent signaling relations as directed graphs, called causal structures~\cite{allenQuantumCommonCauses2017,barrettQuantumCausalModels2020,barrettCyclicQuantumCausal2021,vilasiniGeneralFrameworkCyclic2022,ormrodCausalStructurePresence2023,vanrietveldeConsistentCircuitsIndefinite2023,ferradiniCyclicQuantumCausal2025}. Unlike directed acyclic graphs, a cyclic causal structure can give rise to grandfather or information antinomies~\cite{baumelerComputationalTamenessClassical2018,baumelerEquivalenceGrandfatherInformation2021}. Tselentis and Baumeler~\cite{tselentisAdmissibleCausalStructures2023a} proved that every admissible causal structure, classical or quantum, must satisfy the siblings-on-cycles (SOC) condition, and conjectured that SOC is also sufficient. For individual deterministic classical processes, however, existing validity criteria check consistency globally over local interventions or full state tables rather than on individual cycles~\cite{baumelerSpaceLogicallyConsistent2016,robertDiscreteIterationsMetric1986,richardFixedPointTheorems2013,dourdentWhatMakesCausal2026}. This leaves open both whether a causal structure alone can rule out classical realizations and when cyclic causal structure forces a quantum controller to behave classically.

\begin{figure*}[t]
    \centering
    \includegraphics[width=\textwidth]{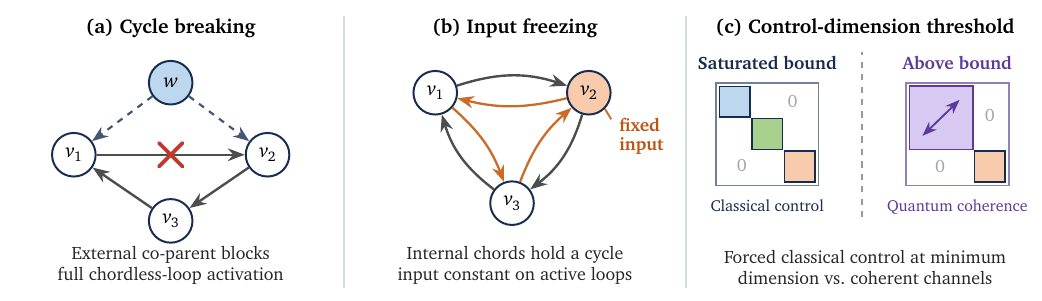}
    \caption{Overview of local cycle resolution in classical processes and quantum causal models. (a) On any chordless cycle, an external co-parent prevents simultaneous activation of all cycle edges ($\mathscr{D}_C=0$ in QCMs, $A_C=\varnothing$ in deterministic classical processes; Theorem~\ref{thm:cae-necessity}), which recovers SOC necessity (Corollary~\ref{cor:soc-necessity}). (b) On chorded or spanning cycles in deterministic classical processes, all cycle edges may activate together provided internal chords hold at least one cycle input constant; combining cycle breaking and input freezing gives the cycle-resolution criterion (Theorem~\ref{thm:ducc-sufficiency}) and proves SOC sufficiency constructively (Theorem~\ref{thm:SOC-constructive-sufficiency} and Corollary~\ref{thm:SOC-admissibility-characterization}). (c) Saturating the cycle-breaking dimension bounds forces rank-one classical control (Theorems~\ref{rf:thm:dimension}--\ref{thm:k3-qcae}), while exceeding them (for example, $d_{\mathrm{out}}\ge 3$ on $\overleftrightarrow{K_3}$) allows coherent quantum channels alongside ICO.}
    \label{fig:overview}
\end{figure*}

In this paper, we study cyclic causality at the level of individual directed cycles in QCMs and deterministic classical processes (Fig.~\ref{fig:overview}). We begin with a local consistency condition, \emph{cycle breaking}: in any valid classical or quantum causal model, no chordless cycle can have all of its edges active at the same time. Cycle breaking gives a short operator-level proof of SOC necessity~\cite{tselentisAdmissibleCausalStructures2023a} and constrains quantum causal control directly from the causal structure. For a family of cyclic feedback graphs driven by a single common-cause source, cycle breaking bounds the source output dimension from below by the dichromatic number of the feedback core, with the same bound for classical and quantum models. When the source output meets this minimum dimension, every faithful QCM~\cite{barrettCyclicQuantumCausal2021} undergoes \emph{forced classical control}: all gate mechanisms diagonalize simultaneously in a single basis of the source output, so dephasing the source in that basis leaves the process unchanged and reduces it to a classical control register as in QC-CCs~\cite{wechsQuantumCircuitsClassical2021,wechsAllCausallySeparable2026}. On the complete tripartite graph $\overleftrightarrow{K_3}$ without a global future node, pairwise quantum cycle breaking is both necessary and sufficient for validity and yields an explicit normal form. Here, qubit outputs ($d_{\mathrm{out}}=2$) force a classical control basis at every party even in the presence of ICO, whereas qutrit outputs ($d_{\mathrm{out}}=3$) already allow coherent qubit transmission between any two parties alongside maximal violation of a causal inequality. This threshold also yields an operational output dimension witness: exceeding Bell overlap $1/2$ across an outgoing link of a party certifies $d_{\mathrm{out}}\ge 3$ for that party (and $d_{\mathrm{out}}\ge 4$ if separate tests exceed $1/2$ on both outgoing links) without assuming any dimension bound on the other two laboratories.

Chorded cycles in deterministic classical processes have a second way to avoid paradoxes, \emph{input freezing}, in which all edges of a cycle activate simultaneously while at least one party's input stays constant across the activation set. Combining cycle breaking with input freezing defines the \emph{cycle-resolution criterion} (CRC), which we prove is sufficient for validity in arbitrary finite dimensions. For every SOC graph, we construct a faithful deterministic classical process that satisfies the CRC. This proves the SOC sufficiency conjecture~\cite{tselentisAdmissibleCausalStructures2023a} and shows that deterministic classical processes and commuting-mechanism QCMs have the same admissible causal structures; when local dimensions are unrestricted, the causal structure alone cannot distinguish quantum from classical models. In the binary case, we show that the CRC is both necessary and sufficient for product-term processes (recovering the delocalizing-vertex criterion of Ref.~\cite{richardFixedPointTheorems2013}), and we classify all four-partite deterministic processes in the $(4,2,2)$ setting. The CRC accounts directly for 1,287 of the 1,291 equivalence classes, while the remaining four satisfy it after conditioning on an initial party's output. This classification also settles the four-node cyclic graphs left open in Ref.~\cite{baumelerFlowDynamicalCausal2025}, showing that a single cyclic causal structure can realize both dynamical causal order and induced ICO.

\section{Cyclic Causal Models and Local Feedback}\label{sec:prelim}

In a causal model~\cite{barrettCyclicQuantumCausal2021}, each party occupies a ``closed laboratory'' capable of performing an arbitrary local operation, while a process specifies how outputs of past laboratories feed into inputs of others according to an underlying causal structure. This causal structure is represented by a loopless directed graph $G=(V,E)$ whose vertex set $V=\{v_1,\ldots,v_n\}$ labels the parties and whose directed edges $e_{k\to i}\in E$ (written equivalently as $v_k\to v_i$) encode potential direct causal influence from $v_k$ to $v_i$. For each party $v_i\in V$, we denote its \emph{parent} and \emph{child} sets by $\Pa(v_i)=\{v_k \mid e_{k\to i}\in E\}$ and $\Ch(v_i)=\{v_k \mid e_{i\to k}\in E\}$, and its in-degree and out-degree by $\deg^-(v_i):=|\Pa(v_i)|$ and $\deg^+(v_i):=|\Ch(v_i)|$, respectively. We call $v_i$ an \emph{initial party} if $\deg^-(v_i)=0$ and a \emph{final party} if $\deg^+(v_i)=0$.

\begin{definition}[Causal model]\label{def: qcm}
A causal model consists of:

(1) a causal structure represented by a loopless directed graph $G=(V,E)$ whose vertex set $V=\{v_1,\ldots,v_n\}$ corresponds to the parties;

(2) in the quantum case, a quantum process operator $W_{v_1,\ldots,v_n}=\prod_i \rho_{v_i|\Pa(v_i)}$, where each mechanism operator $\rho_{v_i|\Pa(v_i)} \in \mathcal{L}(\mathcal{H}_{v_i^{\mathrm{in}}}\otimes\mathcal{H}^*_{\Pa(v_i)^{\mathrm{out}}})$ is the Choi operator of a completely positive and trace-preserving (CPTP) map $\mathcal{L}(\mathcal{H}_{\Pa(v_i)^{\mathrm{out}}})\to\mathcal{L}(\mathcal{H}_{v_i^{\mathrm{in}}})$, with $\mathcal{H}$ denoting a finite-dimensional complex Hilbert space and $\mathcal{L}(\mathcal{H})$ its operator space, such that $[\rho_{v_i|\Pa(v_i)}, \rho_{v_j|\Pa(v_j)}]=0$ for all $i,j$ (with identity operators on remaining subsystems left implicit);

(3) in the classical case, a classical process $P_{v_1,\ldots,v_n}=\prod_i P(I_i|\vec{O}_{\Pa(v_i)})$, where for each party $v_i$, $P(I_i|\vec{O}_{\Pa(v_i)})$ is a classical channel from the parent outputs $\vec{O}_{\Pa(v_i)}$ to party $v_i$'s input $I_i$.
\end{definition}

Definition~\ref{def: qcm}(2) specifies the class of commuting-mechanism (Markovian) quantum causal models studied in Refs.~\cite{barrettQuantumCausalModels2020,barrettCyclicQuantumCausal2021,tselentisAdmissibleCausalStructures2023a}, in which all local mechanism Choi operators commute pairwise. Every unitary process with all past and future systems assigned to explicit parties, including the four-party quantum switch recalled below, satisfies Definition~\ref{def: qcm}(2)~\cite{barrettQuantumCausalModels2020,barrettCyclicQuantumCausal2021}, whereas general process matrices with unobserved latent common causes or non-Markovian mixtures lie outside this class.

Throughout this work, our classical analysis focuses primarily on deterministic classical processes over a finite alphabet $D=\{0,\ldots,d-1\}$. A $d$-ary deterministic classical process is specified by a collection of functions $I=\{I_1,\ldots,I_n\}$ with $I_i:D^n\to D$, where each $I_i$ is independent of its own output variable $O_i$; setting $\vec{O}_{-i}:=(O_1,\ldots,O_{i-1},O_{i+1},\ldots,O_n)$, we write $I_i(\vec{O})=I_i(\vec{O}_{-i})$ (more generally, parties may carry distinct finite input and output alphabets $D_{I_i}, D_{O_i}$, as used in Sec.~\ref{sec:quantum-control}). Because no global causal order is assumed a priori, a valid process must yield normalized probabilities for every combination of local interventions. In the quantum case, validity requires $\forall \{M_i\}_{\mathrm{CPTP}},\; \Tr[W_{v_1,\ldots,v_n}(M_1\otimes\cdots\otimes M_n)]=1$. In the deterministic classical case, logical consistency, which rules out both grandfather antinomies (zero consistent assignments) and bootstrap paradoxes (multiple consistent assignments), reduces to the existence and uniqueness of a global fixed point under every profile of local operations $\ell=(\ell_1,\ldots,\ell_n)$~\cite{baumelerSpaceLogicallyConsistent2016}: $\forall \ell,\; \exists!\,\vec{o}\in D^n,\; (\ell\circ I)(\vec{o})=\vec{o}$.

A cyclic causal structure can nevertheless remain valid because signaling along an edge need not be permanently active: other parents of a party can dynamically gate whether a given causal link transmits information. Writing $I_{v_i}\equiv v_i^{\mathrm{in}}$ and $O_{v_i}\equiv v_i^{\mathrm{out}}$ for brevity, we quantify signaling along an edge $v_j\to v_i\in E$ (written $v_i\leftarrow v_j$ to match conditional-channel notation) in a quantum causal model using its \emph{signaling derivative operator}, $\mathcal{D}_{v_i\leftarrow v_j}:=(\id-\Rop_{O_{v_j}})\rho_{v_i|\Pa(v_i)}$, where $\Rop_X(K)=\frac{I_X}{d_X}\otimes\Tr_X K$ is the completely depolarizing map on system $X$ of dimension $d_X$. Because $\Rop_{O_{v_j}}$ erases all information carried by $O_{v_j}$, the operator $\mathcal{D}_{v_i\leftarrow v_j}$ vanishes on any subspace of the remaining parents' outputs where $O_{v_j}$ has no effect on $I_{v_i}$, leaving only the signaling part when the edge is active. The edge $v_i\leftarrow v_j$ is \emph{faithful} if and only if $\|\mathcal{D}_{v_i\leftarrow v_j}\|_2^2\neq 0$ (where $\|A\|_2^2=\Tr(A^\dagger A)$). In a deterministic classical process, the corresponding quantity is a binary \emph{switch function}, $G_i^j := \neg\mathbf{1}[I_i(\vec{O}_{-i}^{j\leftarrow 0}) = \cdots = I_i(\vec{O}_{-i}^{j\leftarrow d-1})]$, where $\vec{O}_{-i}^{j\leftarrow \epsilon}$ denotes the configuration obtained from $\vec{O}_{-i}$ by setting $O_j=\epsilon\in D$, and $\mathbf{1}[S]$ equals $1$ if $S$ holds and $0$ otherwise. Because $G_i^j$ is independent of both $O_i$ and $O_j$, the remaining parent outputs switch the edge $v_j\to v_i$ on ($G_i^j=1$, \emph{active}) or off ($G_i^j=0$, \emph{inactive}). For binary alphabets ($d=2$), this reduces to the Boolean difference $G_i^j = I_i(\vec{O}_{-i}^{j\leftarrow 0})\oplus I_i(\vec{O}_{-i}^{j\leftarrow 1})$. Accordingly, an edge $v_j\to v_i$ is faithful if and only if $G_i^j\neq 0$, and the \emph{causal structure} $G_I$ of $I$ is the directed graph on $V$ containing $v_j\to v_i$ if and only if $G_i^j\neq 0$. More generally, a causal model on $G$ is \emph{faithful} if every edge of $G$ is faithful (so $G_I=G$ in the deterministic classical case), and $G$ is \emph{admissible} if it admits a valid faithful causal model.

How local gating prevents paradoxes around a cycle depends on which parents are shared by vertices in the cycle. The \emph{co-parent set} of two vertices $v_i$ and $v_j$ is $\mathrm{CPa}(v_i,v_j)=\Pa(v_i)\cap\Pa(v_j)$; whenever $\mathrm{CPa}(v_i,v_j)\neq\varnothing$, we call $v_i$ and $v_j$ \emph{siblings}. A \emph{directed cycle} (hereafter simply a \emph{cycle}) $C=(v_1\to\cdots\to v_k\to v_1)$ is a simple closed directed path of $k\ge 2$ distinct vertices; for each $v_i\in C$, we write $P_C(v_i)$ for its immediate predecessor along $C$, and define the cycle's co-parent set as $\mathrm{CPa}(C)=\bigcup_{v_i,v_j\in C,\, v_i\neq v_j}\mathrm{CPa}(v_i,v_j)$. Every acyclic causal structure trivially admits valid models. In a cyclic graph, however, coordinating the activation of edges around a cycle requires at least one parent to be shared by two vertices of the cycle. Tselentis and Baumeler~\cite{tselentisAdmissibleCausalStructures2023a} formalized this condition as the siblings-on-cycles (SOC) property and proved its necessity for both classical and quantum causal models.

\begin{definition}[SOC graphs]\label{def: SOC graphs}
A directed graph $G=(V,E)$ is called an \emph{SOC graph} if every directed cycle in $G$ contains a pair of sibling vertices.
\end{definition}

\begin{theorem}[Inadmissible causal structures~\cite{tselentisAdmissibleCausalStructures2023a}]\label{thm: SOC necessity}
If a directed graph $G=(V,E)$ is not an SOC graph, then $G=(V,E)$ is an inadmissible causal structure.
\end{theorem}

By Theorem~\ref{thm: SOC necessity}, every cycle $C$ in an admissible graph satisfies $\mathrm{CPa}(C)\neq\varnothing$, but how the cycle avoids paradoxes depends on whether its co-parents lie outside $C$ or inside $C$. Two extremal cases are useful to distinguish. A cycle $C=(v_1\to\cdots\to v_k\to v_1)$ is a \emph{chordless cycle} if $G$ contains no edge $e_{i\to j}$ between vertices of $C$ other than the cycle edges $e_{i\to i+1}$ (with indices taken modulo $k$); because no vertex of $C$ can parent two distinct cycle nodes, every co-parent of $C$ must lie strictly outside $C$. By contrast, $C$ is a \emph{spanning cycle} if $\mathrm{CPa}(C)\neq\varnothing$ and $\mathrm{CPa}(C)\subseteq C$, meaning that all co-parents of $C$ lie inside $C$ and act through chords.

\begin{figure}[t]
    \centering
    \begin{subfigure}[b]{0.47\linewidth}
        \centering
        \parbox[c][3.9cm][c]{\linewidth}{\centering\includegraphics[width=3.05cm]{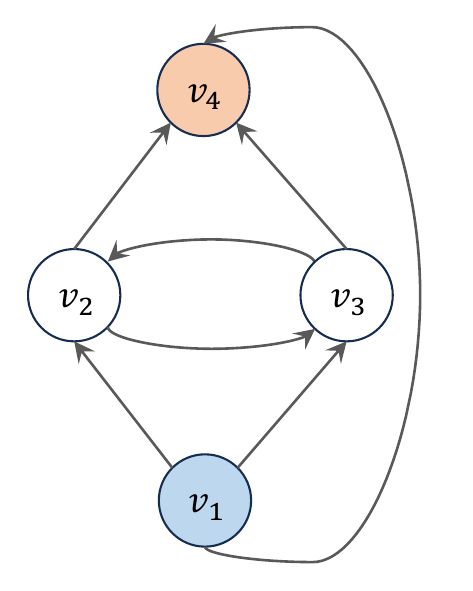}}
        \caption{Quantum switch}
        \label{fig: casual structure of qs}
    \end{subfigure}%
    \hfill
    \begin{subfigure}[b]{0.47\linewidth}
        \centering
        \parbox[c][3.9cm][c]{\linewidth}{\centering\includegraphics[width=3.43cm]{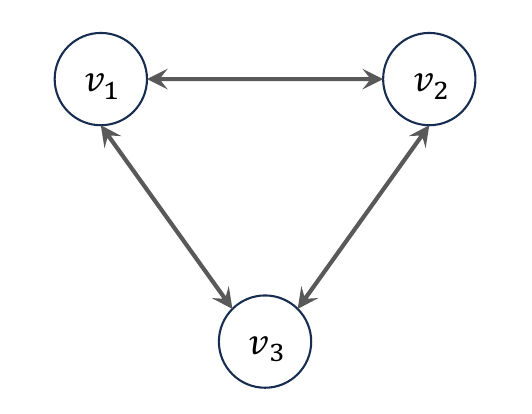}}
        \caption{AFBW process ($\overleftrightarrow{K_3}$)}
        \label{fig: AFBW process}
    \end{subfigure}
    \caption{Two cyclic causal structures illustrating chordless and spanning cycles (blue: initial party; orange: final party; white: intermediate party). (a) In the four-party quantum switch, the external co-parent $v_1$ controls the chordless $2$-cycle on $\{v_2,v_3\}$ via cycle breaking. (b) In the tripartite AFBW process, every $3$-cycle is spanning and all co-parents lie inside the cycle and act through chords.}
    \label{fig:qs-afbw}
\end{figure}

On a chordless cycle, an external co-parent can prevent closed-loop signaling by acting as a coherent or classical switch that never turns on all cycle edges simultaneously. A standard example is the four-partite unitary extension of the quantum switch~\cite{chiribellaQuantumComputationsDefinite2013a} [Fig.~\ref{fig:qs-afbw}(a)], where $v_j = v_j^c v_j^t$ ($j=1,4$) splits into control and target subsystems and $W_{v_1v_2v_3v_4}=\ket{w}\bra{w}$ with
\begin{align}\label{eq:qs}
\ket{w} ={}& \ket{0}_{(v_1^c)^*}\ket{0}_{v_4^c}\ket{\psi}_{(v_1^t)^*v_2^{\mathrm{in}}}\ket{\psi}_{(v_2^{\mathrm{out}})^*v_3^{\mathrm{in}}}\ket{\psi}_{(v_3^{\mathrm{out}})^*v_4^t} \notag\\
&+ \ket{1}_{(v_1^c)^*}\ket{1}_{v_4^c}\ket{\psi}_{(v_1^t)^*v_3^{\mathrm{in}}}\ket{\psi}_{(v_3^{\mathrm{out}})^*v_2^{\mathrm{in}}}\ket{\psi}_{(v_2^{\mathrm{out}})^*v_4^t},
\end{align}
where $\ket{\psi}_{XY}=\sum_i\ket{i}_X\ket{i}_Y$. Here the external co-parent $v_1$ activates only $v_2\to v_3$ in the $\ket{0}$ sector and only $v_3\to v_2$ in the $\ket{1}$ sector, breaking the chordless $2$-cycle in each branch even though both directed edges belong to the causal structure. The full four-party switch~\eqref{eq:qs} already satisfies Definition~\ref{def: qcm}(2) as $W_{v_1v_2v_3v_4}=\rho_{v_2|v_1v_3}\rho_{v_3|v_1v_2}\rho_{v_4|v_1v_2v_3}$~\cite{barrettCyclicQuantumCausal2021}, where $\rho_{v_2|v_1v_3}$ and $\rho_{v_3|v_1v_2}$ are diagonal on $(v_1^c)^*$ while $\rho_{v_4|v_1v_2v_3}$ carries the off-diagonal coherence on $(v_1^c)^*$. Tracing out the global future node $v_4$ removes $\rho_{v_4|v_1v_2v_3}$ and leaves a tripartite QCM whose control register $v_1^c$ dephases into the $\{\ket{0},\ket{1}\}$ basis, an instance of the forced classical control proved in Sec.~\ref{sec:quantum-control}. We call this condition \emph{cycle breaking}.

For spanning cycles, however, cycle breaking alone cannot rule out all feedback. A well-known example is the tripartite Ara\'ujo--Feix--Baumeler--Wolf (AFBW) process~\cite{baumelerSpaceLogicallyConsistent2016}, whose causal structure is shown in Fig.~\ref{fig:qs-afbw}(b): each party lies in the causal past of the other two, leaving no causal starting point, yet the process is logically consistent, violates a causal inequality, and admits a unitary extension~\cite{araujoQuantumComputationIndefinite2017,araujoPurificationPostulateQuantum2017} realizable on time-delocalized subsystems~\cite{wechsExistenceProcessesViolating2023}. Its $3$-cycle $(v_1\to v_2\to v_3\to v_1)$ is spanning because every co-parent lies inside the cycle. In general, cycle breaking cannot by itself resolve a spanning cycle for two reasons. First, a signaling chord can combine with a directed path along the spanning cycle to form a shorter cycle that remains active. Second, an internal co-parent may directly precede one sibling along the cycle while reaching the other via a chord: on $(v_1\to v_2\to v_3\to v_1)$ in Fig.~\ref{fig:qs-afbw}(b), $v_1$ can use the chord $v_1\to v_3$ to gate $v_2\to v_3$, whereas $v_1\to v_2$ carries $v_1$'s own output and therefore cannot be independently gated by $v_1$.

\section{Local Cycle Breaking in Quantum and Classical Models}\label{sec:cae}

We now formalize cycle breaking for quantum causal models and deterministic classical processes, prove that it holds on every chordless cycle, and use it to derive the SOC necessary condition.

For a cycle $C=(v_{i_1}\to\cdots\to v_{i_k}\to v_{i_1})$ ($k\ge 2$) in a causal structure $G=(V,E)$ with immediate predecessor $P_C(v_i)$ along $C$, let $Ex_{v_i}:=\Pa(v_i)\setminus\{P_C(v_i)\}$ denote the remaining parents of $v_i$, and let $E_C:=\bigcup_{v_i\in C} Ex_{v_i}$ be their union across $C$; when $C$ is chordless, every node in $E_C$ lies strictly outside $C$. In a quantum causal model $W=\prod_{u\in V}\rho_{u|\Pa(u)}$, we associate with any chordless cycle $C$ its \emph{cycle signaling operator}
\begin{equation*}
    \mathscr{D}_C := \prod_{v\in C} \mathcal{D}_{v\leftarrow P_C(v)},
\end{equation*}
where the factors commute pairwise ($[\mathcal{D}_{v\leftarrow P_C(v)},\mathcal{D}_{w\leftarrow P_C(w)}]=0$ for $v\neq w$), because $[\rho_{v|\Pa(v)},\rho_{w|\Pa(w)}]=0$ and, by chordlessness, $O_{P_C(v)}$ appears only in $\rho_{v|\Pa(v)}$ among the cycle mechanisms. The operator $\mathscr{D}_C$ extracts the closed-loop signaling component in which every edge of $C$ is active. Analogously, for a deterministic classical process $I$ on a finite alphabet $D$, we define the activation function of any cycle $C=(v_{i_1}\to\cdots\to v_{i_k}\to v_{i_1})$ as the conjunction of its edge switch functions,
\begin{equation*}
    \Lambda_C := \bigwedge_{j=1}^k G_{i_{j+1}}^{i_j} \qquad (i_{k+1}=i_1),
\end{equation*}
and its activation set as $A_C(I) := \{\vec{o}\in D^n : \Lambda_C(\vec{o})=1\}$ (written $A_C$ when $I$ is clear from context), consisting of all output configurations where every edge of $C$ is simultaneously active. We say that $C$ satisfies \emph{cycle breaking} if $\mathscr{D}_C = 0$ in the quantum case, or $A_C(I) = \varnothing$ in the deterministic classical case.

\begin{theorem}[Cycle breaking on chordless cycles]\label{thm:cae-necessity}
Every valid quantum causal model satisfies $\mathscr{D}_C = 0$ on every chordless directed cycle $C$ in its causal structure. In particular, every valid deterministic classical process satisfies $A_C(I) = \varnothing$ on every chordless directed cycle $C$.
\end{theorem}

\begin{figure}[t]
    \centering
    \includegraphics[width=\columnwidth]{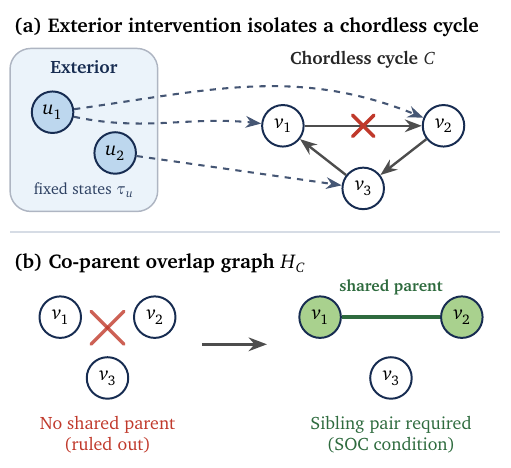}
    \caption{Local cycle breaking and SOC necessity. (a) Fixing exterior parties $V\setminus C$ to prepare local states $\tau_u$ isolates the chordless cycle $C$; validity of the induced process forces its cycle signaling operator to vanish ($\mathscr{D}_C = 0$; Theorem~\ref{thm:cae-necessity}). (b) In the co-parent overlap graph $H_C$, the condition $\mathscr{D}_C = 0$ forces at least one connected component to vanish, which by faithfulness cannot be a singleton, so at least two cycle parties must share an exterior co-parent (Corollary~\ref{cor:soc-necessity}).}
    \label{fig:cycle-breaking}
\end{figure}

If a chordless cycle is not broken, its closed-loop signaling term violates normalization under local interventions [Fig.~\ref{fig:cycle-breaking}(a)]. To see this, fix every exterior party $u\in V\setminus C$ to discard its input and prepare a local state $\tau_u$, with arbitrary product state $\tau_E := \bigotimes_{u\in E_C}\tau_u$ on the exterior parents $E_C$ of $C$. Because all mechanism operators commute pairwise and each exterior input $I_u$ ($u\in V\setminus C$) enters only $\rho_{u|\Pa(u)}$, trace preservation eliminates every exterior mechanism upon tracing out $I_{V\setminus C}$, leaving a valid induced process $W_C(\tau_E) = \Tr_{O_{E_C}}\bigl[(\tau_E\otimes I_{I_C O_C})\prod_{v\in C}\rho_{v|\Pa(v)}\bigr]$ on $C$. Validity of $W_C(\tau_E)$ under arbitrary local CPTP perturbations on $C$ forces its fully signaling loop component to vanish under the self-adjoint projector $\mathcal{P}_C := \prod_{v\in C}(\id - \Rop_{O_v})$. Since $\mathcal{P}_C$ acts solely on $O_C$ and $C$ is chordless, each factor $(\id - \Rop_{O_{P_C(v)}})$ passes inside $\Tr_{O_{E_C}}$ to act exclusively on $\rho_{v|\Pa(v)}$, giving
\begin{equation}\label{eq:cae_proof}
    0 = \mathcal{P}_C\bigl(W_C(\tau_E)\bigr)
      = \Tr_{O_{E_C}}\!\left[(\tau_E\otimes I_{I_C O_C})\mathscr{D}_C\right].
\end{equation}
Because product states $\tau_E$ span the operator space on $O_{E_C}$, Eq.~\eqref{eq:cae_proof} forces $\mathscr{D}_C = 0$. For a deterministic classical process, embedding its mechanisms diagonally in the computational basis reduces $\mathscr{D}_C = 0$ to $A_C(I) = \varnothing$. Directly, if $A_C(I)$ were nonempty, fixing the outputs of the external parents to a configuration in $A_C(I)$ would leave every edge of $C$ active, allowing local operations on $C$ with zero or multiple fixed points. The complete proof, covering elimination of all exterior parties $V\setminus C$, Hermitian perturbations and complex multilinearity for $\mathcal{P}_C$, and the classical diagonal reduction for arbitrary finite alphabets, is given in Appendix~\ref{app:quantum-proofs}.

Cycle breaking gives a short operator-level proof of the SOC necessary condition for admissible causal structures~\cite{tselentisAdmissibleCausalStructures2023a}, recovering Theorem~\ref{thm: SOC necessity}.

\begin{corollary}[Recovery of SOC necessity]\label{cor:soc-necessity}
Any finite loopless directed graph admitting a valid faithful quantum causal model (or, in particular, a valid faithful deterministic classical process) is an SOC graph.
\end{corollary}

Every chorded cycle already contains a sibling pair (the source of a chord parents both its target and its cycle successor), so it suffices to consider a chordless cycle $C$, where Theorem~\ref{thm:cae-necessity} gives $\mathscr{D}_C = 0$. Forming the undirected co-parent overlap graph $H_C$ on $C$ (with an edge $\{v_i,v_j\}$ whenever $Ex_{v_i}\cap Ex_{v_j}\neq\varnothing$) partitions $\mathscr{D}_C$ into a tensor product $\mathscr{D}_C = \bigotimes_\ell T_\ell$ over the connected components $\{K_\ell\}$ of $H_C$ acting on disjoint Hilbert spaces [Fig.~\ref{fig:cycle-breaking}(b)]; vanishing of $\mathscr{D}_C$ therefore forces some component $T_\ell = 0$, which by faithfulness cannot be a singleton and must hence contain two cycle nodes sharing an exterior co-parent (see Appendix~\ref{app:quantum-proofs} for the complete proof).

\section{Dimension Bounds and Forced Classical Control in Quantum Causal Models}\label{sec:quantum-control}

Corollary~\ref{cor:soc-necessity} is a purely graphical consequence of Theorem~\ref{thm:cae-necessity}: every chordless cycle needs an external co-parent. When several chordless cycles share edges or co-parents, cycle breaking also restricts the output dimension and operator algebra of those co-parents. Because no cycle can have all of its edges active simultaneously, a shared co-parent's output space must have sufficient dimension to satisfy the cycle-breaking constraints across all overlapping cycles; at the minimum dimension, its common-cause algebra becomes commutative, so the co-parent acts as an operationally classical control register. Below, we derive dichromatic-number dimension bounds and forced classical control for a family of source-controlled remote-feedback graphs, and then show that on the sourceless complete tripartite graph $\overleftrightarrow{K_3}$, pairwise cycle breaking is both necessary and sufficient for validity and likewise forces classical control in a setting with indefinite causal order.

\subsection{Dichromatic dimension bounds and forced classical control}\label{rf:sec:scaffold}

Recall that the \emph{dichromatic number} $\dichi(G)$ of a directed graph $G$ is the minimum number of colors in a vertex coloring such that each color class induces a directed acyclic graph (DAG)~\cite{NEUMANNLARA1982265}, with $\dichi(G)=1$ for any nonempty DAG. We denote by $\overleftrightarrow{K_n}$ the complete bidirected graph on $n$ vertices, containing both $i\to j$ and $j\to i$ for every pair of distinct vertices, so that $\dichi(\overleftrightarrow{K_n})=n$.

We now construct a family of cyclic graphs in which a single source $s$ serves as the unique external co-parent of an arbitrary pattern of overlapping chordless cycles. Fix $n \ge 2$ and a loopless directed graph (the \emph{feedback core}) $B$ on $V(B) = [n] = \{1,\ldots,n\}$. Define $G_B$ on vertices $V(G_B) = \{s\} \cup \{a_i, b_i : i \in [n]\} \cup \{c_{ij} : i \ne j\}$ with edge set
\begin{equation}\label{rf:eq:scaffold}
\begin{aligned}
 E(G_B)
 ={}&\{s\to a_i,\; b_i\to a_i : i\in[n]\}
    \cup \{a_i\to c_{ij} : i\ne j\}\\
 &{}\cup \{c_{ij}\to b_j : i\to j\in E(B)\}.
\end{aligned}
\end{equation}
Because $c_{ij}$ completes the private return path $a_i \to c_{ij} \to b_j$ if and only if $i \to j \in E(B)$, cycles of $B$ correspond bijectively to cycles of $G_B$. Every cycle of $G_B$ is chordless (since each edge $i\to j$ of $B$ traverses a private relay $c_{ij}$ absent from every other cycle edge), with $s$ as its unique external co-parent. We call $\{a_i\}$ the \emph{gate nodes} and write $G_\varnothing$ when $B$ is edgeless. Allowing arbitrary finite input and nonsource output dimensions, let $d_\tau(G,s)$ for $\tau \in \{\mathrm{det}, \mathrm{Q}\}$ denote the minimal output dimension of $s$ admitting a faithful valid realization of type $\tau$ on $G$; by diagonal embedding, $d_{\mathrm{Q}}(G,s) \le d_{\mathrm{det}}(G,s)$.

\begin{theorem}[Remote-feedback dimension theorem]\label{rf:thm:dimension}
For any feedback core $B$ on $n\ge 2$ vertices and its associated graph $G_B$,
\begin{equation*}
 d_{\mathrm{det}}(G_B,s) = d_{\mathrm{Q}}(G_B,s) = \max\{2,\dichi(B)\}.
\end{equation*}
\end{theorem}

The quantum lower bound follows directly from Theorem~\ref{thm:cae-necessity}. In any faithful valid quantum causal model on $G_B$ with source output dimension $d_s := \dim\mathcal{H}^*_{O_s}$, each gate's response to its feedback edge defines a nonzero positive operator $Q_i := \Tr_{I_{a_i}O_{b_i}}\mathcal{D}_{a_i\leftarrow b_i}^2$ on $\mathcal{H}^*_{O_s}$ and a corresponding nonzero support projector $P_i := \supp(Q_i)$. Pairwise commutativity of the gate mechanisms across disjoint private spaces $I_{a_i}O_{b_i}$ implies that $\{P_i\}_{i=1}^n$ commute pairwise. Applying cycle breaking ($\mathscr{D}_{\tilde{C}} = 0$) to the lifted chordless cycle $\tilde{C}$ of any cycle $C$ of $B$, squaring, and tracing out all nonsource systems eliminates the faithful non-gate edges and forces $\prod_{i\in C} P_i = 0$. In a common eigenbasis of $\{P_i\}$ on $\mathcal{H}^*_{O_s}$, assigning each vertex $i\in V(B)$ an eigenbasis index in the support of $P_i$ therefore induces an acyclic coloring of $B$ with at most $d_s$ colors, giving $d_s \ge \dichi(B)$, while faithfulness of $s\to a_1$ requires $d_s \ge 2$ (see Appendix~\ref{app:quantum-proofs} for the complete proof).

This lower bound is matched by an explicit deterministic classical realization. For any $d \ge \max\{2,\dichi(B)\}$ and acyclic coloring $\gamma : V(B) \to \{0,\ldots,d-1\}$, setting $d_s = d$ with binary inputs and binary nonsource outputs yields the faithful process
\begin{equation}\label{t1:eq:functions}
 (I_s, I_{a_i}, I_{c_{ij}}, I_{b_j})
 = \Bigl(0,\; \ind{O_s=\gamma(i)} O_{b_i},\; O_{a_i},\; \bigoplus_{u\in\Pa(b_j)} O_u\Bigr).
\end{equation}
Here $G^{b_i}_{a_i} = \ind{O_s = \gamma(i)}$, so for every fixed output $o_s$ of the initial source $s$, the active gate nodes induce an acyclic subgraph of $B$ and hence an acyclic residual causal structure on $V(G_B)\setminus\{s\}$. The process is therefore valid, which gives $d_{\mathrm{det}}(G_B,s) \le \max\{2,\dichi(B)\}$.

\begin{figure}[t]
 \centering
 \includegraphics[width=\columnwidth]{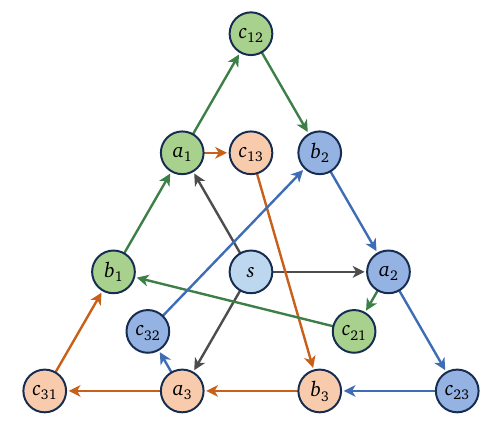}
 \caption{Three-gate remote-feedback graph $G_{\overleftrightarrow{K_3}}$. The central source $s$ (light blue) is a parent of all three gate nodes $a_1, a_2, a_3$; green, blue, and orange distinguish the three color classes of the core $\overleftrightarrow{K_3}$ and trace the three chordless pair cycles. Because each feedback edge $b_i\to a_i$ belongs to two pair cycles, cycle breaking forces $d_s\ge\dichi(\overleftrightarrow{K_3})=3$ (Theorem~\ref{rf:thm:dimension}).}
 \label{fig:counterex}
\end{figure}

Figure~\ref{fig:counterex} illustrates the $n=3$ case with core $\overleftrightarrow{K_3}$, where $\dichi(\overleftrightarrow{K_3})=3$. Because every pair of vertices in $\overleftrightarrow{K_3}$ forms a $2$-cycle, the projectors $P_1, P_2, P_3$ are nonzero and pairwise orthogonal, which forces $d_s \ge 3$. In general, for any cyclic feedback core $B$, the minimum source dimension is fixed solely by $\dichi(B)$, independently of the specific quantum channels.

When the source output saturates the bound $d_s = \dichi(B)$, the source cannot exert coherent quantum control over the gate nodes.

\begin{theorem}[Forced classical control at saturation]\label{thm:classical-rigidity}
Whenever $d_s = \dichi(B) \ge 2$, in every faithful valid quantum causal model on $G_B$, all gate mechanism operators are simultaneously block-diagonal on $\mathcal{H}^*_{O_s}$ in a common orthonormal basis $\{|\alpha\rangle\}_{\alpha=1}^{d_s}$:
\begin{equation}
\label{rf:eq:classical-source-response}
 \rho_{a_i|s,b_i}
 = \sum_{\alpha=1}^{d_s}
 |\alpha\rangle\langle\alpha|_{O_s}
 \otimes \rho_{a_i|b_i}^{(\alpha)}.
\end{equation}
\end{theorem}

Theorem~\ref{thm:classical-rigidity} follows by combining the quantum common-cause decomposition with the coloring bound above. Because the commuting gate mechanisms share only $\mathcal{H}^*_{O_s}$, the quantum common-cause decomposition~\cite{allenQuantumCommonCauses2017,barrettQuantumCausalModels2020} splits $\mathcal{H}^*_{O_s}$ into $z$ orthogonal central sectors within which distinct gates act on separate tensor factors. If the gates active on a sector $\alpha$ contained a cycle $C$ of $B$, then $\prod_{i\in C} P_i$ restricted to sector $\alpha$ would be a tensor product of nonzero projectors on distinct factors and could not vanish, contradicting $\prod_{i\in C} P_i = 0$. The active gates on each sector therefore form an acyclic subgraph of $B$, so $z \ge \dichi(B) = d_s$. Because the dimensions of these $z$ nonzero sectors sum to $d_s$, every sector must be one-dimensional, which yields Eq.~\eqref{rf:eq:classical-source-response} (the complete proof, accounting for multiplicity spaces, is given in Appendix~\ref{app:quantum-proofs}).

Because $s$ has no other children in $G_B$, Eq.~\eqref{rf:eq:classical-source-response} makes the full process operator block-diagonal on $\mathcal{H}^*_{O_s}$, so $s$ acts as an operationally classical control register~\cite{wechsQuantumCircuitsClassical2021}; equivalently, dephasing the source output $O_s$ in the basis $\{|\alpha\rangle\}_{\alpha=1}^{d_s}$ leaves the entire process operator $W$ unchanged. We refer to this effect as \emph{forced classical control}. It comes from cyclic feedback rather than the common-cause algebra alone: removing all return edges $c_{ij}\to b_j$ from $G_{\overleftrightarrow{K_3}}$ yields the acyclic graph $G_\varnothing$ with identical gate parent sets $\{s,b_i\}$; this lowers $d_{\mathrm{Q}}$ from $3$ to $2$ and permits a noncommutative source response algebra at $d_s = 3$. For example, on $\mathcal{H}^*_{O_s} = K \oplus K_0$ ($\dim K = 2$, $\dim K_0 = 1$), gate $a_1$ can transmit the qubit in $K$ with a $b_1$-controlled bit flip while $a_2, a_3$ respond only to the sector index and their private parents.

\subsection{Tripartite quantum causal models and classical control on \texorpdfstring{$\overleftrightarrow{K_3}$}{K3}}\label{sec:qcae-tripartite}

Unlike $G_B$, where chordless cycles are controlled by an initial source, the complete bidirected tripartite graph $\overleftrightarrow{K_3}$ [the causal structure of the AFBW process, Fig.~\ref{fig:qs-afbw}(b)] has no initial party: each node lies on chordless $2$-cycles and chorded $3$-cycles and is a common parent of the other two nodes. Writing $I_i\equiv I_{v_i}$ and $O_i\equiv O_{v_i}$ for brevity throughout this subsection, we show that although cycle breaking does not guarantee global validity on general cyclic graphs, on $\overleftrightarrow{K_3}$ pairwise cycle breaking is both necessary and sufficient in arbitrary finite dimensions and strongly constrains every mechanism.

\begin{theorem}[Pairwise cycle breaking on $\overleftrightarrow{K_3}$]\label{thm:k3-qcae}
A faithful quantum causal model $W = \rho_{v_1|v_2v_3}\rho_{v_2|v_1v_3}\rho_{v_3|v_1v_2}$ on $\overleftrightarrow{K_3}$ in arbitrary finite dimensions is valid if and only if
\begin{equation}
 \mathcal{D}_{v_i\leftarrow v_j}\mathcal{D}_{v_j\leftarrow v_i} = 0
 \qquad \text{for every pair } \{i,j\}.
 \label{eq:qcae-three-pairs}
\end{equation}
Whenever Eq.~\eqref{eq:qcae-three-pairs} holds, each output Hilbert space $\mathcal{H}^*_{O_k}$ carries nonzero mutually orthogonal projectors $P_k^i, P_k^j$ ($P_k^i P_k^j = 0$ for distinct $i,j,k$), and every mechanism operator takes the normal form
\begin{equation}
 \rho_{v_i|v_jv_k} = \tau_i \otimes (I - E_i) + K_i,
 \qquad \Tr_{I_i} K_i = E_i,
 \label{eq:qcae-three-form}
\end{equation}
where $\tau_i$ is a density operator on $\mathcal{H}_{I_i}$, $E_i := P_j^i \otimes P_k^i$, and $K_i := (I_{I_i}\otimes E_i)\rho_{v_i|v_jv_k}(I_{I_i}\otimes E_i)$.
\end{theorem}

Necessity of Eq.~\eqref{eq:qcae-three-pairs} is immediate from Theorem~\ref{thm:cae-necessity}, because every pair $\{v_i,v_j\}$ forms a chordless $2$-cycle in $\overleftrightarrow{K_3}$. For sufficiency, as proved in Appendix~\ref{app:quantum-proofs}, pairwise cycle breaking forces the signaling supports $P_k^i$ and $P_k^j$ of $\mathcal{D}_{v_i\leftarrow v_j}$ and $\mathcal{D}_{v_j\leftarrow v_i}$ on the third output space $\mathcal{H}^*_{O_k}$ to be mutually orthogonal. This confines each mechanism's deviation $\Delta_i := \rho_{v_i|v_jv_k} - \tau_i\otimes I$ to the joint sector $E_i = P_j^i\otimes P_k^i$, giving Eq.~\eqref{eq:qcae-three-form}; because the embedded sectors $E_i^{(O)}$ are pairwise orthogonal across $i\neq j$, all cross terms $\Delta_i\Delta_j$ vanish and $W$ automatically satisfies normalization under arbitrary local CPTP operations.

This normal form shows that forced classical control also occurs without an initial source. For two-dimensional output spaces, orthogonality of the nonzero projectors $P_k^i$ and $P_k^j$ forces each $P_k^i$ (and hence each $E_i$) to be rank-one, so Eq.~\eqref{eq:qcae-three-form} reduces to a classical-output AFBW-type process
\begin{equation*}
 \rho_{v_i|v_jv_k} = \tau_i\otimes(I - E_i) + \sigma_i\otimes E_i
\end{equation*}
with distinct input states $\tau_i\neq\sigma_i$. For two-dimensional input spaces, choosing orthogonal pure input states yields the quantum AFBW process, e.g.,
\begin{align}
    \rho_{v_1|v_2v_3} = &\ketbra{0}{0}_{I_1}\otimes (I-\ketbra{01}{01})_{O_2 O_3}\notag\\
    &+ \ketbra{1}{1}_{I_1}\otimes \ketbra{01}{01}_{O_2 O_3},\notag\\
    \rho_{v_2|v_1v_3} = &\ketbra{0}{0}_{I_2}\otimes (I-\ketbra{10}{10})_{O_1 O_3}\notag\\
    &+ \ketbra{1}{1}_{I_2}\otimes \ketbra{10}{10}_{O_1 O_3},\notag\\
    \rho_{v_3|v_1v_2} = &\ketbra{0}{0}_{I_3}\otimes (I-\ketbra{01}{01})_{O_1 O_2}\notag\\
    &+ \ketbra{1}{1}_{I_3}\otimes \ketbra{01}{01}_{O_1 O_2}.
    \label{eq:qafbw}
\end{align}
As in Theorem~\ref{thm:classical-rigidity}, saturating the cycle-breaking dimension bound at every co-parent enforces classical output control, but because $\overleftrightarrow{K_3}$ has no initial party, forced classical control occurs here together with indefinite causal order. Coherent mechanisms in a faithful quantum causal model on $\overleftrightarrow{K_3}$ (without a global future node) therefore require $d_{\mathrm{out}}\ge 3$, so that at least one of the projectors $P_k^i, P_k^j$ can have rank at least two.

This threshold is tight. Taking qubit inputs ($d_{\mathrm{in}}=2$) and qutrit outputs ($d_{\mathrm{out}}=3$) with $\mathcal{H}^*_{O_k}=\operatorname{span}\{\ket{0},\ket{1},\ket{2}\}$, define the orthogonal projectors $Q_{O_k}:=\ketbra{0}{0}+\ketbra{1}{1}$ (rank~$2$) and $R_{O_k}:=\ketbra{2}{2}$ (rank~$1$), together with the unnormalized maximally entangled Choi vector $\ket{\Phi^+}_{I_i O_k}:=\ket{0}_{I_i}\ket{0}_{O_k}+\ket{1}_{I_i}\ket{1}_{O_k}$ of the qubit identity channel $\mathcal{L}(Q_{O_k})\to\mathcal{L}(\mathcal{H}_{I_i})$. Setting
\begin{align}\label{eq:k3-coherent}
 \rho_{v_i|v_jv_k}
 ={}& \ketbra{0}{0}_{I_i}\otimes\bigl(I - R_{O_j}\otimes Q_{O_k}\bigr) \notag\\
    &+ R_{O_j}\otimes \ketbra{\Phi^+}{\Phi^+}_{I_i O_k}
\end{align}
for each cyclic triple $(i,j,k)\in\{(1,2,3),(2,3,1),(3,1,2)\}$ satisfies Eq.~\eqref{eq:qcae-three-form} with $P_j^i=R_{O_j}$, $P_k^i=Q_{O_k}$, and $\Tr_{I_i}\ketbra{\Phi^+}{\Phi^+}_{I_i O_k}=Q_{O_k}$, and hence defines a valid faithful QCM on $\overleftrightarrow{K_3}$ (Definition~\ref{def: qcm}). By cyclic symmetry, whenever party~$v_j$ prepares $\ket{2}$, the process applies the identity channel from the qubit subspace $Q_{O_k}$ of $v_k$ to $I_i$ of $v_i$, transmitting an unknown qubit intact while producing noncommuting output operators on every $\mathcal{H}^*_{O_k}$. Restricting every party's output to $\{\ket{2},\ket{1}\}$ (identifying $0\leftrightarrow\ket{2}$, $1\leftrightarrow\ket{1}$) reproduces the deterministic AFBW process of Eq.~\eqref{eq:qafbw}, so coherent quantum channels and maximal causal-inequality violation already occur together at $d_{\mathrm{out}}=3$.

The transition from classical output control at $d_{\mathrm{out}}=2$ to coherent qubit transmission at $d_{\mathrm{out}}=3$ also gives an operational test of a party's output dimension.

\begin{corollary}[Output dimension from Bell overlap]\label{cor:k3-bell-dimension}
Let $W$ be a valid, faithful, finite-dimensional quantum causal model with commuting mechanisms on $\overleftrightarrow{K_3}$, as in Theorem~\ref{thm:k3-qcae}. Choose distinct parties $v_k$ (sender), $v_i$ (receiver), and $v_j$ (helper). In one use of $W$, perform the following test.

Prepare $\ket{\phi^+}_{RA}=(\ket{00}+\ket{11})/\sqrt{2}$ independently of $W$ and the laboratories, and keep the reference $R$ isolated until readout. The sender discards $I_k$ and encodes $A$ into $O_k$ via $\mathcal{E}$. The helper discards $I_j$ and prepares a fixed state $\omega$ on $O_j$. The receiver decodes $I_i$ into a qubit $B$ via $\mathcal{D}$ and prepares a fixed state on $O_i$. The encoder and decoder are arbitrary local CPTP maps. Assume independent local ancillas, no auxiliary communication or shared resources between laboratories, and no postselection.

With trusted preparation and readout, let $F_{k\to i}=\bra{\phi^+}\rho_{RB}\ket{\phi^+}$ be the Bell overlap of the unconditional final state. Then
\begin{equation*}
 F_{k\to i}>\tfrac{1}{2}
 \quad\Longrightarrow\quad
 \operatorname{rank} P_k^i \ge 2
 \quad\Longrightarrow\quad
 d_{O_k} \ge 3.
\end{equation*}
The bound $F_{k\to i}\le 1/2$ for $d_{O_k}=2$ is tight, and $d_{O_k}=3$ suffices to attain $F_{k\to i}=1$. The witness requires no upper bound on the dimensions of the other parties.
\end{corollary}

\begin{proof}
Write $\rho_i=\rho_{v_i|v_jv_k}$ and let $\mathcal{M}_i$ be its channel from $O_jO_k$ to $I_i$. Each discarded input occurs only in its own mechanism, so trace preservation gives
\begin{equation*}
 \Tr_{I_j I_k} W = \rho_i \otimes I_{O_i^*}.
\end{equation*}
The receiver's fixed output contracts with the identity to give one. Thus the channel from $A$ to $B$ is $\mathcal{D}\circ\mathcal{N}_\omega\circ\mathcal{E}$, where $\mathcal{N}_\omega(X)=\mathcal{M}_i(\omega\otimes X)$. The Choi operator of $\mathcal{N}_\omega$ is
\begin{equation*}
 J_\omega = \Tr_{O_j^*}\!\bigl[(I_{I_i}\otimes\omega^{\mathsf{T}}\otimes I_{O_k^*})\rho_i\bigr],
\end{equation*}
where transposes are taken in the bases defining the Choi operators.

Set $P=P_k^i$. In Eq.~\eqref{eq:qcae-three-form}, $E_i=P_j^i\otimes P$, and $K_i$ is supported on $\mathcal{H}_{I_i}\otimes\operatorname{ran} E_i$. Thus $J_\omega$ has no cross terms between $P$ and $I-P$, and its block on $I-P$ is $\tau_i\otimes(I-P)$. If $P$ has rank one, positivity and $\Tr_{I_i} J_\omega = I$ then imply
\begin{equation*}
 J_\omega = \tau_i\otimes(I - P) + \sigma_\omega\otimes P
\end{equation*}
for a density operator $\sigma_\omega$. Equivalently,
\begin{equation*}
 \mathcal{N}_\omega(X) = \Tr[(I - P^{\mathsf{T}})X]\,\tau_i + \Tr[P^{\mathsf{T}}X]\,\sigma_\omega.
\end{equation*}
This channel measures the sender's output and prepares a state conditioned on the outcome. For any encoder the resulting state on $RI_i$ is separable, and local decoding preserves separability. For qubit states $\alpha,\beta$, $\bra{\phi^+}\alpha\otimes\beta\ket{\phi^+}=\Tr(\alpha^{\mathsf{T}}\beta)/2\le 1/2$, and convexity gives the same bound for $\rho_{RB}$. By Theorem~\ref{thm:k3-qcae}, $P_k^i$ and $P_k^j$ are nonzero and orthogonal; an overlap above $1/2$ thus requires at least two dimensions for $P_k^i$ and at least one more for $P_k^j$.

For $(i,j,k)=(1,2,3)$, Eq.~\eqref{eq:qafbw} with $v_2$ preparing $\ket{0}$ gives computational-basis dephasing from $O_3$ to $I_1$, so identity encoding and decoding yield $F_{3\to 1}=1/2$. In Eq.~\eqref{eq:k3-coherent}, letting $v_2$ prepare $\ket{2}$ and letting $v_3$ map $\ket{b}_A$ isometrically to $\ket{b}_{O_3}$ for $b=0,1$ induces the qubit identity channel to $I_1$, so identity decoding yields $F_{3\to 1}=1$.
\end{proof}

Corollary~\ref{cor:k3-bell-dimension} turns this bound into a test of the sender's output dimension using three Pauli correlations on the reference and decoded qubits, $F_{k\to i} = (1 + \langle X_R X_B\rangle - \langle Y_R Y_B\rangle + \langle Z_R Z_B\rangle)/4$. Under the assumptions of the corollary, a value above $1/2$ on one outgoing link certifies $d_{O_k}\ge 3$; if separate tests on the same $W$ exceed $1/2$ on both outgoing links of $v_k$, the two orthogonal signaling sectors $P_k^i$ and $P_k^j$ each have rank at least two, so $d_{O_k}\ge 4$. Note that this test probes coherence within a signaling sector and does not by itself certify a coherent superposition of causal orders.

On larger cyclic graphs, however, cycle breaking on chordless cycles is generally not sufficient for validity: even in Eq.~\eqref{eq:qafbw}, the spanning $3$-cycles can have all three edges active simultaneously. We turn to general chorded cycles in Sec.~\ref{sec:crc-soc}.

\section{Local Cycle Resolution and Admissible Classical Processes}\label{sec:crc-soc}

Theorem~\ref{thm:cae-necessity} (Sec.~\ref{sec:cae}) requires cycle breaking on every chordless cycle, and on $\overleftrightarrow{K_3}$ this condition alone characterizes all valid faithful realizations (Theorem~\ref{thm:k3-qcae}, Sec.~\ref{sec:quantum-control}). On general cyclic graphs, however, chorded cycles can have all their edges active simultaneously in a valid process. Here we introduce a second local condition for deterministic classical processes and combine it with cycle breaking to form the cycle-resolution criterion (CRC). We prove that the CRC implies validity and use it to construct explicit faithful realizations for all SOC graphs, proving the SOC sufficiency conjecture~\cite{tselentisAdmissibleCausalStructures2023a}.

\subsection{Input freezing and the cycle-resolution criterion}\label{sec:pinning-crc}

To see why cycle breaking is not necessary on every cycle, consider the deterministic classical AFBW process~\cite{baumelerSpaceLogicallyConsistent2016}, given on binary alphabets by $(I_1,I_2,I_3)=\bigl(\overline{O_2}O_3,\,O_1\overline{O_3},\,\overline{O_1}O_2\bigr)$. For its spanning cycle $C=(v_1\to v_2\to v_3\to v_1)$, the three cycle edges are simultaneously active if and only if $\overline{O_3}=\overline{O_1}=\overline{O_2}=1$, yielding the nonempty activation set $A_C=\{(0,0,0)\}$, on which all three party inputs are frozen at $0$. This motivates a second local mechanism, \emph{input freezing}, in which at least one party along the cycle receives a constant input throughout the cycle's activation set. Formally, for a deterministic classical process $I$ on a finite loopless causal structure $G=(V,E)$, a cycle $C$ in $G$ satisfies \emph{input freezing} if $A_C\neq\varnothing$ and there exist a vertex $v\in C$ and a constant $c\in D$ such that $I_v(\vec{o})=c$ for every $\vec{o}\in A_C$.

A chordless cycle can never satisfy input freezing: because $C$ has no chords, for each $v\in C$ its predecessor output $O_{P_C(v)}$ enters no switch function along $C$, so whenever $A_C\neq\varnothing$ the variable $O_{P_C(v)}$ varies freely over $D$ within $A_C$ and forces $I_v$ to take at least two distinct values on $A_C$. Chorded cycles, however, can satisfy either cycle breaking or input freezing. Combining these two alternatives yields the cycle-resolution criterion, which automatically restricts every chordless cycle to cycle breaking.

\begin{definition}[Cycle-resolution criterion]\label{def:crc}
A deterministic classical process on a finite loopless causal structure $G$ satisfies the \emph{cycle-resolution criterion} (CRC) if every directed cycle $C$ in $G$ satisfies either cycle breaking or input freezing (so that, in particular, every chordless directed cycle satisfies cycle breaking).
\end{definition}

Although the CRC constrains individual cycles rather than arbitrary sets of interventions, it is sufficient for validity.

\begin{theorem}[Sufficiency of the cycle-resolution criterion]
\label{thm:ducc-sufficiency}
If a deterministic classical process satisfies the CRC, then it is valid.
\end{theorem}

For binary alphabets ($d=2$), unary local operations and subnetwork restrictions reduce to fixing selected outputs and conditionally negating the remaining components, which preserves self-independence and the CRC while excluding all nonempty even or odd self-dual subnetworks in Richard's forbidden-subnetwork theorem~\cite{richardFixedPointTheorems2013} (Appendix~\ref{proof: sufficiency of CRC}). For arbitrary finite alphabets ($d\ge 3$), Baumeler and Wolf's verification theorem~\cite{baumelerSpaceLogicallyConsistent2016} reduces validity to a complete family of two-valued local test operations, each nontrivial profile of which can be encoded as a binary network on the active parties that inherits the CRC and therefore admits a unique fixed point (Appendices~\ref{proof: sufficiency of CRC} and~\ref{app:iv-finite-reduction}).

\subsection{Constructive realizations for all SOC structures}\label{subsec:iv-d}

By Theorem~\ref{thm:ducc-sufficiency}, proving the SOC sufficiency conjecture~\cite{tselentisAdmissibleCausalStructures2023a} reduces to constructing a faithful deterministic classical process satisfying the CRC for every SOC graph (Definition~\ref{def: SOC graphs}). For a finite loopless directed graph $G=(V,E)$, define the maximum out-degree $\Delta^+(G):=\max_{p\in V}\deg^+(p)$, with the convention $\Delta^+(\varnothing):=0$. Adapting Definition~5 of Ref.~\cite{tselentisAdmissibleCausalStructures2023a} to a common local alphabet yields an explicit realization for every SOC graph.

\begin{theorem}[Constructive SOC sufficiency]
\label{thm:SOC-constructive-sufficiency}
Let $G=(V,E)$ be an SOC graph. For every $d\ge\max\{2,\Delta^+(G)\}$, set $D=\{0,\ldots,d-1\}$. For each $p\in V$, choose an injection $\lambda_p:\Ch(p)\hookrightarrow D$, and define a deterministic classical process $I:D^V\to D^V$ by
\begin{equation}
    I_i(\vec{o}) := \prod_{p\in\Pa(i)} \ind{o_p=\lambda_p(i)}.
    \label{eq:SOC-common-selector}
\end{equation}
Then $I$ is faithful to $G$, satisfies the CRC, and is therefore valid.
\end{theorem}

\begin{proof}
An edge $m\to i$ is active ($G_i^m=1$) if and only if every other parent $p\in\Pa(i)\setminus\{m\}$ satisfies $o_p=\lambda_p(i)$; since $d\ge 2$, varying $o_m$ then toggles $I_i$ between $0$ and $1$, giving $G_I=G$ (including when $\Pa(i)=\varnothing$, where the empty product is constant $1$). For any cycle $C$, the SOC condition yields distinct siblings $u,v\in C$ with a common parent $w$ and $\lambda_w(u)\neq\lambda_w(v)$ by injectivity. If $w\notin\{P_C(u),P_C(v)\}$ (which is always the case when $C$ is chordless), activating the cycle edges into $u$ and $v$ requires $o_w=\lambda_w(u)$ and $o_w=\lambda_w(v)$ simultaneously, so $A_C(I)=\varnothing$. Otherwise, taking $w=P_C(u)$ without loss of generality (hence $w\neq P_C(v)$ by simplicity of $C$), activating the cycle edge into $v$ forces $o_w=\lambda_w(v)\neq\lambda_w(u)$, so either $A_C(I)=\varnothing$ or $I_u(\vec{o})=0$ throughout $A_C(I)$. Thus $I$ satisfies the CRC on every cycle and is valid by Theorem~\ref{thm:ducc-sufficiency}.
\end{proof}

Let $\mathscr{G}_{\mathrm{det}}$ and $\mathscr{G}_{\mathrm{Q}}$ denote the sets of finite loopless directed graphs admitting, respectively, valid faithful deterministic classical realizations and valid faithful quantum causal model realizations.

\begin{corollary}[Equivalence of graph admissibility]
\label{thm:SOC-admissibility-characterization}
For faithful realizations at graph-dependent finite dimensions,
\begin{equation}
    \mathscr{G}_{\mathrm{det}} = \mathscr{G}_{\mathrm{Q}} = \mathrm{SOC}.
    \label{eq:iv-graph-admissibility}
\end{equation}
\end{corollary}

\begin{proof}
Theorem~\ref{thm:SOC-constructive-sufficiency} gives $\mathrm{SOC}\subseteq\mathscr{G}_{\mathrm{det}}$; the diagonal quantum embedding preserves validity and causal structure to give $\mathscr{G}_{\mathrm{det}}\subseteq\mathscr{G}_{\mathrm{Q}}$; and Corollary~\ref{cor:soc-necessity} gives $\mathscr{G}_{\mathrm{Q}}\subseteq\mathrm{SOC}$.
\end{proof}

The construction in Theorem~\ref{thm:SOC-constructive-sufficiency} uses a local alphabet of size $d\ge\max\{2,\Delta^+(G)\}$, which works for every SOC graph but is not always minimal. For the remote-feedback graphs $G_B$, Theorem~\ref{rf:thm:dimension} (Sec.~\ref{sec:quantum-control}) shows that the minimal source output dimension for both deterministic classical and quantum causal models is $\max\{2,\dichi(B)\}$, which is strictly smaller than $\Delta^+(G_B)=\deg^+(s)=|V(B)|$ whenever multiple gate nodes can be active together without forming a cycle. Thus, graph admissibility is determined solely by the SOC condition, whereas the minimal control dimension depends on finer properties of the overlapping cycles, such as $\dichi(B)$. In particular, if local dimensions are unrestricted, no causal structure alone distinguishes commuting-mechanism QCMs from deterministic classical processes; if local dimensions are fixed, however, cyclic causal structure can force control systems to act classically (Sec.~\ref{sec:quantum-control}).

\section{Synthesis, Classification, and Indefinite Causal Order in Binary Processes}\label{sec:boolean}

In Sec.~\ref{sec:crc-soc}, we showed that the cycle-resolution criterion (CRC) is sufficient for validity and yields explicit realizations of all SOC graphs. Here we restrict to deterministic binary processes ($D=\{0,1\}$) to examine how close the CRC is to being necessary and how cycle breaking and input freezing relate to the distinction between dynamical causal order and indefinite causal order (ICO). We first prove that the CRC is both necessary and sufficient for product-term processes, reducing the construction of valid processes in this class to a local constraint-satisfaction problem. We then enumerate all four-partite binary deterministic processes, identify where the global CRC is not necessary, and show that a single cyclic causal structure can admit both dynamical causal order and ICO depending on which CRC condition resolves its cycles.

\subsection{Product-term processes and constraint-based synthesis}\label{sec:product-term}

In the binary setting, a deterministic classical process $I$ composed of product-term functions takes the form
\begin{equation}\label{eq: product form}
    I_i = \bigwedge_{m\in\Pa(i)} (O_m\oplus P_{im}), \qquad i\in [n],
\end{equation}
where $P_{im}=0$ ($P_{im}=1$) specifies a positive (negative) literal and $P_{im}=*$ indicates that $O_m$ does not enter $I_i$; self-independence enforces $P_{ii}=*$. Such a process is represented by an $n\times n$ matrix $P$ with entries in $\{0,1,*\}$.

For product-term functions, both CRC conditions take a direct form in terms of $P$. Setting any single literal to zero forces the entire conjunction to vanish, which resolves chorded cycles (by input freezing when $A_C\neq\varnothing$ and by cycle breaking otherwise), while opposite literals of a shared parent variable across two parties enforce cycle breaking. Within this class, the CRC therefore reduces to a condition on the entries of $P$ and is both necessary and sufficient for validity.

\begin{proposition}[CRC characterization of product-term processes]
\label{prop:crc-product-term}
Let $I$ be a deterministic Boolean process consisting of product-term functions~\eqref{eq: product form}. Then the following statements are equivalent:
\begin{enumerate}
    \item $I$ is a valid deterministic classical process.
    \item $I$ satisfies the CRC.
    \item For every chordless directed cycle $C$ in the causal structure $G_I$, there exist distinct vertices $i,j\in C$ and a common parent $m\in\Pa(i)\cap\Pa(j)$ (necessarily outside $C$) such that $P_{im}\oplus P_{jm}=1$.
\end{enumerate}
\end{proposition}

\begin{proof}
See Appendix~\ref{proof:necessity of CRC for product term}.
\end{proof}

\begin{remark}
\label{rem:richard-and-net}
Processes composed of product-term functions correspond directly to the conjunctive networks (and-nets) of Ref.~\cite{richardFixedPointTheorems2013}, where an external co-parent entering a chordless cycle with opposite literals is precisely a delocalizing vertex. The equivalence $(1)\Leftrightarrow(3)$ thus recovers Corollary~12 of Ref.~\cite{richardFixedPointTheorems2013} (via its Corollaries~1--2), while $(1)\Leftrightarrow(2)$ shows that our general finite-alphabet CRC is tight on this class.
\end{remark}

As an application of Proposition~\ref{prop:crc-product-term}, consider the family of product-term processes on the complete bidirected graph $\overleftrightarrow{K_n}$ ($n\ge 3$) encoded by the matrix $P$ in Table~\ref{n fully-connected}: the subdiagonal entries are $P_{i,i-1}=1$ ($i\ge 2$), all entries strictly below the subdiagonal vanish ($P_{i,j}=0$ for $j<i-1$), the boundary entries satisfy $P_{1,n-1}=0$, $P_{1,n}=1$, and $P_{i,n}=0$ ($2\le i\le n-1$), and all remaining off-diagonal entries $x_{i,j}\in\{0,1\}$ are arbitrary. For $n=3$, this family reduces to the AFBW process up to local output bit flips $O_i\mapsto\overline{O}_i$.

\begin{table}[t]
\centering
\footnotesize
\setlength{\tabcolsep}{3.5pt}
\renewcommand{\arraystretch}{1.22}
\begin{tabular}{cccccccc}
\toprule
& $O_1$ & $O_2$ & $O_3$ & $\dots$ & $O_{n-2}$ & $O_{n-1}$ & $O_n$ \\
\midrule
$I_1$ & $*$ & $x_{1,2}$ & $x_{1,3}$ & $\dots$ & $x_{1,n-2}$ & $0$ & $1$ \\
$I_2$ & $1$ & $*$ & $x_{2,3}$ & $\dots$ & $x_{2,n-2}$ & $x_{2,n-1}$ & $0$ \\
$I_3$ & $0$ & $1$ & $*$ & $\ddots$ & $\vdots$ & $x_{3,n-1}$ & $0$ \\
$\vdots$ & $\vdots$ & $\vdots$ & $\ddots$ & $\ddots$ & $x_{n-3,n-2}$ & $\vdots$ & $0$ \\
$I_{n-2}$ & $0$ & $0$ & $0$ & $1$ & $*$ & $x_{n-2,n-1}$ & $0$ \\
$I_{n-1}$ & $0$ & $0$ & $0$ & $0$ & $1$ & $*$ & $0$ \\
$I_n$ & $0$ & $0$ & $0$ & $0$ & $0$ & $1$ & $*$ \\
\bottomrule
\end{tabular}
\caption{Matrix representation $P$ of the $n$-partite product-term process family on $\overleftrightarrow{K_n}$ ($n\ge 3$).}
\label{n fully-connected}
\end{table}

In $\overleftrightarrow{K_n}$, every pair of parties forms a chordless $2$-cycle: each column $i\in[n-2]$ enforces cycle breaking for all pairs $(i+1,j)$ with $j>i+1$, while columns $n-1$ and $n$ jointly enforce cycle breaking between party~$1$ and every other party. Every process in Table~\ref{n fully-connected} therefore satisfies the CRC and is valid.

Within the product-term class, synthesizing a valid deterministic classical process reduces to a local Boolean constraint-satisfaction problem: assigning values in $\{0,1\}$ to the non-$*$ entries of $P$ subject to the opposite-literal constraint on every chordless cycle. In particular, to construct noncausal processes, one selects a sourceless SOC graph as the support of $P$ and enforces a pair of opposite literals for every chordless cycle.

As shown in Sec.~\ref{sec:quantum-control}, binary alphabets cannot realize every admissible causal structure at arbitrary party number once the required common-cause control dimension exceeds two. To test binary product-term constructions at small party numbers, we exhaustively enumerated all SOC graphs with $n\le 5$ parties and found a faithful product-term realization for every one of them. We also identified four-partite causal structures that admit a unique product-term realization up to party permutations and local bit relabelings.

\subsection{Four-partite classification and indefinite causal order}\label{sec:4p-ico}

To test where CRC necessity fails beyond product-term functions and how ICO arises in binary processes, we exhaustively enumerate all valid deterministic classical processes in the $(4,2,2)$ setting (four parties, each with one input bit and one output bit). In the $(3,2,2)$ setting, Baumeler and Wolf characterized the full polytope by vertex enumeration~\cite{baumelerSpaceLogicallyConsistent2016}. To make the four-partite search tractable, we combine symmetry reduction with iterative pruning based on Richard's forbidden-subnetwork theorem~\cite{richardFixedPointTheorems2013} (see Appendix~\ref{enumeration}). This search yields $1{,}291$ equivalence classes under party permutations and local bit relabelings, realizing $69$ nonisomorphic causal structures. The full catalog of structures and equivalence-class counts is presented in Appendix~\ref{classfication}.

\begin{figure}[t]
    \centering
    \begin{subfigure}[b]{0.32\linewidth}
        \centering
        \includegraphics[width=\textwidth]{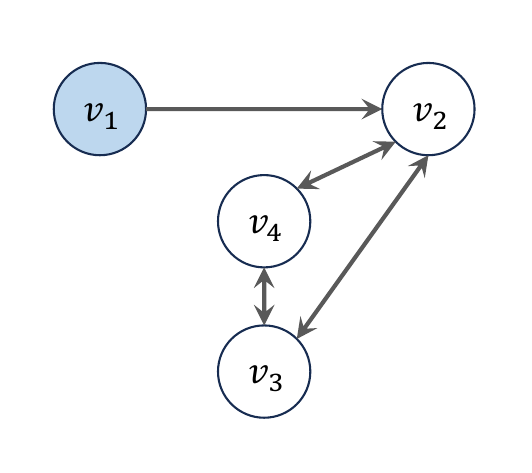}
        \caption{Graph~52}
    \end{subfigure}%
    \hfill
    \begin{subfigure}[b]{0.32\linewidth}
        \centering
        \includegraphics[width=\textwidth]{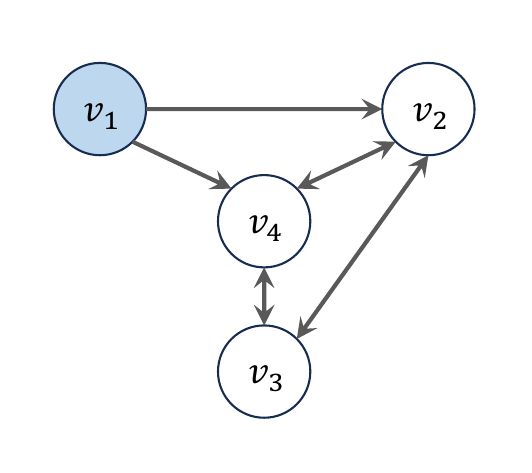}
        \caption{Graph~53}
    \end{subfigure}%
    \hfill
    \begin{subfigure}[b]{0.32\linewidth}
        \centering
        \includegraphics[width=\textwidth]{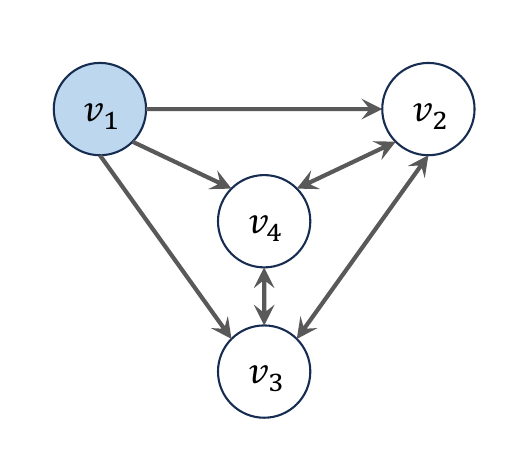}
        \caption{Graph~54}
    \end{subfigure}
    \caption{AFBW-switch causal structures (Graphs~52--54), with the initial party $v_1$ shaded blue. Fixing the output of $v_1$ selects one of two tripartite subprocesses on $\{v_2, v_3, v_4\}$. In $(4,2,2)$, every process on Graph~52 exhibits induced ICO, while Graphs~53 and~54 admit both induced ICO and dynamical causal order.}
    \label{fig:Circle Switch}
\end{figure}

Among all $1{,}291$ equivalence classes, $1{,}287$ satisfy the CRC directly. The remaining four classes all belong to a single causal structure, Graph~54 (Fig.~\ref{fig:Circle Switch}), and can be parameterized by two bits $(a,b)\in\{0,1\}^2$, with $I_1 = 1$ and
\begin{equation}\label{eq:UCC counter}
    (I_2,I_3,I_4)_{a,b} = \begin{cases}
    (\overline{x}_3\vee\overline{x}_4,\,\overline{x}_2\vee x_4,\,\overline{x}_2\overline{x}_3),
    & O_1=0, \\[3pt]
    (O_4\overline{O}_3,\,\overline{O}_2\overline{O}_4,\,\overline{O}_2\vee\overline{O}_3),
    & O_1=1,
    \end{cases}
\end{equation}
where $x_i = O_i \oplus s_i$ ($i=2,3,4$) with $(s_2,s_3,s_4) = (b,ab,a\overline{b})$.

These four classes violate the global CRC because on each $3$-cycle no party's input stays constant across the full activation set. For instance, the activation set of the cycle $C=(v_2\to v_4\to v_3\to v_2)$ is $A_C = \{p_{a,b},q\}$, where $p_{a,b} = (0,\overline{b}, ab, \overline{a}\vee b)$ and $q = (1,0,1,1)$; the process evaluates to $(I_2,I_3,I_4) = (1,1,0)$ at $p_{a,b}$ but to $(0,0,1)$ at $q$. Here, however, $v_1$ is an initial party whose output $O_1\in\{0,1\}$ selects between two valid tripartite AFBW-type subprocesses on $\{v_2,v_3,v_4\}$; each branch satisfies the CRC individually, with the cycle inputs frozen to opposite values in the two branches. Applying the CRC separately to each branch of the initial party therefore recovers all $1{,}291$ equivalence classes, so the CRC characterizes nearly the entire $(4,2,2)$ process space.

We now classify the causal order of the $69$ causal structures in terms of their initial and final parties.

\begin{definition}[Necessary condition for a causal process]\label{def: causal process}
If a process is causal, then its causal structure must contain at least one party $v_i$ satisfying $\deg^-(v_i)=0$.
\end{definition}

Any process violating Definition~\ref{def: causal process} is noncausal, as in the tripartite AFBW process~\cite{baumelerSpaceLogicallyConsistent2016}. However, the explicit solutions in our $(4,2,2)$ catalog show that a process with an initial party can still reduce to a sourceless noncausal subprocess once that party's output is fixed. We therefore distinguish two forms of ICO.

\begin{definition}[ICO in deterministic classical processes]
\label{Definition: ICO}
A deterministic classical process on a nonempty set of parties exhibits ICO if and only if one of the following conditions holds:
\begin{itemize}
    \item \emph{Intrinsic ICO:} the process has no initial party.
    \item \emph{Induced ICO:} the process has at least one initial party. At each step, a joint output assignment for all initial parties of the current process induces a subprocess on the remaining parties; at least one finite sequence of such assignments yields a nonempty subprocess with no initial party.
\end{itemize}
\end{definition}

Of the $69$ admissible causal structures in $(4,2,2)$, Graphs~1--9 are disconnected; Graph~8 simply pairs the tripartite AFBW structure with an isolated party and thus exhibits induced ICO under Definition~\ref{Definition: ICO}. The remaining $60$ structures are precisely the connected four-partite SOC graphs, classified in Table~\ref{tab:causal-structures} by the presence of initial and final parties. Among these connected graphs, Graphs~55--57 (Fig.~\ref{fig:4p-graphs-55-57}) and Graphs~58--69 (Fig.~\ref{fig:4p-graphs-58-69}) have no initial party, so every valid process on them exhibits intrinsic ICO. Graphs~52--54 (Fig.~\ref{fig:Circle Switch}) are the only connected structures with an initial party that admit induced ICO, because fixing the output of $v_1$ can select a tripartite AFBW subprocess.

\begin{table}[t]
    \centering
    \small
    \setlength{\tabcolsep}{3pt}
    \renewcommand{\arraystretch}{1.15}
    \caption{Classification of the $60$ connected four-partite SOC causal structures by the presence of initial and final parties.}
    \label{tab:causal-structures}
    \begin{tabular}{@{}p{0.14\linewidth}p{0.13\linewidth}p{0.13\linewidth}p{\dimexpr0.60\linewidth-6\tabcolsep\relax}@{}}
        \toprule
        Graphs & \shortstack[l]{Initial\\parties}
               & \shortstack[l]{Final\\parties}
               & Causal properties \\
        \midrule
        10--38 & Yes & Yes
        & \raggedright No ICO.
        \tabularnewline
        39--54 & Yes & No
        & \raggedright Only AFBW-switch graphs, Graphs~52--54, admit induced ICO (Fig.~\ref{fig:Circle Switch}).
        \tabularnewline
        55--57 & No & Yes
        & \raggedright All processes exhibit intrinsic ICO (an AFBW subprocess extended by a final party; Fig.~\ref{fig:4p-graphs-55-57}).
        \tabularnewline
        58--69 & No & No
        & \raggedright All processes exhibit intrinsic ICO
          (Fig.~\ref{fig:4p-graphs-58-69}).
        \tabularnewline
        \bottomrule
    \end{tabular}
\end{table}

To characterize induced ICO on Graphs~52--54, we examine the pairs of tripartite subprocesses selected by the two outputs of the initial party~$v_1$. Every valid $(4,2,2)$ process on Graph~52 exhibits induced ICO, while Graphs~53 and~54 admit both induced ICO and dynamical causal order. Two explicit processes on Graph~53 (both with constant initial input $I_1 = 0$) show how this difference arises from cycle resolution. In the first example (induced ICO),
\begin{equation}
    (I_2,I_3,I_4) =
    \begin{cases}
        (\overline{O_3}\vee O_4,\, O_2 O_4,\, O_2\vee O_3),
            & O_1=0,\\
        (O_3\overline{O_4},\, O_2 O_4,\,
         \overline{O_2}\,\overline{O_3}),
            & O_1=1,
    \end{cases}
\end{equation}
both branches realize the AFBW process. In the second example (dynamical causal order),
\begin{equation}
    (I_2,I_3,I_4) =
    \begin{cases}
        (0,\,\overline{O_2}\,\overline{O_4},\, O_2 O_3),
            & O_1=0,\\
        (O_3 O_4,\, \overline{O_2}\,\overline{O_4},\, 0),
            & O_1=1,
    \end{cases}
\end{equation}
neither branch contains a subprocess with intrinsic ICO. In Graph~53, the two $3$-cycles satisfy input freezing in the first process and cycle breaking in the second. Thus, a single cycle in a fixed causal structure can be resolved by either alternative of the CRC, and which alternative holds determines whether ICO occurs.

We next give representative classes with intrinsic ICO in Graphs~58--69 (shown in Appendix~\ref{classfication}, Fig.~\ref{fig:4p-graphs-58-69}), listed up to party relabeling. Graphs~58--60 each admit a unique equivalence class, all realizable by product-term functions:
\begin{align*}
    \text{Graph~58:}\quad (I_1,I_2,I_3,I_4) &= (O_2O_3,\, \overline{O}_3O_4,\, \overline{O}_2\overline{O}_4,\, O_1), \\
    \text{Graph~59:}\quad (I_1,I_2,I_3,I_4) &= (O_2O_3,\, \overline{O}_3O_4,\, O_1\overline{O}_2\overline{O}_4,\, O_1), \\
    \text{Graph~60:}\quad (I_1,I_2,I_3,I_4) &= (O_2O_3,\, O_1\overline{O}_3,\, \overline{O}_1\overline{O}_2O_4,\, O_1).
\end{align*}
In Graph~61, all six equivalence classes take the parameterized form
\begin{equation}
    (I_1,I_2,I_3,I_4) = (O_2O_3,\, F_2\wedge\overline{O}_3,\, F_3\wedge\overline{O}_2,\, O_1),
\end{equation}
where $(F_2, F_3)$ satisfies $F_2 \wedge F_3 = 0$ and ranges over the six pairs in Table~\ref{tab:logic_equivalence} (with $x\odot y := \overline{x\oplus y}$ denoting XNOR). In all of these classes on Graphs~58--61, because $I_4 = O_1$ is an identity relay, coarse-graining $v_1$ and $v_4$ into one effective party reduces the causal structure to that of the tripartite AFBW process.

\begin{table}[t]
\centering
\footnotesize
\setlength{\tabcolsep}{4pt}
\renewcommand{\arraystretch}{1.3}
\begin{tabular}{ccccccc}
\toprule
& $C_1$ & $C_2$ & $C_3$ & $C_4$ & $C_5$ & $C_6$ \\
\midrule
$F_2$ & $\overline{O}_1 O_4$ & $O_1\overline{O}_4$ & $\overline{O}_1\overline{O}_4$ & $\overline{O_1O_4}$ & $O_1\oplus O_4$ & $O_1\oplus O_4$ \\
$F_3$ & $O_1O_4$ & $O_1O_4$ & $O_1O_4$ & $O_1O_4$ & $O_1O_4$ & $O_1\odot O_4$ \\
\bottomrule
\end{tabular}
\caption{Equivalence classes of pairs $(F_2, F_3)$ for Graph~61, with $x\odot y := \overline{x\oplus y}$ denoting XNOR.}
\label{tab:logic_equivalence}
\end{table}

For an example of intrinsic ICO beyond product-term functions, consider one of the $115$ classes on the complete graph Graph~69 ($\overleftrightarrow{K_4}$):
\begin{align}\label{eq: fullconnected}
    (I_1,I_2,I_3,I_4) = \bigl(&O_2O_3O_4,\; O_1\overline{O}_3O_4,\notag\\
    &(O_1\oplus O_2)\overline{O}_4,\; O_1\wedge \overline{O_2O_3}\bigr).
\end{align}
Its switch functions $G_i^j$ (Table~\ref{tab:switch function}) show how each cycle is resolved. Every $2$-cycle satisfies cycle breaking. Of the six $4$-cycles, only $(1, 4, 3, 2)$ satisfies input freezing, and the other five satisfy cycle breaking. Of the $3$-cycles, both orientations on $\{1, 2, 3\}$ and $\{1, 2, 4\}$ satisfy cycle breaking, while both orientations on $\{1, 3, 4\}$ and $\{2, 3, 4\}$ satisfy input freezing.

\begin{table}[t]
\centering
\renewcommand{\arraystretch}{1.2}
\setlength{\tabcolsep}{6pt}
\begin{tabular}{ccccc}
\toprule
      & $O_1$ & $O_2$ & $O_3$ & $O_4$ \\
\midrule
$I_1$ & --- & $O_3O_4$ & $O_2O_4$ & $O_2O_3$ \\
$I_2$ & $\overline{O}_3O_4$ & --- & $O_1O_4$ & $O_1\overline{O}_3$ \\
$I_3$ & $\overline{O}_4$ & $\overline{O}_4$ & --- & $O_1\oplus O_2$ \\
$I_4$ & $\overline{O_2O_3}$ & $O_1 O_3$ & $O_1 O_2$ & --- \\
\bottomrule
\end{tabular}
\caption{Switch functions $G_i^j$ of the non-product-term process~\eqref{eq: fullconnected} on Graph~69.}
\label{tab:switch function}
\end{table}

Our $(4,2,2)$ catalog shows that inequivalent processes can share a causal structure while differing in whether they exhibit ICO, because the same cycles can satisfy different alternatives of the CRC. Detecting ICO therefore requires examining the local mechanisms rather than the causal structure alone. Across these ICO families, the tripartite AFBW process appears repeatedly, either as an induced subprocess or after coarse-graining two parties into one, consistent with the Markovian structure of deterministic classical processes.

\section{Discussion and Outlook}\label{sec:discussion}

Within commuting-mechanism quantum causal models, a causal structure alone does not separate quantum from classical realizations when finite dimensions are unrestricted: constructing realizations via the cycle-resolution criterion (Theorem~\ref{thm:SOC-constructive-sufficiency}) settles the SOC sufficiency conjecture~\cite{tselentisAdmissibleCausalStructures2023a} and shows that deterministic classical processes and commuting-mechanism QCMs have the same admissible causal structures. At fixed dimension, however, cyclic causal structure can force a quantum controller to behave classically. Whenever a shared co-parent saturates the cycle-breaking dimension bound (Theorem~\ref{thm:classical-rigidity}, or qubit outputs in Theorem~\ref{thm:k3-qcae} on $\overleftrightarrow{K_3}$), all controlled mechanisms diagonalize in a common basis, so dephasing the control output leaves the process unchanged. If each branch is causally ordered (as in Theorem~\ref{thm:classical-rigidity}), this gives classical control of causal order as in QC-CCs~\cite{wechsQuantumCircuitsClassical2021,wechsAllCausallySeparable2026}; on $\overleftrightarrow{K_3}$, classical output control coexists with ICO. Retaining coherent quantum control or coherent transmission across a cyclic causal structure therefore requires either raising co-parent dimensions strictly above the cycle-breaking bound, as in our qutrit construction on $\overleftrightarrow{K_3}$ [Eq.~\eqref{eq:k3-coherent}], or attaching a coherent global future node through a unitary extension, as in QC-QCs~\cite{wechsQuantumCircuitsClassical2021,motheCorrelationsQuantumCircuits2026}.

Our cycle-level criteria and global characterizations of cyclic processes have complementary strengths. In the deterministic classical setting, event-list and Fourier methods~\cite{dourdentWhatMakesCausal2026} give necessary and sufficient validity conditions for all processes, including the four branch-conditioned Graph~54 classes [Eq.~\eqref{eq:UCC counter}] missed by uniform input freezing; the CRC itself is necessary and sufficient for product-term processes (Proposition~\ref{prop:crc-product-term}), recovering Ref.~\cite{richardFixedPointTheorems2013}. In turn, local cycle resolution yields explicit realizations for arbitrary SOC graphs, classifies Graphs~52--54 from Ref.~\cite{baumelerFlowDynamicalCausal2025} (showing that Graphs~53 and~54 admit both dynamical causal order and induced ICO), and extends directly to operator-level dimension and classical-control bounds in QCMs. One limitation of our dichromatic-number bound is that it assumes a single external source controlling all chordless cycles, whereas multiple co-parents can reduce individual dimensions.

Several open questions follow from these results. On the formal side, cycle breaking carries over directly to quantum causal models (Theorem~\ref{thm:cae-necessity}) and already characterizes faithful realizations on $\overleftrightarrow{K_3}$ (Theorem~\ref{thm:k3-qcae}), but input freezing has no obvious quantum analogue. Combining cycle breaking with sectorial causal structures and consistent extended circuits~\cite{ormrodCausalStructurePresence2023,vanrietveldeConsistentCircuitsIndefinite2023} may yield a local criterion beyond commuting mechanisms. Physically, tracing out a global future node corresponds to losing coherent access to the final output, for example through photon loss or decoherence. In that regime, cyclic feedback forces low-dimensional controllers to act as classical switches (already for qubits on $\overleftrightarrow{K_3}$), so higher-dimensional encodings such as time-bin, path, or orbital-angular-momentum qudits are needed to preserve coherent routing alongside ICO in multi-party photonic setups and quantum networks~\cite{rozemaExperimentalAspectsIndefinite2024,chenDeviceIndependentCertification2026}. Causal structure alone certifies neither quantumness (Corollary~\ref{thm:SOC-admissibility-characterization}) nor ICO (Graphs~53--54). These dimension-dependent bounds on classical control already yield an operational output dimension witness on $\overleftrightarrow{K_3}$ using three Pauli correlations (Corollary~\ref{cor:k3-bell-dimension}) and motivate broader semi-device-independent tests~\cite{AraujoWitnessingcausalnonseparability2015,vanderlugtDeviceindependentCertificationIndefinite2023,baumelerGraphicalTestsCausality2025} separating coherent quantum control from classical switching, as well as studies of how ICO advantages in computation, communication, and metrology~\cite{AraujoComputationalAdvantageQuantumControlled2014b,GuerinExponentialCommunicationComplexity2016,ZhaoQuantumMetrologyIndefinite2020a} persist under partial decoherence of the causal future. Together with work on spacetime embeddings and time-delocalized realizations~\cite{oreshkovTimedelocalizedQuantumSubsystems2019,wechsExistenceProcessesViolating2023,purvesQuantumTheoryCannot2021,vilasiniEmbeddingCyclicInformationtheoretic2024}, local cycle-breaking bounds thus provide a clear guide to the system dimensions and coherence needed to realize quantum causal control in future experiments and networks.

\begin{acknowledgments}
This work was supported by the NSFC (No.~12574536).
\end{acknowledgments}

\appendix

\section{Proofs of Quantum Cycle-Breaking, Dimension, Classical-Control, and Tripartite Results}\label{app:quantum-proofs}

Throughout this appendix, we label the input and output systems of party $u\in V$ by $I_u \equiv u^{\mathrm{in}}$ and $O_u \equiv u^{\mathrm{out}}$, with Hilbert-space dimensions $d_{I_u} := \dim\mathcal{H}_{I_u}$ and $d_{O_u} := \dim\mathcal{H}^*_{O_u}$, and write $I_X$ and $O_X$ for the composite input and output systems with Hilbert spaces $\mathcal{H}_{I_X} := \bigotimes_{u\in X}\mathcal{H}_{I_u}$ and $\mathcal{H}^*_{O_X} := \bigotimes_{u\in X}\mathcal{H}^*_{O_u}$ for any subset $X\subseteq V$.

\subsection{Proofs of Theorem~\ref{thm:cae-necessity} and Corollary~\ref{cor:soc-necessity}}

\begin{proof}[Proof of Theorem~\ref{thm:cae-necessity}]
Let $W = \prod_{u\in V}\rho_{u|\Pa(u)}$ be a valid quantum causal model on causal structure $G=(V,E)$, where each mechanism operator $\rho_{u|\Pa(u)} \in \mathcal{L}(\mathcal{H}_{I_u}\otimes\mathcal{H}^*_{O_{\Pa(u)}})$ satisfies $\rho_{u|\Pa(u)} \succeq 0$, $\Tr_{I_u}\rho_{u|\Pa(u)} = I_{O_{\Pa(u)}}$, and $[\rho_{u|\Pa(u)},\rho_{w|\Pa(w)}] = 0$ for all $u,w\in V$. Let $C=(v_{i_1}\to\cdots\to v_{i_k}\to v_{i_1})$ ($k\ge 2$) be a chordless cycle in $G$.

\emph{Step 1: Pairwise commutativity of cycle signaling derivatives.}
Because $C$ is chordless, for every $v\in C$ its cycle predecessor $P_C(v)$ has no edge to any $w\in C\setminus\{v\}$; hence $O_{P_C(v)}$ appears only in $\rho_{v|\Pa(v)}$ among $\{\rho_{w|\Pa(w)}\}_{w\in C}$, and $E_C = \bigcup_{v\in C} Ex_v \subseteq V\setminus C$. For distinct $v,w\in C$, the superoperator $\id - \Rop_{O_{P_C(v)}}$ acts solely on $\mathcal{H}^*_{O_{P_C(v)}}$, on which $\rho_{w|\Pa(w)}$ acts as the identity, so
\begin{equation*}
    [\mathcal{D}_{v\leftarrow P_C(v)},\rho_{w|\Pa(w)}]
    = (\id - \Rop_{O_{P_C(v)}})\bigl([\rho_{v|\Pa(v)},\rho_{w|\Pa(w)}]\bigr) = 0.
\end{equation*}
Applying $\id - \Rop_{O_{P_C(w)}}$, which likewise commutes with multiplication by $\mathcal{D}_{v\leftarrow P_C(v)}$ since $P_C(w)\notin \Pa(v)$, gives $[\mathcal{D}_{v\leftarrow P_C(v)},\mathcal{D}_{w\leftarrow P_C(w)}] = 0$. The cycle signaling operator $\mathscr{D}_C := \prod_{v\in C}\mathcal{D}_{v\leftarrow P_C(v)}$ is therefore independent of factor ordering and Hermitian.

\emph{Step 2: Elimination of all exterior parties $V\setminus C$.}
For every exterior party $u\in V\setminus C$, fix its local CPTP operation to discard its input and prepare a density operator $\tau_u \in \mathcal{L}(\mathcal{H}^*_{O_u})$ ($\tau_u\succeq 0$, $\Tr_{O_u}\tau_u = 1$), with Choi operator $M_u = I_{I_u}\otimes \tau_u$ satisfying $\Tr_{O_u} M_u = I_{I_u}$. Let $\tau_u$ be an arbitrary state for each $u\in E_C$, forming the product state $\tau_E := \bigotimes_{u\in E_C}\tau_u$ on $O_{E_C}$ (with $\tau_E = 1$ if $E_C = \varnothing$), and fix a state $\tau_u$ for each $u\in V\setminus(C\cup E_C)$. Define the induced operator on $C$ by
\begin{align*}
    W_C(\tau_E)
    := \Tr_{I_{V\setminus C} O_{V\setminus C}}\!\biggl[
       W\biggl(I_{I_C O_C} \otimes \bigotimes_{u\in V\setminus C}(I_{I_u}\otimes \tau_u)\biggr)
       \biggr].
\end{align*}
Because all mechanisms commute pairwise, we may write $W = \bigl(\prod_{v\in C}\rho_{v|\Pa(v)}\bigr)\bigl(\prod_{u\in V\setminus C}\rho_{u|\Pa(u)}\bigr)$. For any $u\in V\setminus C$, the input space $\mathcal{H}_{I_u}$ appears solely in $\rho_{u|\Pa(u)}$, while every other mechanism and every $M_w$ ($w\in V\setminus C$) acts as the identity on $\mathcal{H}_{I_u}$. Tracing out $I_u$ sequentially over all $u\in V\setminus C$ therefore applies $\Tr_{I_u}\rho_{u|\Pa(u)} = I_{O_{\Pa(u)}}$ directly to each exterior mechanism, eliminating all exterior channels and leaving
\begin{align*}
    &\Tr_{I_{V\setminus C}}\!\biggl[
    W\biggl(I_{I_C O_C}\otimes \bigotimes_{u\in V\setminus C}(I_{I_u}\otimes\tau_u)\biggr)
    \biggr]\\
    &\quad= \left(\prod_{v\in C}\rho_{v|\Pa(v)}\right)
      \left(I_{I_C O_C}\otimes \bigotimes_{u\in V\setminus C}\tau_u\right).
\end{align*}
Every parent of $C$ lies in $C\cup E_C$, so $\prod_{v\in C}\rho_{v|\Pa(v)}$ acts trivially on $O_{V\setminus(C\cup E_C)}$; tracing out $O_{V\setminus(C\cup E_C)}$ therefore contributes the factor $\prod_{u\in V\setminus(C\cup E_C)}\Tr_{O_u}(\tau_u) = 1$. By cyclicity of the partial trace over $O_{E_C}$, we obtain
\begin{equation*}
    W_C(\tau_E)
    = \Tr_{O_{E_C}}\!\left[(\tau_E\otimes I_{I_C O_C})\prod_{v\in C}\rho_{v|\Pa(v)}\right].
\end{equation*}
Moreover, for any local CPTP operations $\{M_v\}_{v\in C}$ on $C$, validity of $W$ implies $\Tr\bigl[W_C(\tau_E)\bigotimes_{v\in C} M_v\bigr] = \Tr\bigl[W\bigl(\bigotimes_{v\in C} M_v \otimes \bigotimes_{u\in V\setminus C} M_u\bigr)\bigr] = 1$.

\emph{Step 3: Vanishing under $\mathcal{P}_C$ via Hermitian perturbations and complex multilinearity.}
Consider the projector $\mathcal{P}_C := \prod_{v\in C}(\id - \Rop_{O_v})$ on $\mathcal{L}(\mathcal{H}_{I_C}\otimes\mathcal{H}^*_{O_C})$. Each $\Rop_{O_v}(X) = (I_{O_v}/d_{O_v})\otimes\Tr_{O_v} X$ is Hermiticity-preserving and self-adjoint with respect to the Hilbert--Schmidt inner product, as $\Tr[A^\dagger \Rop_{O_v}(B)] = d_{O_v}^{-1}\Tr[(\Tr_{O_v}A^\dagger)(\Tr_{O_v}B)] = \Tr[\Rop_{O_v}(A)^\dagger B]$; hence $\mathcal{P}_C$ is self-adjoint and satisfies $\Tr[W_C(\tau_E)\,\mathcal{P}_C(Y)] = \Tr[\mathcal{P}_C(W_C(\tau_E))\,Y]$ for every $Y\in\mathcal{L}(\mathcal{H}_{I_C}\otimes\mathcal{H}^*_{O_C})$.

For each $v\in C$, let $Z_v \in \mathcal{L}(\mathcal{H}_{I_v}\otimes\mathcal{H}^*_{O_v})$ be any Hermitian operator satisfying $\Tr_{O_v} Z_v = 0$. For sufficiently small real $|t_v|$, the operator $M_v(t_v) := I_{I_v O_v}/d_{O_v} + t_v Z_v$ is positive semidefinite and satisfies $\Tr_{O_v} M_v(t_v) = I_{I_v}$, so it defines a valid CPTP map on $v$. Validity of $W_C(\tau_E)$ yields
\begin{equation*}
    \Tr\!\left[W_C(\tau_E)\bigotimes_{v\in C}\left(\frac{I_{I_v O_v}}{d_{O_v}} + t_v Z_v\right)\right] = 1
\end{equation*}
on an open neighborhood of $t = (t_v)_{v\in C} = 0$. Differentiating with respect to $\prod_{v\in C} t_v$ at $t=0$ extracts the multilinear term and yields
\begin{equation*}
    \Tr\!\left[W_C(\tau_E)\bigotimes_{v\in C} Z_v\right] = 0.
\end{equation*}
Now let $A_v \in \mathcal{L}(\mathcal{H}_{I_v}\otimes\mathcal{H}^*_{O_v})$ ($v\in C$) be arbitrary operators, and decompose each into Hermitian parts $A_v = B_v + i C_v$. Since $\id - \Rop_{O_v}$ preserves Hermiticity and annihilates $\Tr_{O_v}$ (as $\Tr_{O_v}(\id - \Rop_{O_v})X = \Tr_{O_v}X - \Tr_{O_v}X = 0$), both $(\id - \Rop_{O_v})B_v$ and $(\id - \Rop_{O_v})C_v$ are valid perturbations $Z_v$. Expanding by complex multilinearity and invoking self-adjointness of $\mathcal{P}_C$ gives
\begin{align*}
    0 &= \Tr\!\left[W_C(\tau_E)\bigotimes_{v\in C}(\id - \Rop_{O_v})A_v\right]\\
      &= \Tr\!\left[\mathcal{P}_C\bigl(W_C(\tau_E)\bigr)\bigotimes_{v\in C} A_v\right].
\end{align*}
Since elementary tensors $\bigotimes_{v\in C} A_v$ span $\mathcal{L}(\mathcal{H}_{I_C}\otimes\mathcal{H}^*_{O_C})$, it follows that $\mathcal{P}_C(W_C(\tau_E)) = 0$.

\emph{Step 4: Deduction of $\mathscr{D}_C = 0$.}
Because $E_C\subseteq V\setminus C$, the spaces $O_C$ and $O_{E_C}$ are disjoint, so $\mathcal{P}_C$ commutes with $\Tr_{O_{E_C}}$ and with multiplication by $\tau_E\otimes I_{I_C O_C}$. Reindexing $\mathcal{P}_C = \prod_{v\in C}(\id - \Rop_{O_{P_C(v)}})$ via the bijection $v\mapsto P_C(v)$ on $C$, chordlessness implies that each factor $(\id - \Rop_{O_{P_C(v)}})$ acts exclusively on $\rho_{v|\Pa(v)}$, producing $\mathcal{D}_{v\leftarrow P_C(v)}$ and yielding Eq.~\eqref{eq:cae_proof}:
\begin{equation*}
    0 = \mathcal{P}_C\bigl(W_C(\tau_E)\bigr)
      = \Tr_{O_{E_C}}\!\left[(\tau_E\otimes I_{I_C O_C})\mathscr{D}_C\right].
\end{equation*}
If $E_C = \varnothing$, this directly gives $\mathscr{D}_C = 0$. Otherwise, because density operators $\tau_u$ span $\mathcal{L}(\mathcal{H}^*_{O_u})$ over $\mathbb{C}$ for each $u\in E_C$, product states $\tau_E = \bigotimes_{u\in E_C}\tau_u$ span $\mathcal{L}(\mathcal{H}^*_{O_{E_C}})$; linearity then forces $\Tr[(X\otimes Y)\mathscr{D}_C] = 0$ for all $X\in\mathcal{L}(\mathcal{H}^*_{O_{E_C}})$ and $Y\in\mathcal{L}(\mathcal{H}_{I_C}\otimes\mathcal{H}^*_{O_C})$, proving $\mathscr{D}_C = 0$.

\emph{Step 5: Classical diagonal reduction.}
Now let $I=(I_1,\ldots,I_n)$ be a valid deterministic classical process on $G$ over a finite alphabet $D = \{0,\ldots,d-1\}$ (the same argument applies verbatim when parties carry distinct finite alphabets $D_{I_v}, D_{O_v}$). Embed $I$ diagonally in the computational basis via the commuting CPTP Choi operators
\begin{align*}
    \rho_{v|\Pa(v)}
    := \sum_{\vec{o}_{\Pa(v)}\in D^{\Pa(v)}}
       &\ketbra{I_v(\vec{o}_{\Pa(v)})}{I_v(\vec{o}_{\Pa(v)})}_{I_v}\\
       &\otimes \ketbra{\vec{o}_{\Pa(v)}}{\vec{o}_{\Pa(v)}}_{O_{\Pa(v)}}.
\end{align*}
For any local quantum CPTP maps $\{M_v\}_{v\in V}$, because $W = \prod_{v\in V}\rho_{v|\Pa(v)}$ is diagonal in the computational basis, $\Tr\bigl[W\bigotimes_{v\in V} M_v\bigr]$ depends only on the classical transition probabilities $p_v(o_v|i_v) := \langle i_v, o_v|M_v|i_v, o_v\rangle$. Writing each stochastic map $p_v$ as a convex combination of deterministic local functions $\ell_v:D\to D$, validity of $I$ implies that every deterministic profile yields a unique fixed point, so $\Tr\bigl[W\bigotimes_{v\in V} M_v\bigr] = 1$. Thus $W$ is a valid quantum causal model, and hence $\mathscr{D}_C = 0$ on every chordless cycle $C$.

For each $v\in C$ with $p := P_C(v)$, the operator $\mathcal{D}_{v\leftarrow p} = (\id - \Rop_{O_p})\rho_{v|\Pa(v)}$ is diagonal in the computational basis, with diagonal entry at $(i_v, o_p, \vec{o}_{Ex_v})$ given by
\begin{equation*}
    \Delta_v(i_v, o_p; \vec{o}_{Ex_v})
    := \delta_{i_v,\, I_v(o_p,\vec{o}_{Ex_v})}
       - \frac{1}{d}\sum_{x\in D}\delta_{i_v,\, I_v(x,\vec{o}_{Ex_v})}.
\end{equation*}
If $G_v^p(\vec{o}_{Ex_v}) = 0$, then $x\mapsto I_v(x,\vec{o}_{Ex_v})$ is constant on $D$, so $\Delta_v(i_v,o_p;\vec{o}_{Ex_v}) = 0$ for all $(i_v,o_p)$. Conversely, if $G_v^p(\vec{o}_{Ex_v}) = 1$, then $x\mapsto I_v(x,\vec{o}_{Ex_v})$ takes at least two distinct values on $D$; hence for any $o_p^*\in D$ and $i_v^* := I_v(o_p^*,\vec{o}_{Ex_v})$, at most $d-1$ values of $x\in D$ satisfy $I_v(x,\vec{o}_{Ex_v}) = i_v^*$, yielding $\Delta_v(i_v^*,o_p^*;\vec{o}_{Ex_v}) \ge 1/d > 0$.

By chordlessness, the diagonal entry of $\mathscr{D}_C$ at $(\vec{i}_C, \vec{o}_C, \vec{o}_{E_C})$ factorizes as $\prod_{v\in C}\Delta_v(i_v, o_{P_C(v)}; \vec{o}_{Ex_v})$, and every switch function $G_v^{P_C(v)}$ depends only on $\vec{o}_{Ex_v}$ (a restriction of $\vec{o}_{E_C}$). Therefore, if $A_C(I)\neq\varnothing$, picking any $\vec{o}\in A_C(I)$ and setting $o_{P_C(v)}^* := o_{P_C(v)}$ and $i_v^* := I_v(o_{P_C(v)}^*,\vec{o}_{Ex_v})$ for each $v\in C$ (which is consistent since $v\mapsto P_C(v)$ is a bijection on $C$) produces a diagonal entry of $\mathscr{D}_C$ bounded below by $d^{-|C|} > 0$, contradicting $\mathscr{D}_C = 0$. Consequently $A_C(I) = \varnothing$ (indeed, $\mathscr{D}_C = 0 \Leftrightarrow A_C(I) = \varnothing$).
\end{proof}

\begin{proof}[Proof of Corollary~\ref{cor:soc-necessity}]
Suppose $G=(V,E)$ admits a valid faithful quantum causal model $W = \prod_{v\in V}\rho_{v|\Pa(v)}$ (this includes any valid faithful deterministic classical process via the diagonal embedding in Step~5 above, which preserves faithfulness because $\mathcal{D}_{v\leftarrow u} \neq 0 \Leftrightarrow G_v^u \neq 0$). Let $C$ be any cycle in $G$.

If $C$ has a chord $v_a\to v_b$ ($v_a,v_b\in C$ with $v_b$ distinct from the immediate successor $S_C(v_a)$ of $v_a$ along $C$), then $v_a \in \Pa(S_C(v_a))\cap\Pa(v_b)$, so $S_C(v_a)$ and $v_b$ are distinct sibling vertices on $C$.

Otherwise $C$ is chordless, so Theorem~\ref{thm:cae-necessity} yields $\mathscr{D}_C = 0$. Define an undirected graph $H_C$ on vertex set $C$ with an edge $\{v_i,v_j\}\in E(H_C)$ ($v_i\neq v_j$) whenever $Ex_{v_i}\cap Ex_{v_j}\neq\varnothing$. Let $K_1,\ldots,K_m$ be the connected components of $H_C$, and set $T_\ell := \prod_{v\in K_\ell}\mathcal{D}_{v\leftarrow P_C(v)}$ for each $\ell\in\{1,\ldots,m\}$. Each $\mathcal{D}_{v\leftarrow P_C(v)}$ acts nontrivially only on $\mathcal{H}_{I_v}\otimes\mathcal{H}^*_{O_{P_C(v)}}\otimes\mathcal{H}^*_{O_{Ex_v}}$. By chordlessness, the spaces $\{\mathcal{H}_{I_v}\}_{v\in C}$ are pairwise disjoint, the spaces $\{\mathcal{H}^*_{O_{P_C(v)}}\}_{v\in C}$ are pairwise disjoint and disjoint from $\mathcal{H}^*_{O_{E_C}}$, and distinct components $K_\ell \neq K_{\ell'}$ satisfy $\bigl(\bigcup_{v\in K_\ell}Ex_v\bigr)\cap\bigl(\bigcup_{w\in K_{\ell'}}Ex_w\bigr) = \varnothing$. Thus $T_1,\ldots,T_m$ act on pairwise disjoint tensor factors, so up to canonical tensor-factor reordering,
\begin{equation*}
    \mathscr{D}_C = \bigotimes_{\ell=1}^m T_\ell.
\end{equation*}
Since $\mathscr{D}_C = 0$, there exists at least one component $\ell$ with $T_\ell = 0$. If $K_\ell = \{v\}$ were a singleton, then $\mathcal{D}_{v\leftarrow P_C(v)} = T_\ell = 0$, contradicting faithfulness of the cycle edge $P_C(v)\to v$. Hence $|K_\ell| \ge 2$, and connectivity of $K_\ell$ yields an edge $\{v_i,v_j\}\in E(H_C)$. Any vertex $p\in Ex_{v_i}\cap Ex_{v_j}$ lies outside $C$ and satisfies $p\in\Pa(v_i)\cap\Pa(v_j)$, so $v_i$ and $v_j$ are siblings on $C$. Thus $G$ is an SOC graph.
\end{proof}

\subsection{Proof of Theorem~\ref{rf:thm:dimension}}

\begin{proof}[Proof of Theorem~\ref{rf:thm:dimension}]
Because the diagonal quantum embedding preserves validity, faithfulness, and output dimensions, $d_{\mathrm{Q}}(G_B,s) \le d_{\mathrm{det}}(G_B,s)$.

\emph{Classical upper bound.}
Fix any $d \ge \max\{2,\dichi(B)\}$ and an acyclic coloring $\gamma:V(B)\to\{0,\ldots,d-1\}$, so that every color class $\gamma^{-1}(\alpha)$ induces an acyclic subgraph of $B$. Define the deterministic classical process in Eq.~\eqref{t1:eq:functions} with source output alphabet $\{0,\ldots,d-1\}$ and binary alphabets $\{0,1\}$ for $I_s$ and all nonsource inputs and outputs (taking the empty XOR to be $0$). Faithfulness to $G_B$ is immediate: $I_s=0$ has no parents; since $d\ge 2$, $I_{a_i}=\ind{O_s=\gamma(i)}O_{b_i}$ depends nontrivially on both $O_s$ (at $O_{b_i}=1$) and $O_{b_i}$ (at $O_s=\gamma(i)$); $I_{c_{ij}}=O_{a_i}$ depends faithfully on $O_{a_i}$; and $I_{b_j}=\bigoplus_{u\in\Pa(b_j)}O_u$ depends faithfully on every $u\in\Pa(b_j)$. For any local operation profile $\ell$, the source output $o_s^*:=\ell_s(0)$ is uniquely fixed; conditioned on $O_s=o_s^*$, only gates $a_i$ with $i\in\gamma^{-1}(o_s^*)$ retain active feedback edges $b_i\to a_i$. Since every cycle of $G_B$ lifts a cycle of $B$ and $B[\gamma^{-1}(o_s^*)]$ is acyclic, the residual causal structure on $V(G_B)\setminus\{s\}$ is a DAG, yielding a unique fixed point for every $\ell$. Hence $d_{\mathrm{det}}(G_B,s) \le \max\{2,\dichi(B)\}$.

\emph{Quantum lower bound.}
Let $W = \prod_{v\in V(G_B)}\rho_{v|\Pa(v)}$ be any faithful valid quantum causal model on $G_B$, with $d_s := \dim\mathcal{H}^*_{O_s}$. First, if $d_s = 1$, then $\Rop_{O_s} = \id$ and $\mathcal{D}_{a_1\leftarrow s} = (\id-\Rop_{O_s})\rho_{a_1|s,b_1} = 0$, contradicting faithfulness of $s\to a_1$; thus $d_s \ge 2$.

For each gate $i\in[n]$, $\Pa(a_i) = \{s,b_i\}$ and $\mathcal{D}_{a_i\leftarrow b_i} = (\id-\Rop_{O_{b_i}})\rho_{a_i|s,b_i}$ is a Hermitian operator on $\mathcal{H}_{I_{a_i}}\otimes\mathcal{H}^*_{O_{b_i}}\otimes\mathcal{H}^*_{O_s}$. Define the positive semidefinite operators
\begin{equation*}
    Q_i := \Tr_{I_{a_i} O_{b_i}}\!\left(\mathcal{D}_{a_i\leftarrow b_i}^2\right)
    \in \mathcal{L}\bigl(\mathcal{H}^*_{O_s}\bigr),
    \qquad i\in[n].
\end{equation*}
Faithfulness of $b_i\to a_i$ ensures $\Tr(Q_i) = \|\mathcal{D}_{a_i\leftarrow b_i}\|_2^2 > 0$, so $Q_i \neq 0$. For $i\neq j$, $[\rho_{a_i|s,b_i},\rho_{a_j|s,b_j}] = 0$ and the output spaces $O_{b_i}, O_{b_j}$ appear only in $\rho_{a_i|s,b_i}$ and $\rho_{a_j|s,b_j}$, respectively; applying $\id-\Rop_{O_{b_i}}$ and $\id-\Rop_{O_{b_j}}$ therefore preserves commutativity, yielding $[\mathcal{D}_{a_i\leftarrow b_i},\mathcal{D}_{a_j\leftarrow b_j}]=0$ and hence $[\mathcal{D}_{a_i\leftarrow b_i}^2,\mathcal{D}_{a_j\leftarrow b_j}^2]=0$. Because the private systems $X_i := I_{a_i}O_{b_i}$ and $X_j := I_{a_j}O_{b_j}$ are disjoint and disjoint from $O_s$,
\begin{align*}
    Q_i Q_j
    &= \Tr_{X_i X_j}\!\left(\mathcal{D}_{a_i\leftarrow b_i}^2 \mathcal{D}_{a_j\leftarrow b_j}^2\right)\\
    &= \Tr_{X_i X_j}\!\left(\mathcal{D}_{a_j\leftarrow b_j}^2 \mathcal{D}_{a_i\leftarrow b_i}^2\right)
     = Q_j Q_i.
\end{align*}
Thus $\{Q_i\}_{i=1}^n$ are pairwise commuting nonzero positive semidefinite operators, so their support projectors $P_i := \supp(Q_i)$ on $\mathcal{H}^*_{O_s}$ are nonzero and commute pairwise.

Now let $C = (i_1\to i_2\to\cdots\to i_k\to i_1)$ ($k\ge 2$) be any cycle in $B$, and consider its lifted cycle in $G_B$,
\begin{equation*}
    \tilde{C} = (b_{i_1}\to a_{i_1}\to c_{i_1 i_2}\to b_{i_2}\to\cdots\to c_{i_k i_1}\to b_{i_1}).
\end{equation*}
To verify that $\tilde{C}$ is chordless in $G_B$, inspect Eq.~\eqref{rf:eq:scaffold}: $s\notin\tilde{C}$; each $b_i$ has unique child $a_i$; each $c_{i_r i_{r+1}}$ has unique child $b_{i_{r+1}}$; and because $C$ is simple, the only relay in $\tilde{C}$ with first index $i_r$ is $c_{i_r i_{r+1}}$, so the only edge from $a_{i_r}$ into $\tilde{C}$ is the cycle edge $a_{i_r}\to c_{i_r i_{r+1}}$. Hence $\tilde{C}$ is chordless.

Applying Theorem~\ref{thm:cae-necessity} gives $\mathscr{D}_{\tilde{C}} = 0$. Since all factors of $\mathscr{D}_{\tilde{C}}$ are Hermitian and commute pairwise, squaring yields
\begin{equation*}
    0 = \mathscr{D}_{\tilde{C}}^2
      = \left(\prod_{i\in C}\mathcal{D}_{a_i\leftarrow b_i}^2\right)
        \left(\prod_{(i\to j)\in C}\mathcal{D}_{c_{ij}\leftarrow a_i}^2\,\mathcal{D}_{b_j\leftarrow c_{ij}}^2\right).
\end{equation*}
Here each $\mathcal{D}_{a_i\leftarrow b_i}^2$ acts on $I_{a_i} O_{b_i} O_s$, each $\mathcal{D}_{c_{ij}\leftarrow a_i}^2$ acts on $I_{c_{ij}} O_{a_i}$, and each $\mathcal{D}_{b_j\leftarrow c_{ij}}^2$ acts on $I_{b_j} O_{\Pa(b_j)}$, where $\Pa(b_j)\subseteq\{c_{rj}:r\neq j\}$. Because $C$ is simple, all sources $i$ and all targets $j$ of edges $(i\to j)\in C$ are distinct, so the nonsource Hilbert spaces $\{I_{a_i}O_{b_i}\}_{i\in C}$, $\{I_{c_{ij}}O_{a_i}\}_{(i\to j)\in C}$, and $\{I_{b_j}O_{\Pa(b_j)}\}_{(i\to j)\in C}$ are mutually disjoint and disjoint from $O_s$. The trace of $0 = \mathscr{D}_{\tilde{C}}^2$ over all of these nonsource spaces therefore factorizes as
\begin{equation*}
    0 = \left(\prod_{i\in C} Q_i\right)
        \prod_{(i\to j)\in C}
        \|\mathcal{D}_{c_{ij}\leftarrow a_i}\|_2^2\,
        \|\mathcal{D}_{b_j\leftarrow c_{ij}}\|_2^2.
\end{equation*}
By faithfulness of $a_i\to c_{ij}$ and $c_{ij}\to b_j$, every norm factor is strictly positive, so $\prod_{i\in C} Q_i = 0$. Because $\{Q_i\}_{i\in C}$ commute pairwise and are positive semidefinite, in any common orthonormal eigenbasis $\{|e_r\rangle\}_{r=1}^{d_s}$ of $\mathcal{H}^*_{O_s}$ we have $\langle e_r|P_i|e_r\rangle = \ind{\langle e_r|Q_i|e_r\rangle > 0}$, whence
\begin{equation}\label{app:eq:prod-Pi-zero}
    \prod_{i\in C} P_i = 0.
\end{equation}

Finally, fix a simultaneous orthonormal eigenbasis $\{|e_r\rangle\}_{r=1}^{d_s}$ of $\{P_i\}_{i=1}^n$. Since each $P_i \neq 0$, for every $i\in V(B)$ we may select an index $\gamma(i)\in\{1,\ldots,d_s\}$ such that $P_i|e_{\gamma(i)}\rangle = |e_{\gamma(i)}\rangle$. If a color class $\gamma^{-1}(r)$ contained a cycle $C$ of $B$, then $\bigl(\prod_{i\in C} P_i\bigr)|e_r\rangle = |e_r\rangle \neq 0$, contradicting Eq.~\eqref{app:eq:prod-Pi-zero}. Thus $\gamma$ is an acyclic coloring of $B$ with at most $d_s$ colors, giving $d_s \ge \dichi(B)$. Combining with $d_s \ge 2$ yields $d_{\mathrm{Q}}(G_B,s) \ge \max\{2,\dichi(B)\}$, completing the proof.
\end{proof}

\subsection{Proof of Theorem~\ref{thm:classical-rigidity}}

\begin{proof}[Proof of Theorem~\ref{thm:classical-rigidity}]
Let $W$ be a faithful valid quantum causal model on $G_B$ with $d_s := \dim\mathcal{H}^*_{O_s} = \dichi(B) \ge 2$, and retain the notation $X_i := I_{a_i}O_{b_i}$, $Q_i$, and $P_i$ from the proof of Theorem~\ref{rf:thm:dimension}.

For each gate $i\in[n]$, let $\mathcal{A}_i \subseteq \mathcal{L}(\mathcal{H}^*_{O_s})$ be the unital $*$-subalgebra generated by all slice operators $\Tr_{X_i}\bigl[(M\otimes I_{O_s})\rho_{a_i|s,b_i}\bigr]$ for $M\in\mathcal{L}(\mathcal{H}_{X_i})$. For any $i\neq j$, $M_i\in\mathcal{L}(\mathcal{H}_{X_i})$, and $M_j\in\mathcal{L}(\mathcal{H}_{X_j})$, because $[\rho_{a_i|s,b_i},\rho_{a_j|s,b_j}] = 0$ and the private spaces $X_i$ and $X_j$ are disjoint,
\begin{align*}
    &\Tr_{X_i}\!\bigl[(M_i\otimes I_{O_s})\rho_{a_i|s,b_i}\bigr]\,
     \Tr_{X_j}\!\bigl[(M_j\otimes I_{O_s})\rho_{a_j|s,b_j}\bigr]\\
    &\quad= \Tr_{X_i X_j}\!\bigl[(M_i\otimes M_j\otimes I_{O_s})\rho_{a_i|s,b_i}\rho_{a_j|s,b_j}\bigr]\\
    &\quad= \Tr_{X_i X_j}\!\bigl[(M_i\otimes M_j\otimes I_{O_s})\rho_{a_j|s,b_j}\rho_{a_i|s,b_i}\bigr]\\
    &\quad= \Tr_{X_j}\!\bigl[(M_j\otimes I_{O_s})\rho_{a_j|s,b_j}\bigr]\,
     \Tr_{X_i}\!\bigl[(M_i\otimes I_{O_s})\rho_{a_i|s,b_i}\bigr].
\end{align*}
Thus $\mathcal{A}_1,\ldots,\mathcal{A}_n$ are pairwise commuting finite-dimensional unital $C^*$-subalgebras of $\mathcal{L}(\mathcal{H}^*_{O_s})$.

By the quantum common-cause decomposition~\cite{allenQuantumCommonCauses2017,barrettQuantumCausalModels2020} (the Wedderburn--Artin decomposition of the generated $C^*$-algebra $\mathcal{A} := C^*(\mathcal{A}_1,\ldots,\mathcal{A}_n)$, on each minimal central sector of which the restrictions of $\mathcal{A}_1,\ldots,\mathcal{A}_n$ are commuting finite-dimensional factors generating the full matrix algebra on that sector), $\mathcal{H}^*_{O_s}$ splits into $z\ge 1$ orthogonal central sectors
\begin{equation*}
    \mathcal{H}^*_{O_s} \cong \bigoplus_{\alpha=1}^z \mathcal{H}_\alpha,
    \qquad
    \mathcal{H}_\alpha \cong \left(\bigotimes_{i=1}^n \mathcal{H}_\alpha^{(i)}\right) \otimes \mathcal{H}_\alpha^{\mathrm{mult}},
\end{equation*}
with $\dim\mathcal{H}_\alpha \ge 1$ for every $\alpha\in\{1,\ldots,z\}$, such that every operator $A\in\mathcal{A}_i$ decomposes (up to canonical factor ordering within each sector) as
\begin{equation*}
    A = \bigoplus_{\alpha=1}^z
        \biggl(A_\alpha^{(i)}\otimes\bigotimes_{j\neq i} I_{\mathcal{H}_\alpha^{(j)}}\otimes I_{\mathcal{H}_\alpha^{\mathrm{mult}}}\biggr).
\end{equation*}

By definition of $\mathcal{A}_i$, expanding $\rho_{a_i|s,b_i}$ in an operator basis of $\mathcal{L}(\mathcal{H}_{X_i})$ shows that $\rho_{a_i|s,b_i}\in\mathcal{L}(\mathcal{H}_{X_i})\otimes\mathcal{A}_i$. Since $\id-\Rop_{O_{b_i}}$ acts only on $\mathcal{L}(\mathcal{H}_{X_i})$, we also have $\mathcal{D}_{a_i\leftarrow b_i}\in\mathcal{L}(\mathcal{H}_{X_i})\otimes\mathcal{A}_i$, whence $\mathcal{D}_{a_i\leftarrow b_i}^2\in\mathcal{L}(\mathcal{H}_{X_i})\otimes\mathcal{A}_i$ and $Q_i = \Tr_{X_i}(\mathcal{D}_{a_i\leftarrow b_i}^2) \in \mathcal{A}_i$. Because $\mathcal{A}_i$ is a finite-dimensional unital $C^*$-algebra, the spectral support projector $P_i = \supp(Q_i)$ is a polynomial in $Q_i$ and therefore also belongs to $\mathcal{A}_i$. Accordingly, $P_i$ respects the central-sector decomposition, acting as an orthogonal projector $P_{i,\alpha}\in\mathcal{L}(\mathcal{H}_\alpha^{(i)})$ on sector $\alpha$ and trivially on all other tensor factors and on $\mathcal{H}_\alpha^{\mathrm{mult}}$.

For each sector $\alpha\in\{1,\ldots,z\}$, define the active gate set $U_\alpha := \{i\in V(B) : P_{i,\alpha} \neq 0\}$. If $U_\alpha$ contained a cycle $C$ of $B$, then restricting $\prod_{i\in C} P_i$ to $\mathcal{H}_\alpha$ would yield
\begin{align*}
    \left.\left(\prod_{i\in C} P_i\right)\right|_{\mathcal{H}_\alpha}
    &= \left(\bigotimes_{i\in C} P_{i,\alpha}\right)
      \otimes \left(\bigotimes_{j\notin C} I_{\mathcal{H}_\alpha^{(j)}}\right)
      \otimes I_{\mathcal{H}_\alpha^{\mathrm{mult}}}\\
    &\neq 0,
\end{align*}
because every factor is a nonzero operator on a nonzero Hilbert space, contradicting Eq.~\eqref{app:eq:prod-Pi-zero}. Hence every $U_\alpha$ induces an acyclic subgraph of $B$. Since faithfulness guarantees $P_i\neq 0$, every $i\in V(B)$ belongs to at least one $U_\alpha$; choosing one such sector index $\alpha(i)$ for each $i$ yields an acyclic coloring of $B$ with at most $z$ colors, forcing $z \ge \dichi(B)$.

Counting dimensions across the orthogonal sum $\mathcal{H}^*_{O_s} \cong \bigoplus_{\alpha=1}^z \mathcal{H}_\alpha$ therefore gives
\begin{equation*}
    d_s = \sum_{\alpha=1}^z \dim\mathcal{H}_\alpha \ge z \ge \dichi(B).
\end{equation*}
At saturation ($d_s = \dichi(B)$), equality holds throughout: $z = d_s$ and $\dim\mathcal{H}_\alpha = 1$ for every $\alpha\in\{1,\ldots,d_s\}$ (collapsing every $\mathcal{H}_\alpha^{(i)}$ and $\mathcal{H}_\alpha^{\mathrm{mult}}$ to one dimension). Picking a unit vector $|\alpha\rangle\in\mathcal{H}_\alpha$ for each $\alpha$ produces an orthonormal basis $\{|\alpha\rangle\}_{\alpha=1}^{d_s}$ of $\mathcal{H}^*_{O_s}$ in which every $\mathcal{A}_i$ is diagonal. Since $\rho_{a_i|s,b_i}\in\mathcal{L}(\mathcal{H}_{X_i})\otimes\mathcal{A}_i$, every gate operator takes the form of Eq.~\eqref{rf:eq:classical-source-response}, with $\rho_{a_i|b_i}^{(\alpha)} = \langle\alpha|\rho_{a_i|s,b_i}|\alpha\rangle_{O_s}$ positive semidefinite and satisfying $\Tr_{I_{a_i}}\rho_{a_i|b_i}^{(\alpha)} = I_{O_{b_i}}$.
\end{proof}

\subsection{Proof of Theorem~\ref{thm:k3-qcae}}

\begin{proof}[Proof of Theorem~\ref{thm:k3-qcae}]
Let $W = \rho_{v_1|v_2v_3}\rho_{v_2|v_1v_3}\rho_{v_3|v_1v_2}$ be a faithful quantum causal model on $\overleftrightarrow{K_3}$ in arbitrary finite dimensions, and write $I_i \equiv I_{v_i}$ and $O_i \equiv O_{v_i}$ as in Sec.~\ref{sec:qcae-tripartite}.

\emph{Necessity.}
Every unordered pair $\{v_i,v_j\}\subset\{v_1,v_2,v_3\}$ forms a chordless $2$-cycle $C_{ij}=(v_i\to v_j\to v_i)$ in $\overleftrightarrow{K_3}$. If $W$ is valid, Theorem~\ref{thm:cae-necessity} immediately gives $\mathscr{D}_{C_{ij}} = \mathcal{D}_{v_i\leftarrow v_j}\mathcal{D}_{v_j\leftarrow v_i} = 0$, proving Eq.~\eqref{eq:qcae-three-pairs}.

\emph{Sufficiency and normal form.}
Assume conversely that Eq.~\eqref{eq:qcae-three-pairs} holds for every pair $\{i,j\}$. Fix any permutation $(i,j,k)$ of $(1,2,3)$. Because $[\rho_{v_i|v_jv_k},\rho_{v_j|v_iv_k}] = 0$ and $O_j$ (respectively, $O_i$) appears only in $\rho_{v_i|v_jv_k}$ (respectively, $\rho_{v_j|v_iv_k}$), applying $\id-\Rop_{O_j}$ and $\id-\Rop_{O_i}$ preserves commutativity, giving $[\mathcal{D}_{v_i\leftarrow v_j},\mathcal{D}_{v_j\leftarrow v_i}] = 0$. Combined with Eq.~\eqref{eq:qcae-three-pairs}, this yields
\begin{equation*}
    \mathcal{D}_{v_i\leftarrow v_j}^2 \mathcal{D}_{v_j\leftarrow v_i}^2 = 0.
\end{equation*}
Define on the third party's output space $\mathcal{H}^*_{O_k}$ the positive semidefinite operators
\begin{equation*}
    Q_k^i := \Tr_{I_i O_j}\!\left(\mathcal{D}_{v_i\leftarrow v_j}^2\right),
    \qquad
    Q_k^j := \Tr_{I_j O_i}\!\left(\mathcal{D}_{v_j\leftarrow v_i}^2\right).
\end{equation*}
By faithfulness, $\Tr(Q_k^i) = \|\mathcal{D}_{v_i\leftarrow v_j}\|_2^2 > 0$ and $\Tr(Q_k^j) = \|\mathcal{D}_{v_j\leftarrow v_i}\|_2^2 > 0$, so both operators are nonzero. Because the private systems $I_i O_j$ and $I_j O_i$ are disjoint and disjoint from $O_k$, tracing $\mathcal{D}_{v_i\leftarrow v_j}^2\mathcal{D}_{v_j\leftarrow v_i}^2 = 0$ over $I_i O_j I_j O_i$ gives
\begin{equation*}
    Q_k^i Q_k^j = 0.
\end{equation*}
Consequently, their support projectors $P_k^i := \supp(Q_k^i)$ and $P_k^j := \supp(Q_k^j)$ on $\mathcal{H}^*_{O_k}$ are nonzero and mutually orthogonal: $P_k^i P_k^j = 0$.

Next, for any vector $|x\rangle\in\mathcal{H}^*_{O_k}$ satisfying $P_k^i|x\rangle = 0$, we have
\begin{equation*}
    0 = \langle x|Q_k^i|x\rangle
      = \left\|\mathcal{D}_{v_i\leftarrow v_j}(I_{I_i O_j}\otimes|x\rangle)\right\|_2^2,
\end{equation*}
forcing $\mathcal{D}_{v_i\leftarrow v_j}(I_{I_i O_j}\otimes|x\rangle) = 0$. Thus $\mathcal{D}_{v_i\leftarrow v_j}(I_{I_i O_j}\otimes P_k^i) = \mathcal{D}_{v_i\leftarrow v_j}$; by Hermiticity of $\mathcal{D}_{v_i\leftarrow v_j}$ and $P_k^i$, $\mathcal{D}_{v_i\leftarrow v_j}$ is supported entirely on $P_k^i$:
\begin{equation*}
    \mathcal{D}_{v_i\leftarrow v_j}
    = (I_{I_i O_j}\otimes P_k^i)\,\mathcal{D}_{v_i\leftarrow v_j}\,(I_{I_i O_j}\otimes P_k^i).
\end{equation*}
By symmetry across permutations, $\mathcal{D}_{v_i\leftarrow v_k}$ is likewise supported entirely on $P_j^i$ in $\mathcal{H}^*_{O_j}$.

Because $P_j^k \neq 0$ and $P_j^i P_j^k = 0$ (and similarly $P_k^j \neq 0$ with $P_k^i P_k^j = 0$), there exist unit vectors $|u_j\rangle\in\mathcal{H}^*_{O_j}$ and $|u_k\rangle\in\mathcal{H}^*_{O_k}$ satisfying $P_j^i|u_j\rangle = 0$ and $P_k^i|u_k\rangle = 0$. Define the density operator $\tau_i := \langle u_j u_k|\rho_{v_i|v_jv_k}|u_j u_k\rangle \in \mathcal{L}(\mathcal{H}_{I_i})$ ($\tau_i\succeq 0$, $\Tr_{I_i}\tau_i = 1$). Since $\mathcal{D}_{v_i\leftarrow v_k}$ is supported on $P_j^i$, we have
\begin{align*}
    0 &= \langle u_j|\mathcal{D}_{v_i\leftarrow v_k}|u_j\rangle\\
      &= \langle u_j|\rho_{v_i|v_jv_k}|u_j\rangle
        - \frac{1}{d_{O_k}}\bigl(\Tr_{O_k}\langle u_j|\rho_{v_i|v_jv_k}|u_j\rangle\bigr)\otimes I_{O_k},
\end{align*}
which forces $\langle u_j|\rho_{v_i|v_jv_k}|u_j\rangle$ to be proportional to $I_{O_k}$; contracting with $|u_k\rangle$ identifies the coefficient as $\tau_i$, giving $\langle u_j|\rho_{v_i|v_jv_k}|u_j\rangle = \tau_i\otimes I_{O_k}$.

Set $\Delta_i := \rho_{v_i|v_jv_k} - \tau_i\otimes I_{O_j O_k}$ and $B := d_{O_j}^{-1}\Tr_{O_j}\rho_{v_i|v_jv_k}$, so that $\rho_{v_i|v_jv_k} = \mathcal{D}_{v_i\leftarrow v_j} + I_{O_j}\otimes B$. Taking $\langle u_j|\cdot|u_j\rangle$ gives $\tau_i\otimes I_{O_k} = \langle u_j|\mathcal{D}_{v_i\leftarrow v_j}|u_j\rangle + B$, and substituting $B$ back yields
\begin{equation*}
    \Delta_i = \mathcal{D}_{v_i\leftarrow v_j} - I_{O_j}\otimes\langle u_j|\mathcal{D}_{v_i\leftarrow v_j}|u_j\rangle.
\end{equation*}
Because $\mathcal{D}_{v_i\leftarrow v_j}$ is supported on $P_k^i$, both terms on the right-hand side, and hence $\Delta_i$, are supported on $P_k^i$. By symmetry (swapping $j$ and $k$), $\Delta_i$ is also supported on $P_j^i$, and therefore on the joint sector $E_i := P_j^i\otimes P_k^i$:
\begin{equation*}
    \Delta_i = (I_{I_i}\otimes E_i)\,\Delta_i\,(I_{I_i}\otimes E_i).
\end{equation*}
Setting $K_i := (I_{I_i}\otimes E_i)\rho_{v_i|v_jv_k}(I_{I_i}\otimes E_i) = \tau_i\otimes E_i + \Delta_i$ yields Eq.~\eqref{eq:qcae-three-form},
\begin{equation*}
    \rho_{v_i|v_jv_k} = \tau_i\otimes(I - E_i) + K_i,
\end{equation*}
where $\Tr_{I_i}\Delta_i = \Tr_{I_i}\rho_{v_i|v_jv_k} - (\Tr_{I_i}\tau_i)I = 0$ gives $\Tr_{I_i} K_i = E_i$.

Finally, to prove validity, embed each $E_i$ into the full tripartite output space $\mathcal{H}^*_{O_1}\otimes\mathcal{H}^*_{O_2}\otimes\mathcal{H}^*_{O_3}$ as $E_i^{(O)} := I_{O_i}\otimes P_j^i\otimes P_k^i$. For any distinct $i,j$ with third index $k$, up to canonical factor ordering,
\begin{equation*}
    E_i^{(O)} E_j^{(O)} = P_i^j \otimes P_j^i \otimes (P_k^i P_k^j) = 0,
\end{equation*}
which immediately implies $\Delta_i\Delta_j = 0$ for all $i\neq j$. Writing $\rho_{v_i|v_jv_k} = R_i + \Delta_i$ with $R_i := \tau_i\otimes I$ (acting nontrivially only on $I_i$), each $R_i$ commutes with all factors carrying indices $j\neq i$, and all quadratic and cubic $\Delta$-products vanish. Because $W$ is a product of three commuting positive semidefinite operators, we have $W\succeq 0$ and
\begin{equation*}
    W = \prod_{i=1}^3 R_i + \sum_{i=1}^3 \Delta_i \prod_{j\neq i} R_j.
\end{equation*}
Contracting $W$ with arbitrary local CPTP Choi operators $\{M_1,M_2,M_3\}$ satisfying $\Tr_{O_i} M_i = I_{I_i}$, the first term evaluates to
\begin{align*}
    \Tr\!\left[\left(\prod_{i=1}^3 R_i\right)(M_1\otimes M_2\otimes M_3)\right]
    &= \prod_{i=1}^3 \Tr_{I_i}\!\bigl[\tau_i (\Tr_{O_i} M_i)\bigr]\\
    &= \prod_{i=1}^3 \Tr_{I_i}\tau_i = 1.
\end{align*}
In each remaining term $\Delta_i \prod_{j\neq i} R_j$, neither $\Delta_i$ nor $\prod_{j\neq i} R_j$ acts on $O_i$, and $\prod_{j\neq i} R_j$ acts trivially on $I_i$; tracing out $O_i$ first replaces $M_i$ with $\Tr_{O_i} M_i = I_{I_i}$, and tracing out $I_i$ next annihilates the term via $\Tr_{I_i}\Delta_i = 0$. Therefore $\Tr[W(M_1\otimes M_2\otimes M_3)] = 1$ for all local CPTP operations, proving that $W$ is valid.
\end{proof}

\section{Sufficiency of the CRC}\label{proof: sufficiency of CRC}

We prove Theorem~\ref{thm:ducc-sufficiency} in two stages:
\begin{enumerate}
    \item \textbf{Binary alphabets ($d=2$):} We show that applying unary Boolean local operations, as well as passing to subnetworks, reduces to fixing the outputs of selected parties and conditionally negating the remaining components, a construction that preserves both self-independence and the CRC (Lemma~\ref{lem:ucc-restriction-complement}). Using Richard's forbidden-subnetwork theorem (Theorem~\ref{thm:richard-forbidden-subnetwork}), we then show that the CRC excludes all nonempty even or odd self-dual subnetworks (Lemmas~\ref{lem:activated-local-cycle} and~\ref{lem:selfdual-violates-ucc}), yielding binary sufficiency (Theorem~\ref{thm:ducc-binary}).
    \item \textbf{Arbitrary finite alphabets ($d\geq 3$):} Using Baumeler and Wolf's verification theorem~\cite{baumelerSpaceLogicallyConsistent2016}, we reduce validity to a complete family of two-valued local tests, encode each nontrivial test profile into a binary network on the active parties that inherits the CRC (Proposition~\ref{prop:iv-finite-to-binary}), and conclude by invoking Theorem~\ref{thm:ducc-binary}.
\end{enumerate}

\subsection{Proof for binary alphabets}

For binary variables ($\mathbb{B}:=\{0,1\}$), each party's unary local operation belongs to $\{\operatorname{const}_0,\operatorname{const}_1,\operatorname{id},\neg\}$, so a local-operation profile across $V$ is a tuple
\[
 \ell=(\ell_i)_{i\in V}
 \in\{\operatorname{const}_0,\operatorname{const}_1,
       \operatorname{id},\neg\}^{V}.
\]
Given $\ell$, let $S:=\{i\in V:\ell_i\in\{\operatorname{id},\neg\}\}$ be the subset of parties with nonconstant local operations. For parties outside $S$, the constant operations fix their outputs to $\alpha\in\mathbb{B}^{V\setminus S}$, restricting cycle activation to a face of the output space $\mathbb{B}^V$. For the retained parties in $S$, the operations apply partywise conditional negation specified by $\varepsilon\in\mathbb{B}^S$ (with $\varepsilon_i=1$ if and only if $\ell_i=\neg$). Passing to a Boolean subnetwork (defined by fixing the outputs of an additional subset of parties to constants and restricting the process to the remaining parties) produces a map of the same derived form. The following lemma shows that this construction preserves both self-independence and the CRC.

\begin{lemma}[Preservation under Boolean local operations and restrictions]
\label{lem:ucc-restriction-complement}
Let $I=(I_i)_{i\in V}$ be a self-independent binary deterministic classical process satisfying the CRC. For any nonempty subset of parties $S\subseteq V$, fixed outputs $\alpha\in\mathbb{B}^{V\setminus S}$, and $\varepsilon\in\mathbb{B}^S$, define $I':\mathbb{B}^S\to\mathbb{B}^S$ by
\[
 I'_i(\vec{o}_S):=I_i(\iota_\alpha(\vec{o}_S))\oplus\varepsilon_i,
 \qquad i\in S,
\]
where $\iota_\alpha:\mathbb{B}^S\to\mathbb{B}^V$ extends $\vec{o}_S$ by assigning the outputs $\alpha$ to parties in $V\setminus S$. Then $I'$ is also self-independent and satisfies the CRC.
\end{lemma}

\begin{proof}
Since $I_i$ does not depend on party $i$'s own output $o_i$, the component $I'_i$ does not depend on $o_i$ either, so $I'$ is self-independent.

For distinct parties $m,i\in S$, the switch function $G_i^{\prime m}$ of $I'$ is the restriction of the switch function $G_i^m$ of $I$ to the face of $\mathbb{B}^V$ specified by $\alpha$, because the term $\varepsilon_i$ cancels in the Boolean difference between $o_m=0$ and $o_m=1$:
\[
 G_i^{\prime m}(\vec{o}_{S\setminus\{m\}})
 = G_i^m\bigl(\iota_\alpha(\vec{o}_S)_{-m}\bigr).
\]
Hence every directed edge of the causal structure of $I'$ is also a directed edge of the causal structure of $I$. Consequently, every cycle $C$ of $I'$ is a cycle of $I$, and its activation set satisfies
\[
 A_C(I')=\iota_\alpha^{-1}(A_C(I)).
\]
If $A_C(I')=\varnothing$, then $C$ satisfies the first alternative of the CRC (cycle breaking). Otherwise, $A_C(I')\neq\varnothing$ implies $A_C(I)\neq\varnothing$, so the second alternative of the CRC (input freezing) for $I$ gives a party $i\in C$ and $c\in\mathbb{B}$ such that $I_i(\vec{o})=c$ for all $\vec{o}\in A_C(I)$. Therefore,
\[
 I'_i(\vec{o}_S)=c\oplus\varepsilon_i
 \qquad\text{for all }\vec{o}_S\in A_C(I'),
\]
so $C$ satisfies input freezing in $I'$ (in particular, $C$ cannot be chordless in $I'$, since no chordless cycle can satisfy input freezing). Since $C$ was arbitrary, $I'$ satisfies the CRC.
\end{proof}

We next recall Richard's forbidden-subnetwork theorem, which we use to show that every derived network $I'$ has a unique fixed point.

For a Boolean network $I:\mathbb{B}^J\to\mathbb{B}^J$ on a party set $J$, write $\widetilde I(\vec{o}):=I(\vec{o})\oplus \vec{o}$, and define its local interaction graph $G_I(\vec{o})$ at configuration $\vec{o}\in\mathbb{B}^J$ to be the directed graph on $J$ containing the edge $m\to i$ if and only if $G_i^m(\vec{o})=1$. Recall that $I$ is \emph{self-dual} if $I(\vec{o}\oplus\vec{1})=I(\vec{o})\oplus\vec{1}$ for all $\vec{o}\in\mathbb{B}^J$, and \emph{even} (respectively, \emph{odd}) if the image of $\widetilde I$ is the set of all vectors in $\mathbb{B}^J$ of even (respectively, odd) Hamming weight.

\begin{theorem}[Richard's forbidden-subnetwork theorem~\cite{richardFixedPointTheorems2013}]
\label{thm:richard-forbidden-subnetwork}
Every subnetwork of a Boolean network $I$ has a unique fixed point if and only if $I$ has no nonempty even or odd self-dual subnetwork.
\end{theorem}

The next two lemmas separate the roles of constant parity and self-duality: even or odd parity forces an active cycle at every output vector, while self-duality prevents any such cycle from satisfying the CRC.

\begin{lemma}[Active cycles in even or odd networks]
\label{lem:activated-local-cycle}
Let $I:\mathbb{B}^V\to\mathbb{B}^V$ be a nonempty self-independent even or odd Boolean network. Then $G_I(\vec{o})$ contains a directed cycle of length at least two for every $\vec{o}\in\mathbb{B}^V$.
\end{lemma}

\begin{proof}
Let $\pi(x)\in\mathbb{B}$ denote the parity of $x$. Because $I$ is even or odd, $\pi(\widetilde I(\vec{o}))$ is constant over $\vec{o}\in\mathbb{B}^V$. Hence, for every $\vec{o}\in\mathbb{B}^V$ and each party $m\in V$,
\[
 0=\pi\bigl(\widetilde I(\vec{o}\oplus e_m)\bigr)\oplus\pi\bigl(\widetilde I(\vec{o})\bigr)
  =1\oplus\pi\bigl(I(\vec{o}\oplus e_m)\oplus I(\vec{o})\bigr).
\]
Flipping party $m$'s output $o_m$ therefore changes an odd (and hence nonzero) number of components of $I$, which means every vertex of $G_I(\vec{o})$ has positive out-degree. Since $I$ is self-independent, $G_I(\vec{o})$ has no self-loops; because $V$ is finite and nonempty, $G_I(\vec{o})$ contains a cycle of length at least two.
\end{proof}

\begin{lemma}[Incompatibility of self-duality and the CRC]
\label{lem:selfdual-violates-ucc}
No nonempty self-independent even or odd self-dual Boolean network satisfies the CRC.
\end{lemma}

\begin{proof}
Suppose $I:\mathbb{B}^V\to\mathbb{B}^V$ is nonempty, self-independent, and even or odd self-dual, and fix any $\vec{o}\in\mathbb{B}^V$. By Lemma~\ref{lem:activated-local-cycle}, some cycle $C$ is active at $\vec{o}$, so $\vec{o}\in A_C(I)$. Since self-duality preserves every switch function under global complementation $\vec{x}\mapsto\vec{x}\oplus\vec{1}$, the cycle $C$ is also active at $\vec{o}\oplus\vec{1}$. Thus
\[
 \vec{o},\,\vec{o}\oplus\vec{1}\in A_C(I),
\]
ruling out cycle breaking. Moreover, self-duality gives
\[
 I_i(\vec{o}\oplus\vec{1})=I_i(\vec{o})\oplus 1
 \qquad\text{for all }i\in C,
\]
so no component $I_i$ along $C$ is constant throughout $A_C(I)$, ruling out input freezing. Hence $I$ violates the CRC.
\end{proof}

Lemmas~\ref{lem:ucc-restriction-complement} and~\ref{lem:selfdual-violates-ucc} now yield binary sufficiency.

\begin{theorem}[Binary sufficiency of the CRC]
\label{thm:ducc-binary}
Let $I:\mathbb{B}^V\to\mathbb{B}^V$ be a self-independent Boolean deterministic classical process satisfying the CRC. Then, for every profile of unary Boolean local operations
\[
 \ell=(\ell_i)_{i\in V}
 \in\{\operatorname{const}_0,\operatorname{const}_1,
       \operatorname{id},\neg\}^{V},
\]
the map $\ell\circ I$ has a unique fixed point. Hence $I$ is valid.
\end{theorem}

\begin{proof}
Fix $\ell$, and let $S:=\{i\in V:\ell_i\in\{\operatorname{id},\neg\}\}$. If $S=\varnothing$, then $\ell\circ I$ is a constant map and trivially has a unique fixed point.

Suppose $S\neq\varnothing$. Take the derived network $I':\mathbb{B}^S\to\mathbb{B}^S$ of Lemma~\ref{lem:ucc-restriction-complement}, setting $\alpha_i$ to the constant output of $\ell_i$ for each party $i\notin S$, and setting $\varepsilon_i=1$ precisely when $\ell_i=\neg$ for $i\in S$. An output vector $\vec{o}\in\mathbb{B}^V$ is a fixed point of $\ell\circ I$ if and only if $\vec{o}=\iota_\alpha(\vec{o}_S)$ with $\vec{o}_S$ a fixed point of $I'$, so the fixed points of $\ell\circ I$ correspond bijectively to those of $I'$.

Every nonempty subnetwork of $I'$ is obtained by fixing the outputs of additional parties in $S$ to constants, so it again has the derived form of Lemma~\ref{lem:ucc-restriction-complement}. Consequently, every nonempty subnetwork of $I'$ remains self-independent and satisfies the CRC. Lemma~\ref{lem:selfdual-violates-ucc} then excludes nonempty even or odd self-dual subnetworks of $I'$, and Theorem~\ref{thm:richard-forbidden-subnetwork} implies that $I'$, and hence $\ell\circ I$, has a unique fixed point. Since $\ell$ was arbitrary, $I$ is valid.
\end{proof}

\subsection{Extension to arbitrary finite alphabets}
\label{subsec:iv-c}

For $d\geq 3$, unary local operations on $D:=\{0,\ldots,d-1\}$ are not limited to constants, identity, and negation, so the binary decomposition does not apply directly. Instead, Baumeler and Wolf's verification theorem~\cite{baumelerSpaceLogicallyConsistent2016} reduces the validity check to a complete family of two-valued local test operations. Specifically, for $a\in D$ and $b\in D\setminus\{0\}$, define
\begin{equation}
\begin{gathered}
\ell_{a,b}(x):=
\begin{cases}
 b,&x=a,\\
 0,&x\ne a,
\end{cases}\\
L_d^{\mathrm{suff}}
:=\{\ell_{a,b}:a\in D,\ b\in D\setminus\{0\}\}
  \cup\{\operatorname{const}_0\}.
\end{gathered}
\label{eq:sufficient-operator-family}
\end{equation}
Each operation $\ell_{a,b}$ maps input $a$ to a nonzero output $b$ and all other inputs to $0$. Because every operation in $L_d^{\mathrm{suff}}$ takes at most two output values, each nontrivial profile in $(L_d^{\mathrm{suff}})^V$ can be encoded as a binary network that inherits the CRC.

\begin{proposition}[Finite-to-binary reduction]
\label{prop:iv-finite-to-binary}
Let $d\geq 3$, and let $I:D^V\to D^V$ be a self-independent deterministic classical process, where $D=\{0,\ldots,d-1\}$. Consider the verification family $L_d^{\mathrm{suff}}$ in Eq.~\eqref{eq:sufficient-operator-family}.
\begin{enumerate}
    \item The profile consisting entirely of $\operatorname{const}_0$ yields the unique fixed point $0^V$, while every other profile $\ell\in(L_d^{\mathrm{suff}})^V$ has an associated nonempty self-independent Boolean network $\Phi_\ell$ whose fixed points correspond bijectively to those of $\ell\circ I$.
    \item Consequently, $I$ is valid if and only if every such $\Phi_\ell$ has a unique fixed point.
    \item If $I$ satisfies the $d$-ary CRC, then every such $\Phi_\ell$ satisfies the binary CRC.
\end{enumerate}
\end{proposition}

The full proof of Proposition~\ref{prop:iv-finite-to-binary} is given in Appendix~\ref{app:iv-finite-reduction}. Briefly, for any nontrivial $\ell\in(L_d^{\mathrm{suff}})^V$, each party $i$ with $\ell_i\ne\operatorname{const}_0$ applies a test $\ell_i=\ell_{a_i,b_i}$ whose output lies in $\{0,b_i\}$, while all other parties output $0$. Identifying $\{0,b_i\}$ with $\mathbb{B}$ defines a self-independent Boolean network $\Phi_\ell$ indicating whether each component $I_i$ equals $a_i$, with fixed points in bijection with those of $\ell\circ I$. If switching party $u$'s output between $0$ and $b_u$ changes whether $I_v$ equals $a_v$, then $I_v$ itself must change; hence every active cycle $C$ of $\Phi_\ell$ is also an active cycle of $I$. Whenever $C$ has a nonempty Boolean activation set, the $d$-ary CRC fixes some component $I_{i_C}$ to a constant $c_C$ on $A_C(I)$, which fixes the encoded Boolean component $(\Phi_\ell)_{i_C}$ to $\ind{c_C=a_{i_C}}$ on $A_C(\Phi_\ell)$. This reduction uses only the two-valued output range of the verification tests in $L_d^{\mathrm{suff}}$ and imposes no restriction on arbitrary unary local operations.

\begin{proof}[Proof of Theorem~\ref{thm:ducc-sufficiency}]
The degenerate case $d=1$ is trivial since $|D^V|=1$. For $d=2$, sufficiency holds by Theorem~\ref{thm:ducc-binary}. For $d\geq 3$, Proposition~\ref{prop:iv-finite-to-binary} ensures that every nontrivial Boolean encoding $\Phi_\ell$ induced by $\ell\in(L_d^{\mathrm{suff}})^V$ is self-independent and inherits the binary CRC from the $d$-ary CRC of $I$. By Theorem~\ref{thm:ducc-binary}, each $\Phi_\ell$ has a unique fixed point. Proposition~\ref{prop:iv-finite-to-binary} then gives the validity of $I$.
\end{proof}

\section{Finite-Alphabet Verification and Boolean Encoding}
\label{app:iv-finite-reduction}

This appendix proves Proposition~\ref{prop:iv-finite-to-binary} in three steps: completeness of the verification family $L_d^{\mathrm{suff}}$, construction of the Boolean encoding $\Phi_\ell$ together with its fixed-point bijection, and transfer of the CRC from $I$ to $\Phi_\ell$.

\subsection{Completeness of the verification family}

Recall the operator family $L_d^{\mathrm{suff}}$ on $D=\{0,\ldots,d-1\}$ defined in Eq.~\eqref{eq:sufficient-operator-family}.

\begin{theorem}[Verification reduction {\cite[Sec.~3.5, Theorem~5]{baumelerSpaceLogicallyConsistent2016}}]
\label{thm:verification-reduction}
Let $I:D^V\to D^V$ be a deterministic classical process, and write $\operatorname{Fix}(f):=\{z:f(z)=z\}$ for the fixed-point set of a map $f$. The unique-fixed-point condition
\[
 |\operatorname{Fix}(\ell\circ I)|=1
\]
holds for every $\ell\in(D^D)^V$ if and only if it holds for every $\ell\in(L_d^{\mathrm{suff}})^V$.
\end{theorem}

\subsection{Boolean encoding and fixed-point correspondence}

Fix $d\geq 3$ and a verification profile $\ell=(\ell_i)_{i\in V}\in(L_d^{\mathrm{suff}})^V$, and let
\[
 S_\ell:=\{i\in V:\ell_i\ne\operatorname{const}_0\}
\]
be the subset of parties with nonconstant local operations. If $S_\ell=\varnothing$, then $\ell\circ I$ is the constant-zero map and has the unique fixed point $0^V$. Assume henceforth that $S_\ell\ne\varnothing$. For each party $i\in S_\ell$, there exist unique $a_i\in D$ and $b_i\in D\setminus\{0\}$ such that $\ell_i=\ell_{a_i,b_i}$.

Define the output-embedding map $\eta_\ell:\mathbb{B}^{S_\ell}\to D^V$ by
\[
 (\eta_\ell(x))_i:=
 \begin{cases}
  b_i x_i,&i\in S_\ell,\\
  0,&i\notin S_\ell.
 \end{cases}
\]
Because $b_i\ne 0$ for all $i\in S_\ell$, the map $\eta_\ell$ is injective. Define the induced Boolean network $\Phi_\ell:\mathbb{B}^{S_\ell}\to\mathbb{B}^{S_\ell}$ on $S_\ell$ by
\begin{equation}
 (\Phi_\ell)_i(x)
 :=\ind{I_i(\eta_\ell(x))=a_i},
 \qquad i\in S_\ell.
 \label{eq:induced-boolean-candidate}
\end{equation}
If $I$ is self-independent, then $I_i(\eta_\ell(x))$ does not depend on party $i$'s binary-encoded output $x_i$, so $\Phi_\ell$ is self-independent as well.

\begin{lemma}[Fixed-point correspondence]
\label{lem:fixed-point-correspondence}
The map $x\mapsto\eta_\ell(x)$ restricts to a bijection from $\operatorname{Fix}(\Phi_\ell)$ onto $\operatorname{Fix}(\ell\circ I)$.
\end{lemma}

\begin{proof}
For every $x\in\mathbb{B}^{S_\ell}$, if $i\in S_\ell$ then
\[
 (\ell_i\circ I_i)(\eta_\ell(x))
 =\ell_{a_i,b_i}\bigl(I_i(\eta_\ell(x))\bigr)
 =b_i(\Phi_\ell)_i(x),
\]
while if $i\notin S_\ell$ then $(\ell_i\circ I_i)(\eta_\ell(x))=0$. Comparing with the definition of $\eta_\ell$ gives the intertwining relation
\begin{equation}
 (\ell\circ I)(\eta_\ell(x))
 =\eta_\ell(\Phi_\ell(x)).
 \label{eq:eta-intertwines}
\end{equation}
Consequently, if $x\in\operatorname{Fix}(\Phi_\ell)$, then $\eta_\ell(x)\in\operatorname{Fix}(\ell\circ I)$.

Conversely, let $\vec{o}\in\operatorname{Fix}(\ell\circ I)$. By the output range of each $\ell_i$, every party $i\notin S_\ell$ has output $o_i=0$ and every party $i\in S_\ell$ has output $o_i\in\{0,b_i\}$. Hence $\vec{o}=\eta_\ell(x)$ for a unique $x\in\mathbb{B}^{S_\ell}$. Substituting $\vec{o}=\eta_\ell(x)$ into $\vec{o}=(\ell\circ I)(\vec{o})$, applying Eq.~\eqref{eq:eta-intertwines}, and using the injectivity of $\eta_\ell$ yields $x=\Phi_\ell(x)$.
\end{proof}

\subsection{Transfer of the CRC}

To distinguish the switch functions of $\Phi_\ell$ and $I$, we write $G_v^u[\Phi_\ell]$ and $G_v^u[I]$, respectively. For distinct parties $u,v\in S_\ell$, the Boolean switch of $\Phi_\ell$ satisfies
\[
 G_v^u[\Phi_\ell](x_{-u})=1
 \quad\Longleftrightarrow\quad
 (\Phi_\ell)_v(x^{u\leftarrow 0})
 \ne(\Phi_\ell)_v(x^{u\leftarrow 1}).
\]
For any cycle $C$ in the causal structure of $\Phi_\ell$, let $A_C(\Phi_\ell)\subseteq\mathbb{B}^{S_\ell}$ denote its Boolean activation set.

\begin{lemma}[Active-edge transfer]
\label{lem:active-edge-transfer}
If $u,v\in S_\ell$ are distinct parties and $G_v^u[\Phi_\ell](x_{-u})=1$, then
\[
 G_v^u[I]\bigl((\eta_\ell(x))_{-u}\bigr)=1.
\]
\end{lemma}

\begin{proof}
The condition $G_v^u[\Phi_\ell](x_{-u})=1$ means that exactly one of the two process responses
\[
 I_v\bigl(\eta_\ell(x^{u\leftarrow 0})\bigr),
 \qquad
 I_v\bigl(\eta_\ell(x^{u\leftarrow 1})\bigr)
\]
equals $a_v$; in particular, these two responses are distinct. Their output arguments $\eta_\ell(x^{u\leftarrow 0})$ and $\eta_\ell(x^{u\leftarrow 1})$ agree for all parties other than $u$, while assigning outputs $0$ and $b_u$ to party $u$. Thus $I_v$ is nonconstant as party $u$'s output $o_u$ varies over $D$ with all other party outputs fixed to $(\eta_\ell(x))_{-u}$, which is precisely $G_v^u[I]\bigl((\eta_\ell(x))_{-u}\bigr)=1$.
\end{proof}

\begin{lemma}[Cycle-resolution criterion transfer]
\label{lem:ducc-transfer}
If a self-independent deterministic classical process $I:D^V\to D^V$ satisfies the $d$-ary CRC, then $\Phi_\ell$ satisfies the binary CRC.
\end{lemma}

\begin{proof}
Let $C$ be a cycle in the causal structure of $\Phi_\ell$. By Lemma~\ref{lem:active-edge-transfer}, every directed edge of $C$ also belongs to the causal structure of $I$, so $C$ is a cycle of $I$ satisfying
\begin{equation}
 \eta_\ell\bigl(A_C(\Phi_\ell)\bigr)\subseteq A_C(I).
 \label{eq:activation-set-inclusion}
\end{equation}
If $A_C(\Phi_\ell)=\varnothing$, then $C$ satisfies the first alternative of the binary CRC (cycle breaking). Otherwise, $A_C(\Phi_\ell)\ne\varnothing$ implies $A_C(I)\ne\varnothing$ by Eq.~\eqref{eq:activation-set-inclusion}, so the second alternative of the $d$-ary CRC (input freezing) for $I$ gives a party $i_C\in C$ and $c_C\in D$ such that
\[
 I_{i_C}(\vec{o})=c_C
 \qquad\text{for all }\vec{o}\in A_C(I).
\]
By Eq.~\eqref{eq:activation-set-inclusion}, this holds at $\vec{o}=\eta_\ell(x)$ for every $x\in A_C(\Phi_\ell)$. Substituting into Eq.~\eqref{eq:induced-boolean-candidate} gives
\[
 (\Phi_\ell)_{i_C}(x)
 =\ind{c_C=a_{i_C}}
 \qquad\text{for all }x\in A_C(\Phi_\ell),
\]
so $(\Phi_\ell)_{i_C}$ is constant throughout $A_C(\Phi_\ell)$, establishing input freezing for $\Phi_\ell$ (in particular, $C$ cannot be chordless in $\Phi_\ell$, since no chordless cycle can satisfy input freezing). Since $C$ was arbitrary, $\Phi_\ell$ satisfies the binary CRC.
\end{proof}

\begin{proof}[Proof of Proposition~\ref{prop:iv-finite-to-binary}]
For $\ell=(\operatorname{const}_0)_{i\in V}$, the map $\ell\circ I$ is identically $0^V$ and has a unique fixed point. For every other $\ell\in(L_d^{\mathrm{suff}})^V$, we have $S_\ell\ne\varnothing$, giving the nonempty self-independent Boolean network $\Phi_\ell$ in Eq.~\eqref{eq:induced-boolean-candidate}, whose fixed points are in bijection with those of $\ell\circ I$ by Lemma~\ref{lem:fixed-point-correspondence}. Combined with Theorem~\ref{thm:verification-reduction}, this proves that $I$ is valid if and only if every such $\Phi_\ell$ has a unique fixed point. Finally, Lemma~\ref{lem:ducc-transfer} shows that if $I$ satisfies the $d$-ary CRC, then every such $\Phi_\ell$ satisfies the binary CRC.
\end{proof}

\section{CRC Characterization of Product-Term Processes}\label{proof:necessity of CRC for product term}

\begin{proof}[Proof of Proposition~\ref{prop:crc-product-term}]
For any cycle $C$ in $G_I$ and each $i\in C$, the product-term form~\eqref{eq: product form} gives
\[
G^{P_C(i)}_i(\vec{O}_{-P_C(i)})
=
\bigwedge_{m\in\Pa(i)\setminus\{P_C(i)\}}
(O_m\oplus P_{im}).
\]
Consequently, throughout the activation set $A_C(I)$,
\begin{equation}
I_i(\vec{o})=o_{P_C(i)}\oplus P_{i,P_C(i)},
\qquad \vec{o}\in A_C(I).
\label{eq:product-active-component}
\end{equation}

We first observe that every chorded cycle $C$ in $G_I$ automatically satisfies the CRC. Indeed, choose a chord $m\to i$ of $C$ (so $m,i\in C$ and $m\neq P_C(i)$), and let $j$ be the immediate successor of $m$ along $C$ (so $i\neq j$ and $m = P_C(j)$). If $A_C(I)=\varnothing$, then $C$ satisfies cycle breaking. Otherwise, for every $\vec{o}\in A_C(I)$, activation of $P_C(i)\to i$ forces $o_m\oplus P_{im}=1$, i.e., $o_m=1\oplus P_{im}$. Substituting into Eq.~\eqref{eq:product-active-component} at $j$ gives
\[
I_j(\vec{o})=1\oplus P_{im}\oplus P_{jm}
\qquad\text{for every }\vec{o}\in A_C(I),
\]
so $C$ satisfies input freezing.

We now prove the equivalences $(1)\Leftrightarrow(2)\Leftrightarrow(3)$:
\begin{itemize}
    \item $(2)\Rightarrow(1)$ follows directly from Theorem~\ref{thm:ducc-sufficiency}.
    \item $(1)\Rightarrow(2)$: if $I$ is valid, then every chordless cycle in $G_I$ must satisfy cycle breaking by the classical case of Theorem~\ref{thm:cae-necessity} (Sec.~\ref{sec:cae}), while every chorded cycle automatically satisfies the CRC by the argument above. Hence $I$ satisfies the CRC.
    \item $(2)\Leftrightarrow(3)$: because every chorded cycle automatically satisfies the CRC, $I$ satisfies the CRC if and only if $A_C(I)=\varnothing$ for every chordless cycle $C$ in $G_I$. For a chordless cycle $C$, the activation function
    \[
    \Lambda_C(\vec{o}) = \bigwedge_{i\in C}\;\bigwedge_{m\in\Pa(i)\setminus\{P_C(i)\}} (o_m\oplus P_{im})
    \]
    is a conjunction of literals over exterior variables $m\in E_C$ (none of which lie in $C$ by chordlessness). Such a conjunction is identically zero ($A_C(I)=\varnothing$) if and only if some variable $m\in E_C$ appears with opposite signs, i.e., there exist distinct $i,j\in C$ and $m\in\Pa(i)\cap\Pa(j)$ such that $P_{im}\oplus P_{jm}=1$.
\end{itemize}
\end{proof}

\section{Enumeration and Catalog of \texorpdfstring{$(4,2,2)$}{(4,2,2)} Deterministic Classical Processes}\label{app:enumeration}

\subsection{Enumeration procedures}\label{enumeration}

Theorem~\ref{thm:richard-forbidden-subnetwork} states that every subnetwork of a Boolean network $F$ has a unique fixed point if and only if $F$ contains no even or odd self-dual subnetwork. This condition also characterizes process validity. In any tuple of deterministic local operations, constant operations select a subnetwork by fixing outputs, and the remaining identities and bit flips preserve the union of the two forbidden classes.

Each party's input is a Boolean function of the other three parties' outputs, giving $2^8=256$ functions per party and $256^4$ candidate maps. Swapping a party's input labels exchanges its function with its complement. Choosing one representative from each complementary pair leaves $128^4$ candidates. For $n$ parties, the search space before pruning has size $2^{n(2^{n-1}-1)}$, which grows doubly exponentially with $n$.

We prune the search by checking two-party subnetworks as we add one party at a time. For each surviving assignment, we try all $128$ functions for the next party and retain an extension only if every newly formed pair is valid for all four assignments of the other two parties' outputs (Table~\ref{tab:pairwise-pruning}).

\begin{table}[t]
    \centering
    \caption{Candidate counts at each stage of two-party screening in the $(4,2,2)$ enumeration.}
    \label{tab:pairwise-pruning}
    \begin{tabular}{@{}crr@{}}
        \toprule
        Parties assigned & Candidates considered & Candidates retained \\
        \midrule
        1 & $128$           & $128$       \\
        2 & $16{,}384$      & $5{,}184$   \\
        3 & $663{,}552$     & $72{,}200$  \\
        4 & $9{,}241{,}600$ & $386{,}601$ \\
        \bottomrule
    \end{tabular}
\end{table}

Testing the three- and four-partite subnetworks of the $386{,}601$ surviving candidates yields $346{,}359$ valid processes. Party permutations and independent relabelings of each party's input and output bits generate a group of order $4!\,2^8=6{,}144$. Under these symmetries, the valid processes form $1{,}291$ equivalence classes and realize $69$ causal structures up to isomorphism.

We cross-checked the enumeration using an independent pairwise validity criterion. For one representative of each class, we also verified directly that each of the $4^4=256$ tuples of deterministic local operations yields a unique fixed point.

\subsection{Causal structures and equivalence classes}\label{classfication}

Figures~\ref{fig:4p-graphs-1-9}--\ref{fig:4p-graphs-58-69} display all $69$ admissible causal structures in the $(4,2,2)$ setting, and Tables~\ref{tab:4p-graph-counts} and~\ref{tab:4p-graph-counts-continued} summarize, for each graph, its number of equivalence classes $n_c$, its party-role counts, and its ICO class counts, for a total of $1{,}291$ equivalence classes. The catalog is partitioned into six structural groups, matching both the figure groupings and the horizontal rules in the tables:
\begin{itemize}
    \item \emph{Disconnected graphs (Graphs~1--9; $11$ classes):} Graphs~1--8 each contain at least one independent party (a vertex with zero in-degree and zero out-degree, counted in both the Initial and Final columns); Graph~9 consists of two disjoint directed edges.
    \item \emph{Graphs with initial and final parties (Graphs~10--38; $314$ classes):} All $29$ connected structures with at least one initial party and at least one final party.
    \item \emph{Initial-party graphs without a final party or complete three-party core (Graphs~39--51; $364$ classes):} Thirteen connected structures with one or two initial parties and no final party.
    \item \emph{AFBW-switch graphs (Graphs~52--54; $275$ classes):} Three structures with a single initial party and no final party.
    \item \emph{Final-party graphs without an initial party (Graphs~55--57; $31$ classes):} Three structures with a unique final party and no initial party.
    \item \emph{Graphs with neither initial nor final parties (Graphs~58--69; $296$ classes):} Twelve structures in which every party has nonzero in-degree and nonzero out-degree.
\end{itemize}

In Tables~\ref{tab:4p-graph-counts} and~\ref{tab:4p-graph-counts-continued}, a dash indicates that the column is not tabulated for that graph: the Independent column is listed only for disconnected graphs (Graphs~1--9), and the Induced ICO and Intrinsic ICO columns are listed only for connected graphs that admit ICO (Graphs~52--69). Recall from Definition~\ref{Definition: ICO} that a process exhibits \emph{intrinsic ICO} if it has no initial party, and \emph{induced ICO} if it has at least one initial party and some finite sequence of joint output assignments to all initial parties at each step (recomputing the initial parties of the reduced process after each restriction) yields a nonempty subprocess with no initial party.

Among the connected graphs that admit ICO (Graphs~52--69), there are $151$ induced ICO classes and $327$ intrinsic ICO classes; including the single disconnected induced-ICO class on Graph~8 (the tripartite AFBW process paired with an isolated party) gives $152$ induced ICO classes across all $69$ graphs. Every equivalence class on Graphs~55--69 ($31$ on Graphs~55--57 and $296$ on Graphs~58--69) exhibits intrinsic ICO by definition, because these graphs have no initial party. On graphs with an initial party, the ICO counts need not sum to $n_c$, because a single causal structure can also admit equivalence classes with dynamical causal order: all $3$ classes on Graph~52 exhibit induced ICO, Graph~53 has $17$ induced ICO classes and $6$ classes with dynamical causal order, and Graph~54 has $131$ induced ICO classes and $118$ classes with dynamical causal order.

\begin{table}[htbp]
  \centering
  \scriptsize
  \caption{Equivalence classes and party roles for Graphs~1--38.}
  \label{tab:4p-graph-counts}
  \renewcommand{\arraystretch}{1.18}
  \setlength{\tabcolsep}{5pt}
  \begin{tabular}{r r r r r r r}
    \toprule
    Graph & $n_c$ & Initial & Final & Independent & \shortstack{Induced\\ICO classes} & \shortstack{Intrinsic\\ICO classes} \\
    \midrule
    1 & 1 & 4 & 4 & 4 & -- & -- \\
    2 & 1 & 3 & 3 & 2 & -- & -- \\
    3 & 1 & 2 & 3 & 1 & -- & -- \\
    4 & 2 & 3 & 2 & 1 & -- & -- \\
    5 & 1 & 2 & 2 & 1 & -- & -- \\
    6 & 2 & 2 & 2 & 1 & -- & -- \\
    7 & 1 & 2 & 1 & 1 & -- & -- \\
    8 & 1 & 1 & 1 & 1 & -- & -- \\
    9 & 1 & 2 & 2 & 0 & -- & -- \\
    \midrule
    10 & 1 & 1 & 3 & -- & -- & -- \\
    11 & 6 & 1 & 2 & -- & -- & -- \\
    12 & 2 & 1 & 1 & -- & -- & -- \\
    13 & 2 & 1 & 2 & -- & -- & -- \\
    14 & 2 & 1 & 1 & -- & -- & -- \\
    15 & 15 & 1 & 1 & -- & -- & -- \\
    16 & 77 & 1 & 1 & -- & -- & -- \\
    17 & 2 & 1 & 2 & -- & -- & -- \\
    18 & 2 & 1 & 1 & -- & -- & -- \\
    19 & 20 & 1 & 1 & -- & -- & -- \\
    20 & 60 & 1 & 1 & -- & -- & -- \\
    21 & 1 & 1 & 2 & -- & -- & -- \\
    22 & 1 & 1 & 1 & -- & -- & -- \\
    23 & 2 & 1 & 1 & -- & -- & -- \\
    24 & 5 & 1 & 1 & -- & -- & -- \\
    25 & 5 & 1 & 1 & -- & -- & -- \\
    26 & 1 & 1 & 1 & -- & -- & -- \\
    27 & 1 & 1 & 2 & -- & -- & -- \\
    28 & 1 & 1 & 1 & -- & -- & -- \\
    29 & 5 & 1 & 1 & -- & -- & -- \\
    30 & 4 & 1 & 1 & -- & -- & -- \\
    31 & 2 & 2 & 2 & -- & -- & -- \\
    32 & 5 & 2 & 2 & -- & -- & -- \\
    33 & 2 & 2 & 1 & -- & -- & -- \\
    34 & 20 & 2 & 1 & -- & -- & -- \\
    35 & 53 & 2 & 1 & -- & -- & -- \\
    36 & 2 & 2 & 1 & -- & -- & -- \\
    37 & 5 & 2 & 1 & -- & -- & -- \\
    38 & 10 & 3 & 1 & -- & -- & -- \\
    \bottomrule
  \end{tabular}
\end{table}

\begin{table}[htbp]
  \centering
  \scriptsize
  \caption{Equivalence classes and party roles for Graphs~39--69 (continued). The Total row sums $n_c$ over all $69$ graphs and the ICO columns over Graphs~52--69; disconnected Graph~8 contributes one additional trivial induced-ICO class.}
  \label{tab:4p-graph-counts-continued}
  \renewcommand{\arraystretch}{1.18}
  \setlength{\tabcolsep}{5pt}
  \begin{tabular}{r r r r r r r}
    \toprule
    Graph & $n_c$ & Initial & Final & Independent & \shortstack{Induced\\ICO classes} & \shortstack{Intrinsic\\ICO classes} \\
    \midrule
    39 & 1 & 1 & 0 & -- & -- & -- \\
    40 & 2 & 1 & 0 & -- & -- & -- \\
    41 & 7 & 1 & 0 & -- & -- & -- \\
    42 & 1 & 1 & 0 & -- & -- & -- \\
    43 & 7 & 1 & 0 & -- & -- & -- \\
    44 & 108 & 1 & 0 & -- & -- & -- \\
    45 & 3 & 1 & 0 & -- & -- & -- \\
    46 & 20 & 1 & 0 & -- & -- & -- \\
    47 & 8 & 1 & 0 & -- & -- & -- \\
    48 & 129 & 1 & 0 & -- & -- & -- \\
    49 & 4 & 1 & 0 & -- & -- & -- \\
    50 & 7 & 2 & 0 & -- & -- & -- \\
    51 & 67 & 2 & 0 & -- & -- & -- \\
    \midrule
    52 & 3 & 1 & 0 & -- & 3 & 0 \\
    53 & 23 & 1 & 0 & -- & 17 & 0 \\
    54 & 249 & 1 & 0 & -- & 131 & 0 \\
    \midrule
    55 & 1 & 0 & 1 & -- & 0 & 1 \\
    56 & 4 & 0 & 1 & -- & 0 & 4 \\
    57 & 26 & 0 & 1 & -- & 0 & 26 \\
    \midrule
    58 & 1 & 0 & 0 & -- & 0 & 1 \\
    59 & 1 & 0 & 0 & -- & 0 & 1 \\
    60 & 1 & 0 & 0 & -- & 0 & 1 \\
    61 & 6 & 0 & 0 & -- & 0 & 6 \\
    62 & 6 & 0 & 0 & -- & 0 & 6 \\
    63 & 1 & 0 & 0 & -- & 0 & 1 \\
    64 & 29 & 0 & 0 & -- & 0 & 29 \\
    65 & 18 & 0 & 0 & -- & 0 & 18 \\
    66 & 2 & 0 & 0 & -- & 0 & 2 \\
    67 & 8 & 0 & 0 & -- & 0 & 8 \\
    68 & 108 & 0 & 0 & -- & 0 & 108 \\
    69 & 115 & 0 & 0 & -- & 0 & 115 \\
    \midrule
    Total & 1291 & -- & -- & -- & 151 & 327 \\
    \bottomrule
  \end{tabular}
\end{table}

\providecommand{\fourpgraph}[1]{%
  \begin{subfigure}[b]{0.31\linewidth}%
    \centering
    \includegraphics[width=\linewidth]{figures/4p-causal-structure/4p_#1.pdf}%
    \caption{Graph~#1}%
    \label{fig:4p-graph-#1}%
  \end{subfigure}%
}
\providecommand{\gsep}{\hspace{0.02\linewidth}}
\clearpage
\twocolumngrid
\begin{figure}[tbp]
  \centering
  \fourpgraph{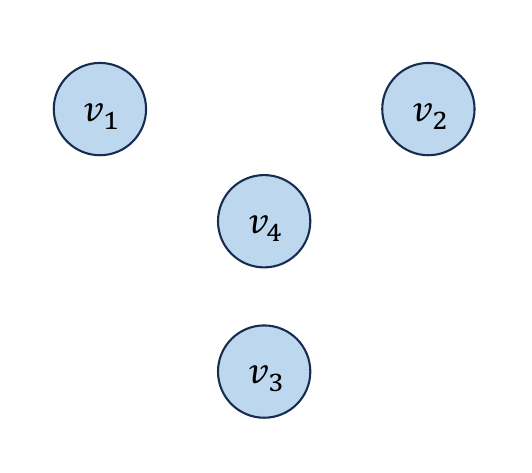}\gsep\fourpgraph{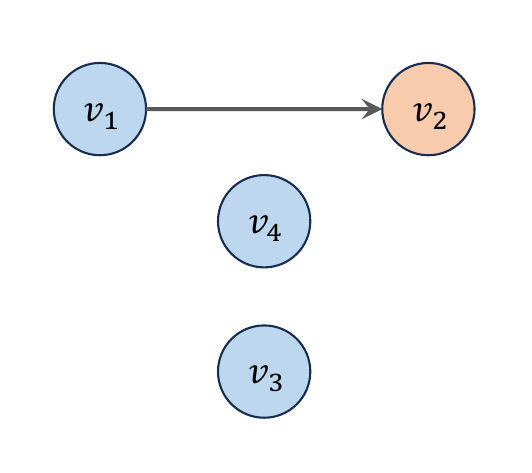}\gsep\fourpgraph{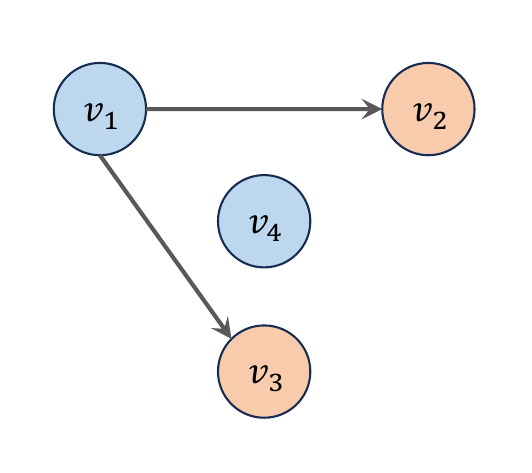}%
  \par\vspace{0.15cm}
  \fourpgraph{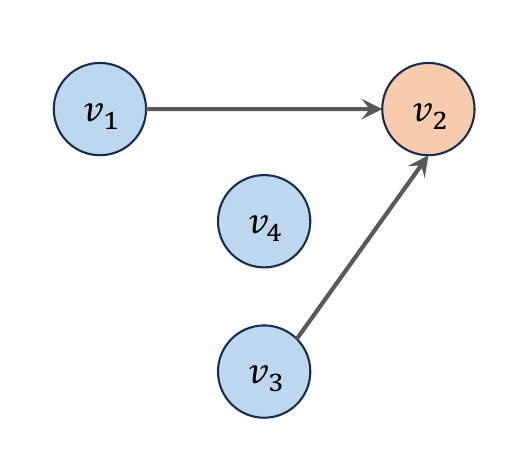}\gsep\fourpgraph{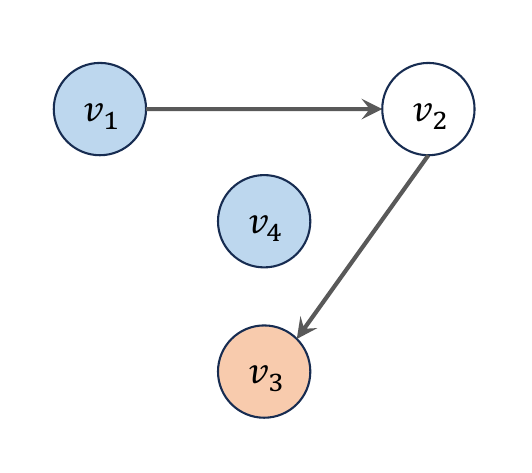}\gsep\fourpgraph{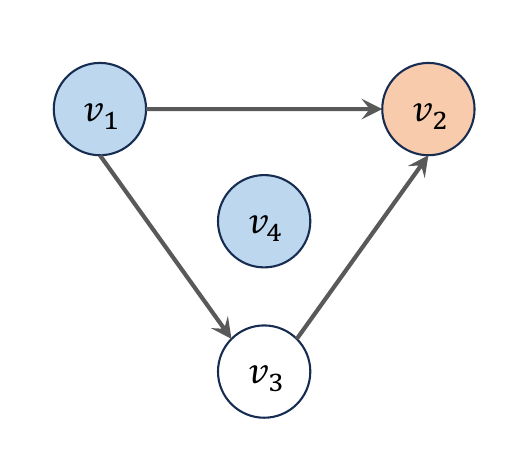}%
  \par\vspace{0.15cm}
  \fourpgraph{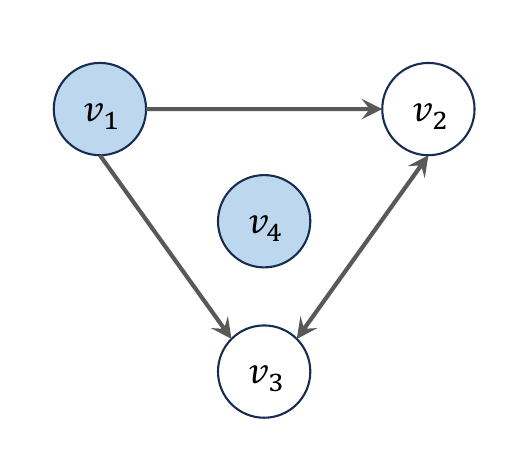}\gsep\fourpgraph{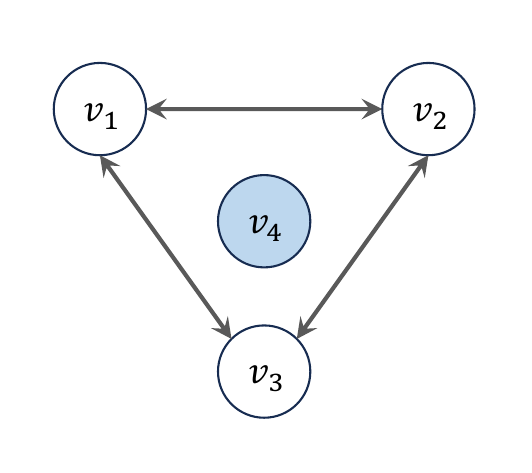}\gsep\fourpgraph{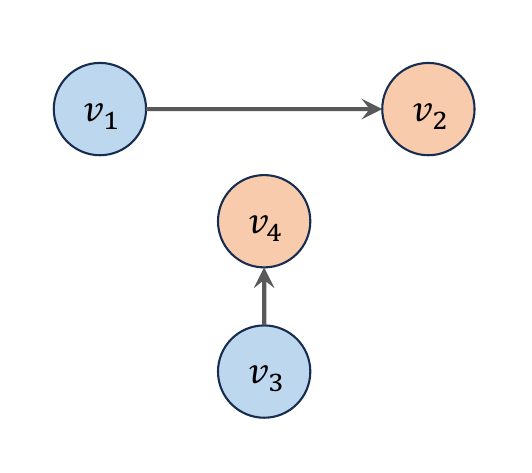}%
  \caption{Disconnected four-party graphs: Graphs~1--9. Across Figs.~\ref{fig:4p-graphs-1-9}--\ref{fig:4p-graphs-58-69}, blue nodes denote initial parties ($\deg^-=0$), orange nodes denote final parties ($\deg^+=0$, $\deg^->0$), and unshaded nodes denote parties with both incoming and outgoing edges.}
  \label{fig:4p-graphs-1-9}
\end{figure}

\begin{figure}[tbp]
  \centering
  \fourpgraph{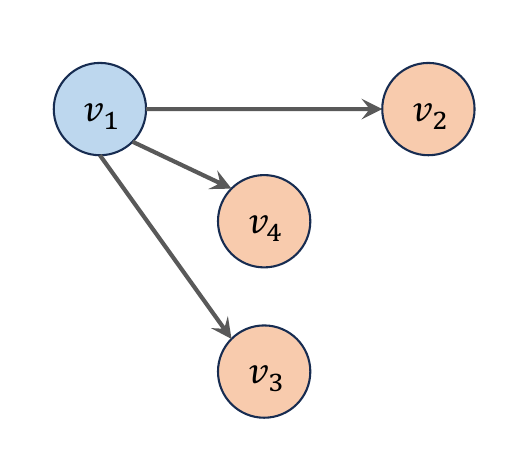}\gsep\fourpgraph{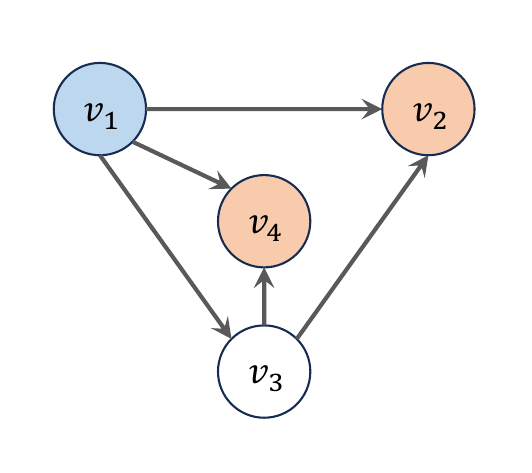}\gsep\fourpgraph{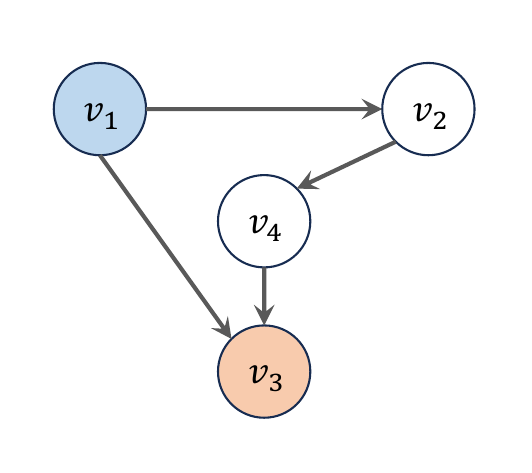}%
  \par\vspace{0.15cm}
  \fourpgraph{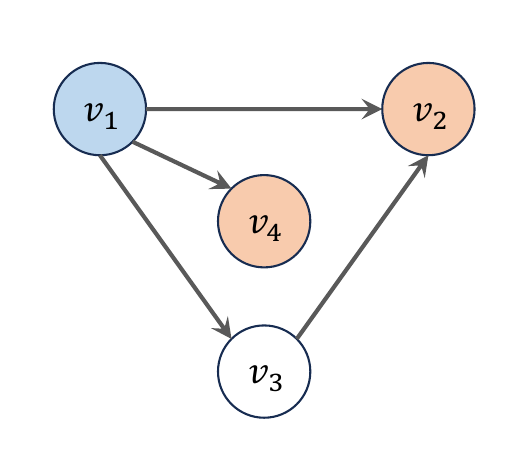}\gsep\fourpgraph{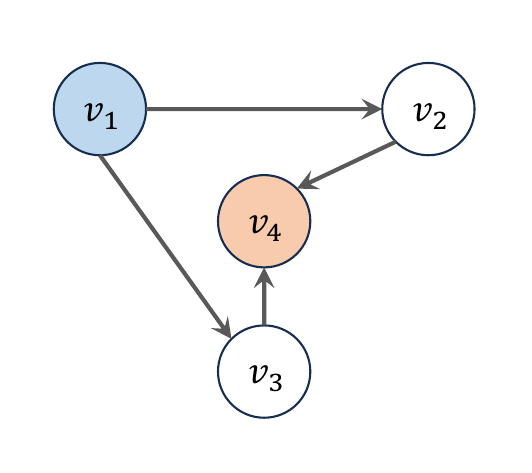}\gsep\fourpgraph{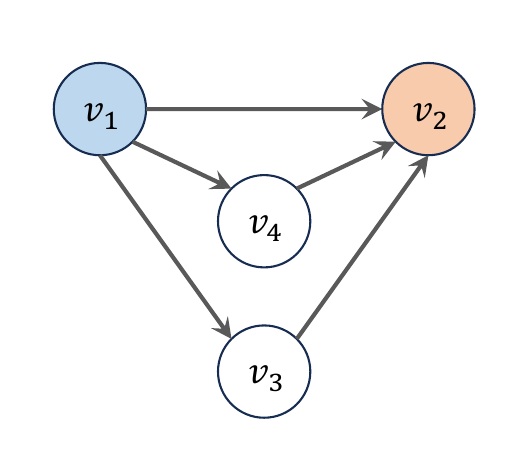}%
  \par\vspace{0.15cm}
  \fourpgraph{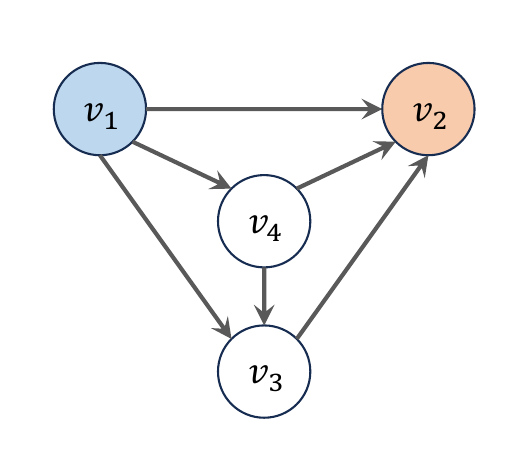}\gsep\fourpgraph{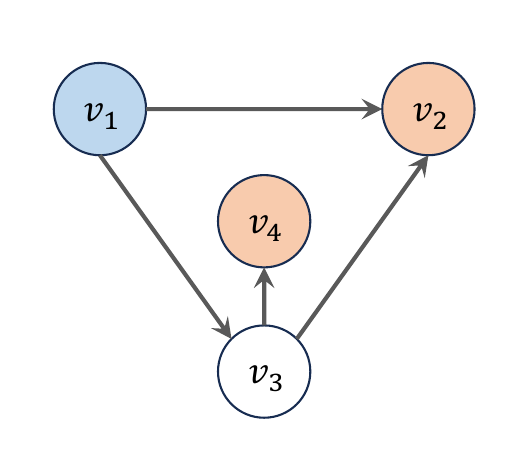}\gsep\fourpgraph{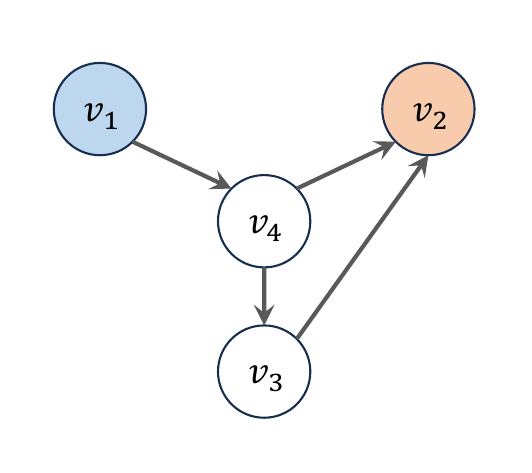}%
  \par\vspace{0.15cm}
  \fourpgraph{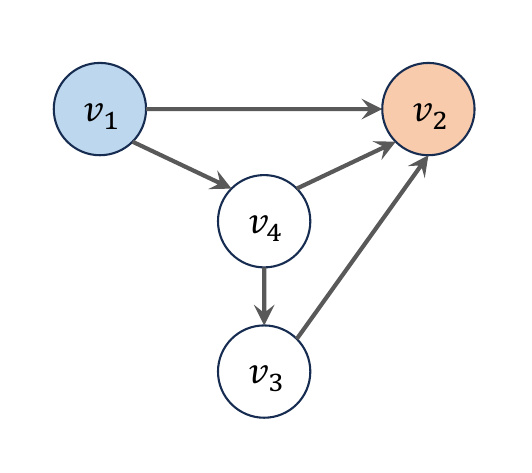}\gsep\fourpgraph{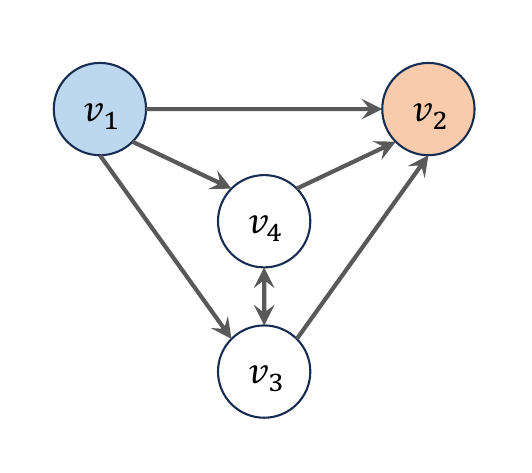}\gsep\fourpgraph{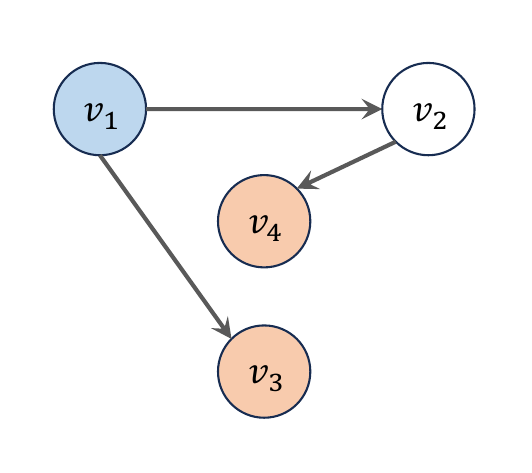}%
  \par\vspace{0.15cm}
  \fourpgraph{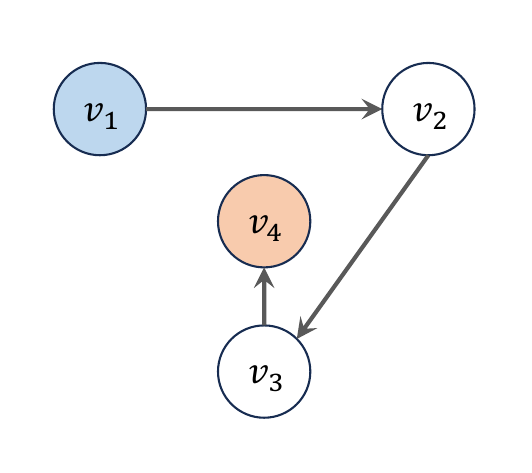}\gsep\fourpgraph{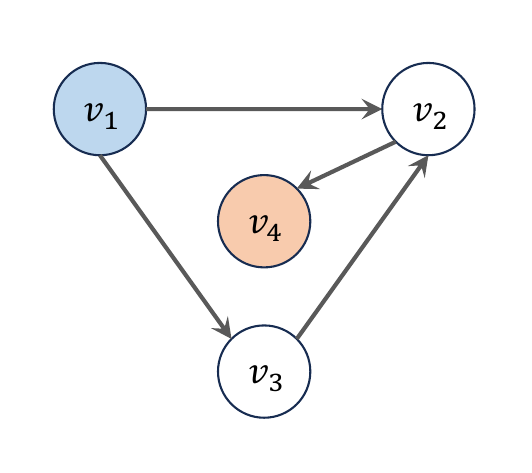}\gsep\fourpgraph{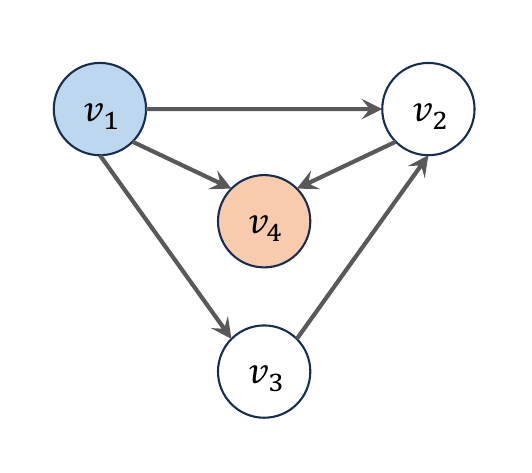}%
  \caption{Graphs with initial and final parties: Graphs~10--24.}
  \label{fig:4p-graphs-10-24}
\end{figure}

\begin{figure}[tbp]
  \centering
  \fourpgraph{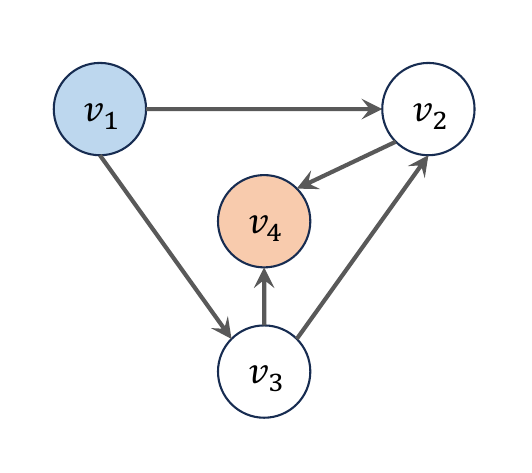}\gsep\fourpgraph{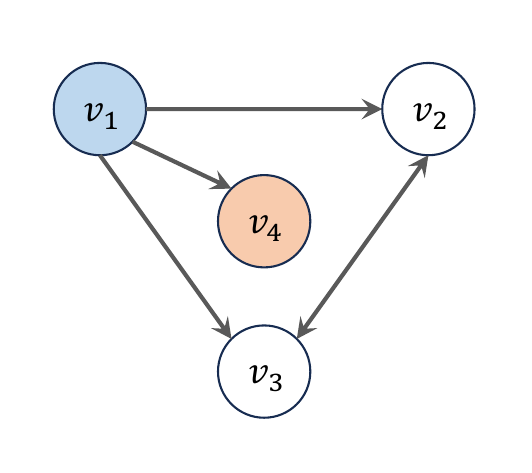}\gsep\fourpgraph{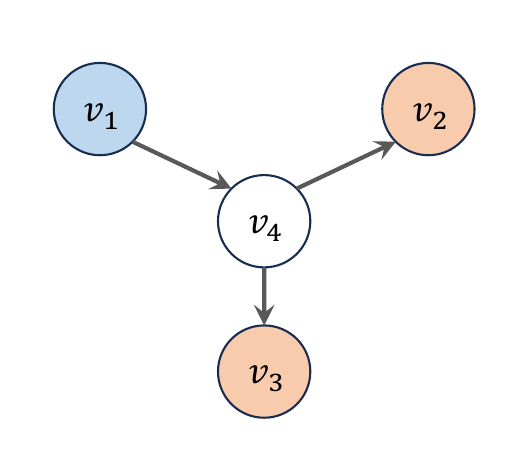}%
  \par\vspace{0.15cm}
  \fourpgraph{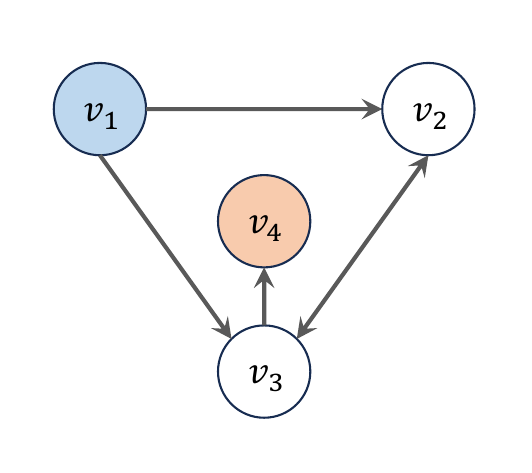}\gsep\fourpgraph{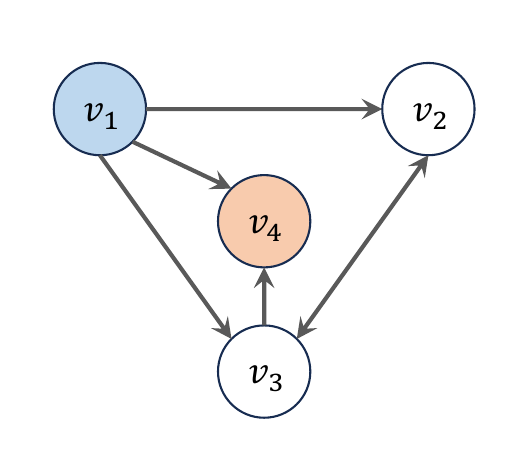}\gsep\fourpgraph{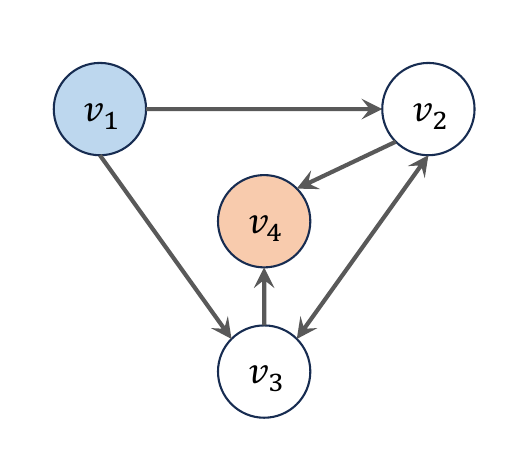}%
  \par\vspace{0.15cm}
  \fourpgraph{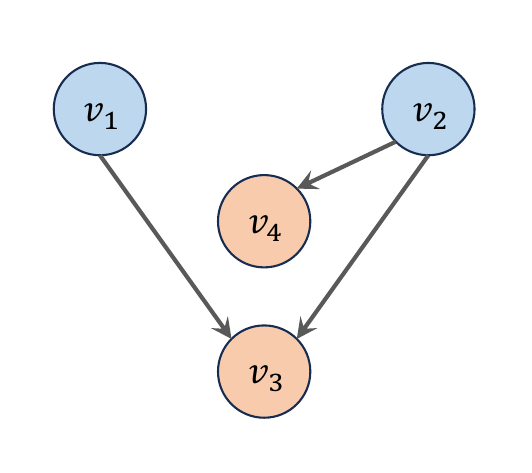}\gsep\fourpgraph{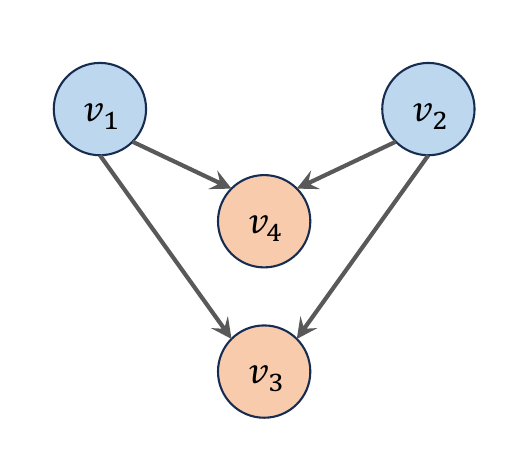}\gsep\fourpgraph{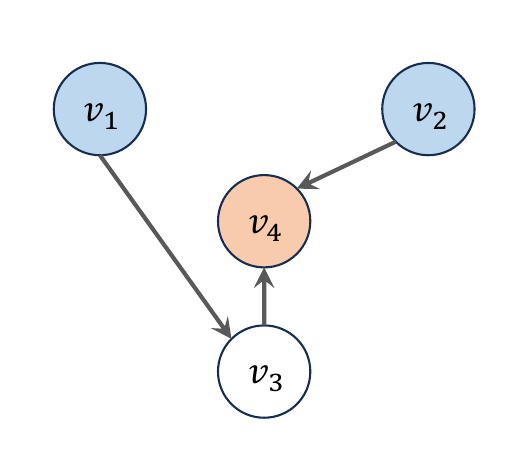}%
  \par\vspace{0.15cm}
  \fourpgraph{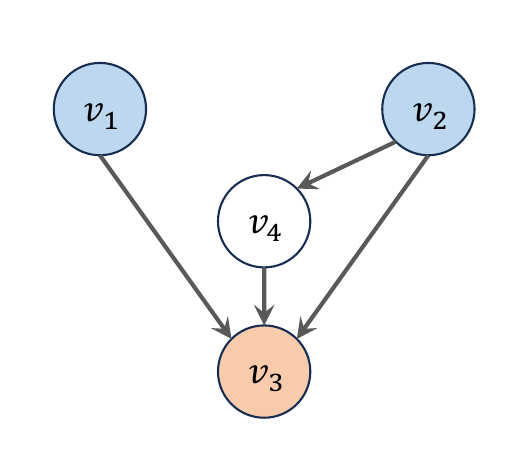}\gsep\fourpgraph{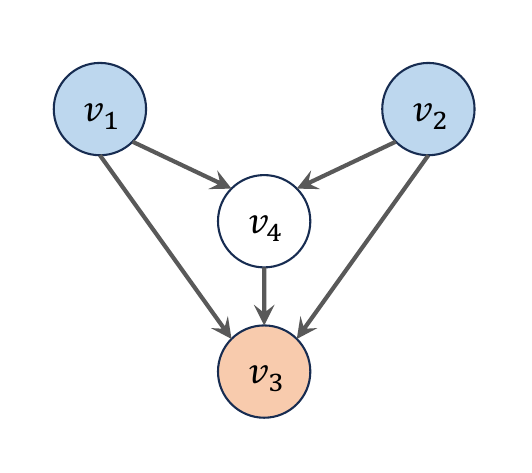}\gsep\fourpgraph{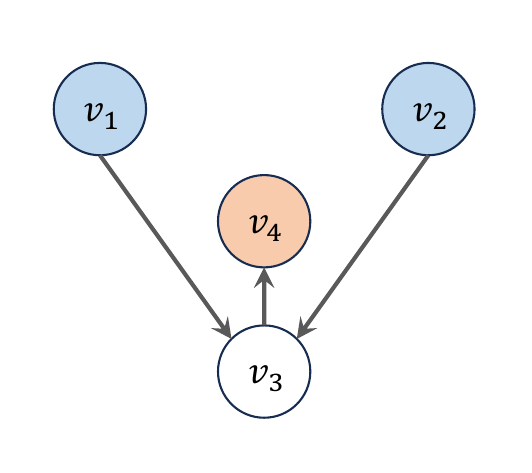}%
  \par\vspace{0.15cm}
  \fourpgraph{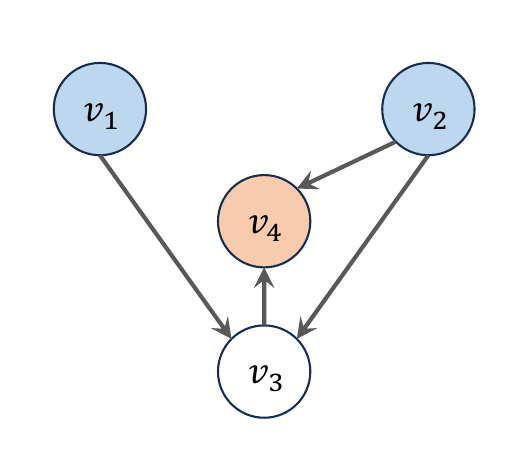}\gsep\fourpgraph{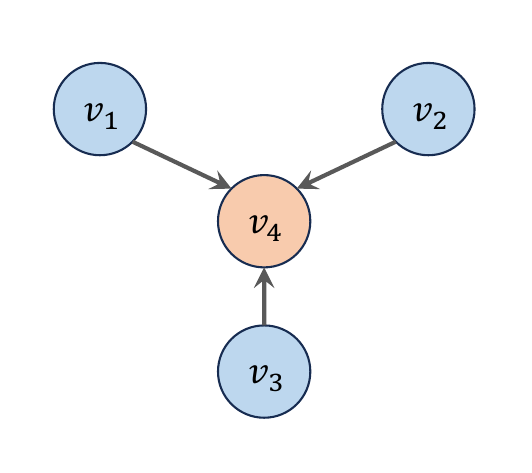}%
  \caption{Graphs with initial and final parties: Graphs~25--38.}
  \label{fig:4p-graphs-25-38}
\end{figure}

\begin{figure}[tbp]
  \centering
  \fourpgraph{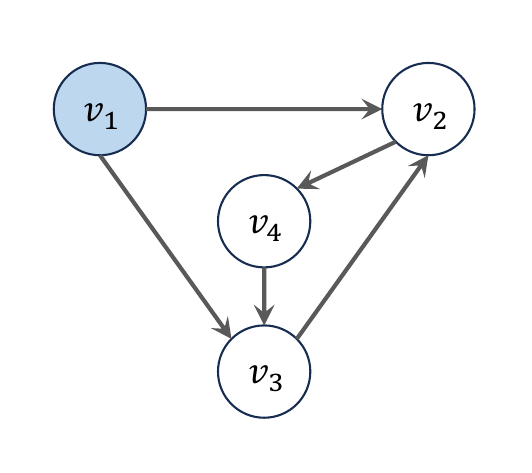}\gsep\fourpgraph{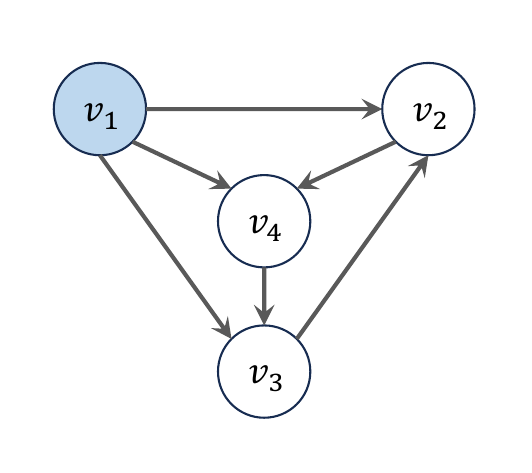}\gsep\fourpgraph{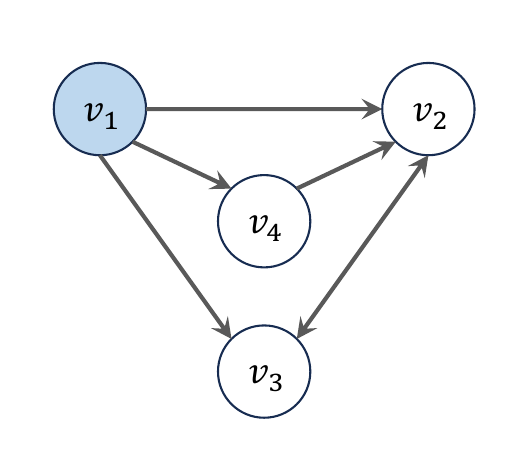}%
  \par\vspace{0.15cm}
  \fourpgraph{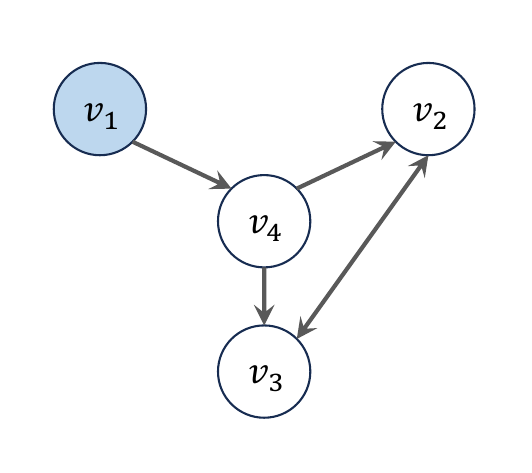}\gsep\fourpgraph{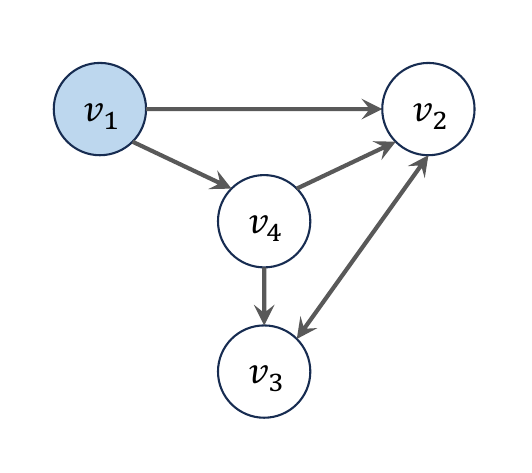}\gsep\fourpgraph{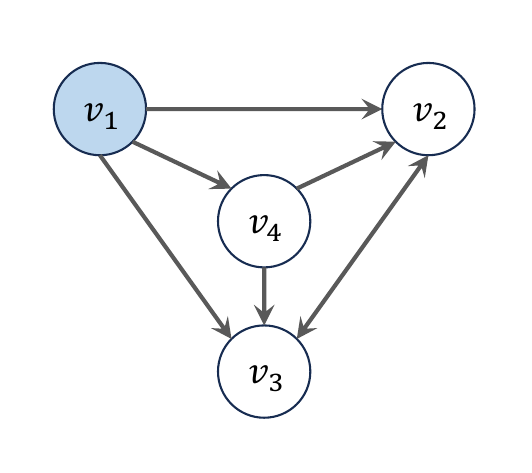}%
  \par\vspace{0.15cm}
  \fourpgraph{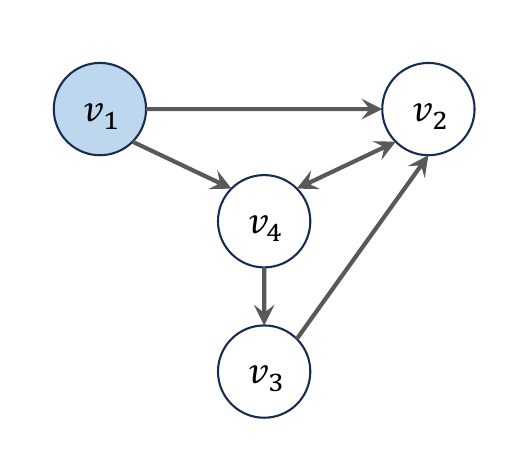}\gsep\fourpgraph{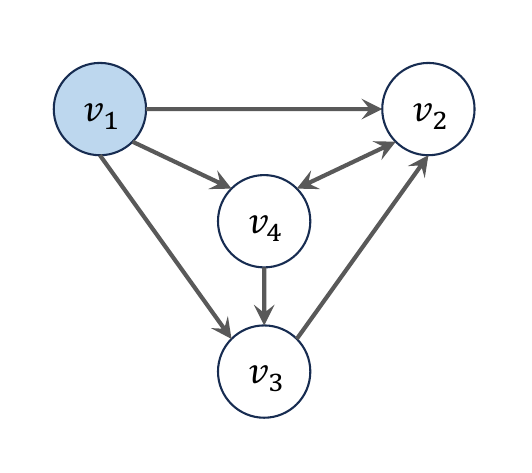}\gsep\fourpgraph{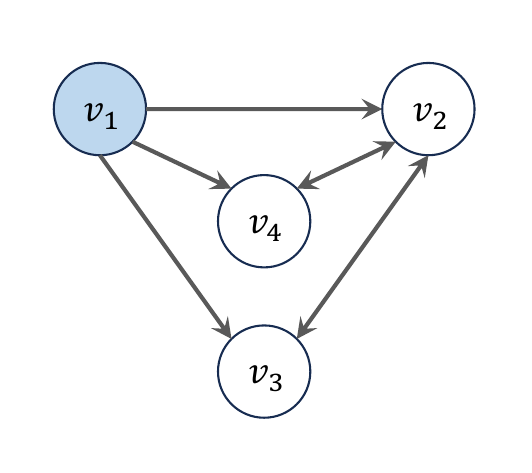}%
  \par\vspace{0.15cm}
  \fourpgraph{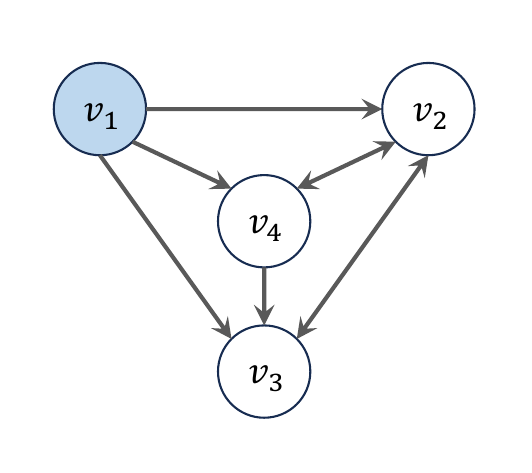}\gsep\fourpgraph{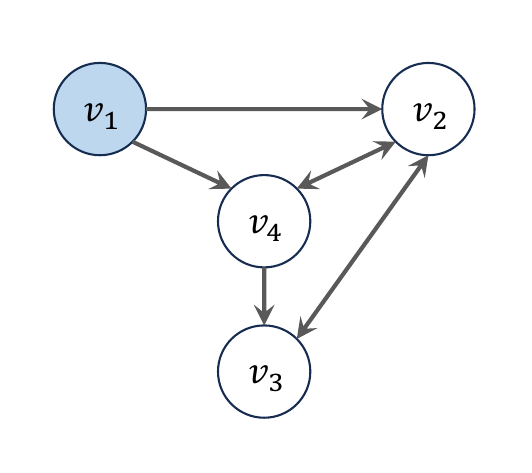}\gsep\fourpgraph{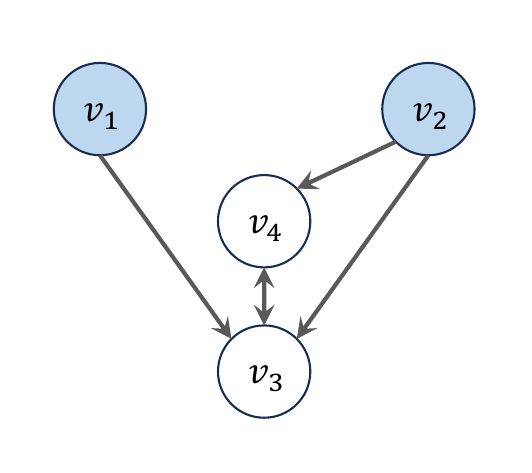}%
  \par\vspace{0.15cm}
  \fourpgraph{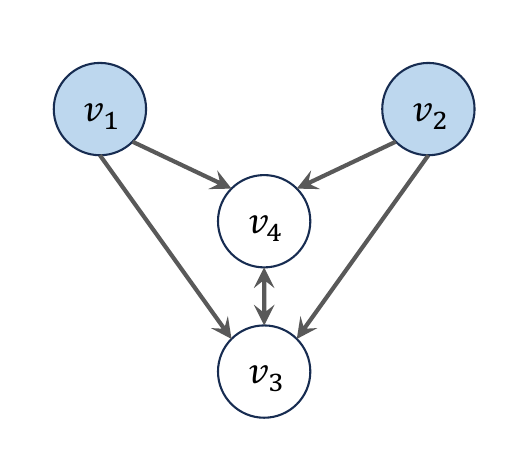}%
  \caption{Graphs with initial parties but no final party: Graphs~39--51.}
  \label{fig:4p-graphs-39-51}
\end{figure}

\begin{figure}[tbp]
  \centering
  \fourpgraph{52}\gsep\fourpgraph{53}\gsep\fourpgraph{54}%
  \caption{AFBW-switch graphs: Graphs~52--54 (reproduced from Fig.~\ref{fig:Circle Switch} for completeness of the four-party catalog).}
  \label{fig:4p-graphs-52-54}
\end{figure}

\begin{figure}[tbp]
  \centering
  \fourpgraph{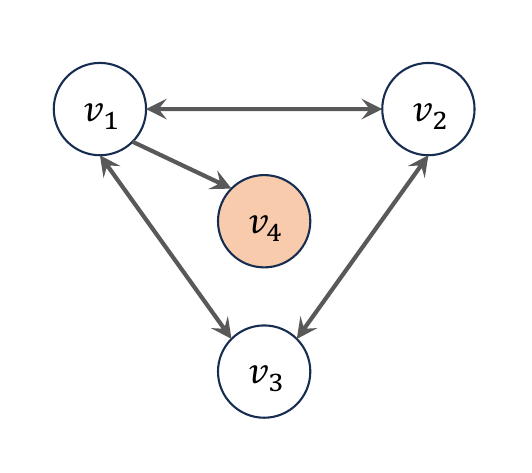}\gsep\fourpgraph{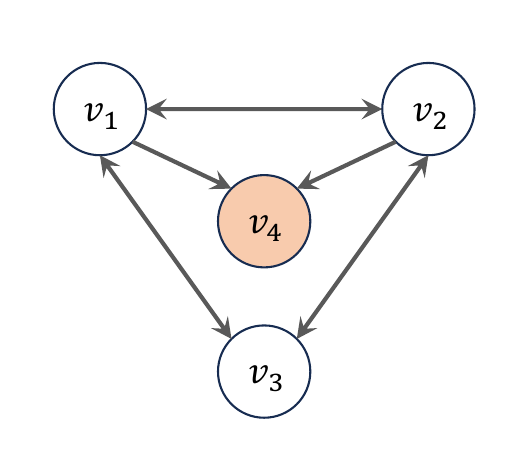}\gsep\fourpgraph{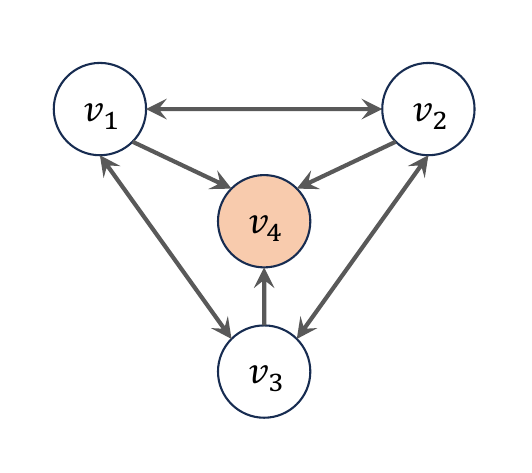}%
  \caption{Graphs with a final party but no initial party: Graphs~55--57, obtained by extending the tripartite AFBW core on $v_1$, $v_2$, and $v_3$ with a final party $v_4$ having one, two, or three incoming edges.}
  \label{fig:4p-graphs-55-57}
\end{figure}

\begin{figure}[tbp]
  \centering
  \fourpgraph{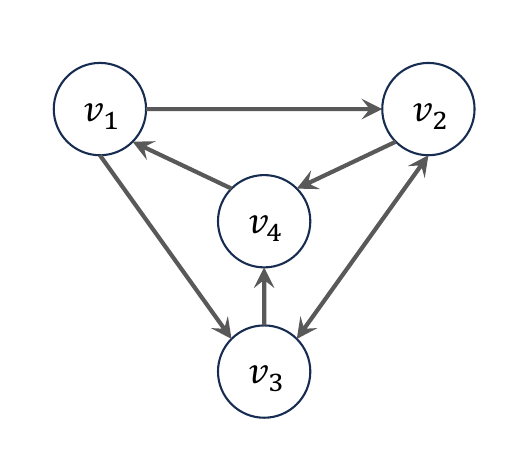}\gsep\fourpgraph{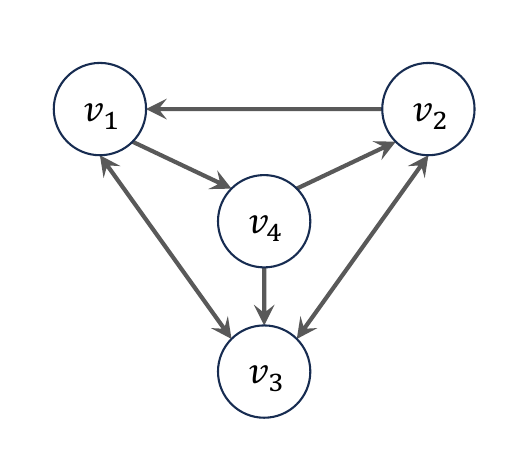}\gsep\fourpgraph{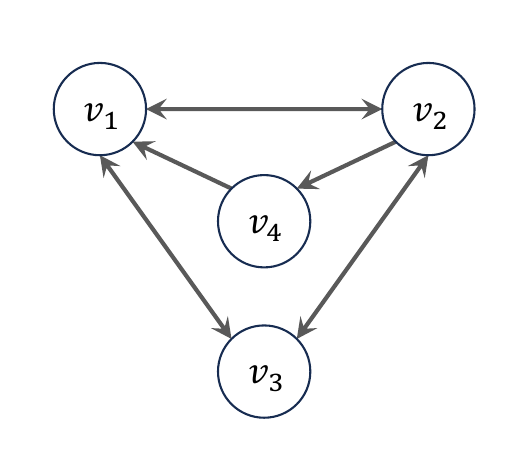}%
  \par\vspace{0.15cm}
  \fourpgraph{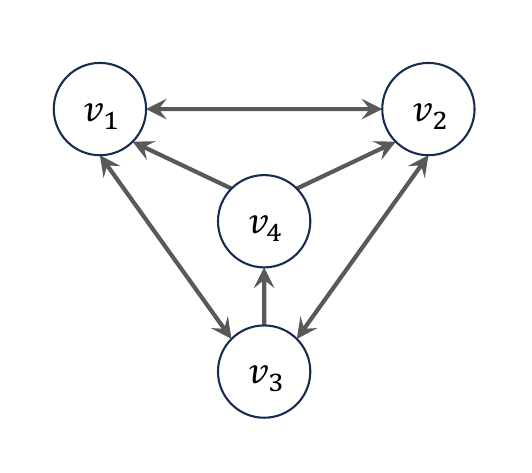}\gsep\fourpgraph{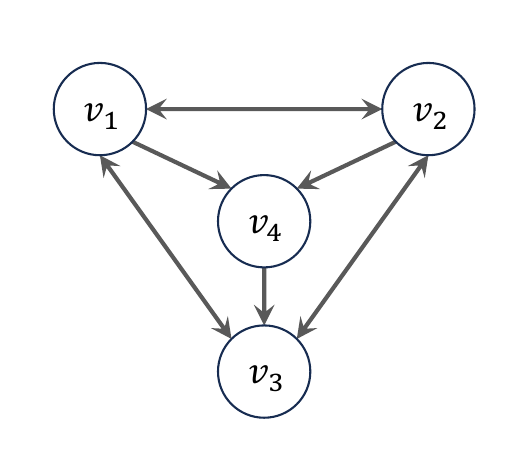}\gsep\fourpgraph{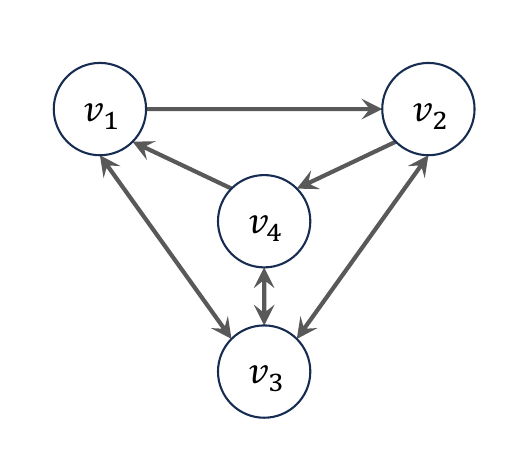}%
  \par\vspace{0.15cm}
  \fourpgraph{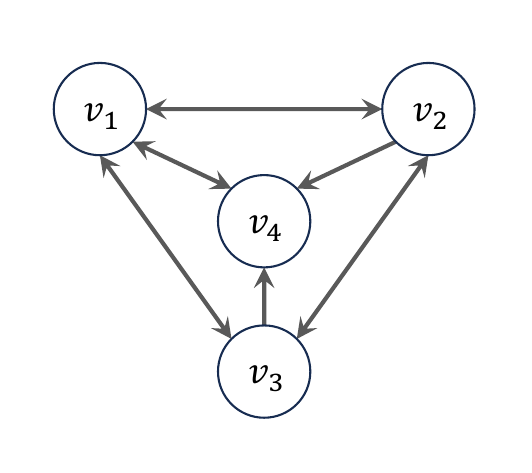}\gsep\fourpgraph{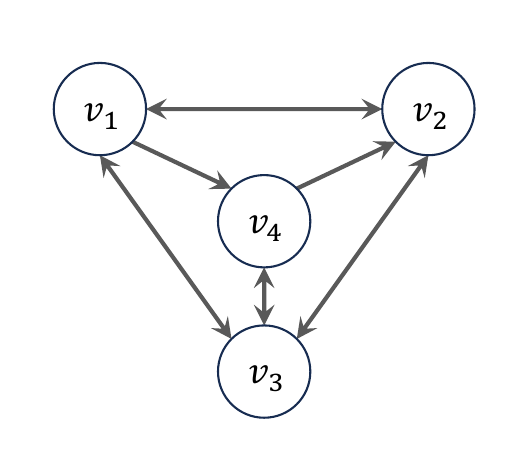}\gsep\fourpgraph{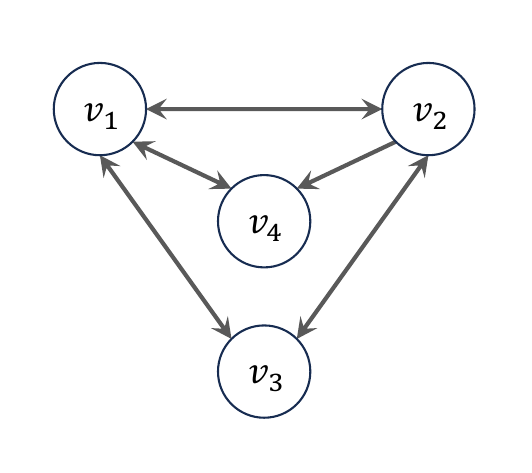}%
  \par\vspace{0.15cm}
  \fourpgraph{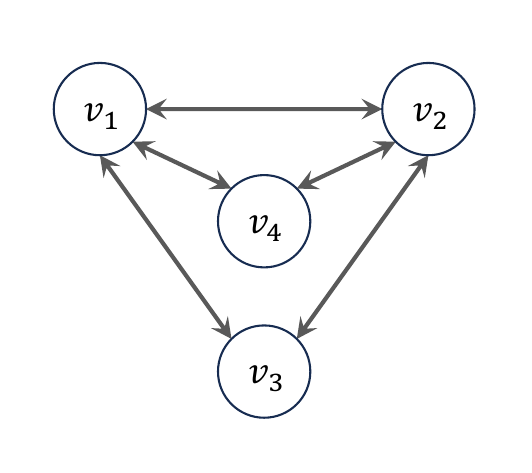}\gsep\fourpgraph{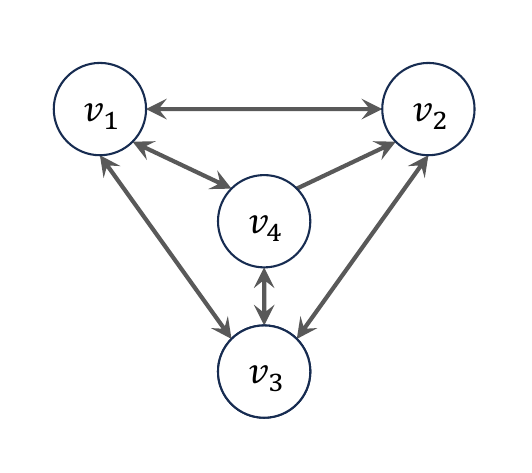}\gsep\fourpgraph{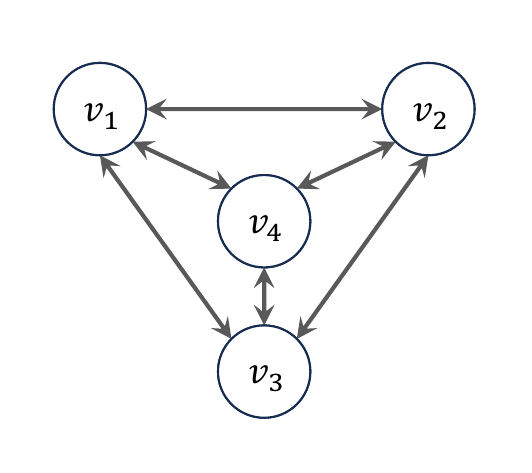}%
  \caption{Graphs with neither initial nor final parties: Graphs~58--69, all of which exhibit intrinsic ICO.}
  \label{fig:4p-graphs-58-69}
\end{figure}
\clearpage

\setlength{\bibsep}{-0.8pt}
\bibliography{ref}
\end{document}